\documentclass[5p,twocolumn]{elsarticle}
\usepackage{lmodern}
\usepackage{graphicx}
\graphicspath{{figures/}}
\usepackage{subcaption}

\usepackage[T1]{fontenc}
\usepackage[latin9]{inputenc}
\usepackage{amsmath}
\usepackage{amssymb}
\usepackage{xcolor}
\newcommand{\rev}[1]{#1}
\colorlet{blue}{black}
\journal{Computer Physics Communications}
\usepackage[bookmarks=true,bookmarksnumbered=false,bookmarksopen=false,
 breaklinks=false,pdfborder={0 0 1},backref=false,colorlinks=false] {hyperref}

\begin{document}
\begin{frontmatter}
\title{Elastic constants of multi-component EAM alloys from single-trajectory stress fluctuations}
\author{Rann Shikler}
\author{Menahem Krief\corref{cor1}}
\ead{menahem.krief@mail.huji.ac.il}
\author{Yinon Ashkenazy\corref{cor1}}
\ead{yinon.ash@mail.huji.ac.il} \cortext[cor1]{Corresponding authors.}
\affiliation{organization={Racah Institute of Physics, The Hebrew University}, postcode={9190401}, city={Jerusalem}, country={Israel}}
\begin{abstract}
Finite-temperature elastic constants connect an interatomic potential to the mechanical response of a crystalline alloy.
They also probe the curvature of the potential-energy surface, where recent benchmarks find the largest errors of machine-learned potentials.
The standard method strains the crystal several times and fits the stress or energy response.
We instead obtain the full elasticity tensor from a single equilibrium trajectory of the unstrained crystal.
An open-source molecular-dynamics code implements this estimator for embedded-atom-method (EAM) alloys in the NVT and NPT ensembles, using time-reversible, measure-preserving Nos\'e--Hoover-chain integrators.
\rev{The recommended workflow fixes the zero-pressure volume in an NPT run and then computes the full tensor in NVT.}
For any number of components, the EAM pressure tensor, Born elastic constants, and configurational temperature are given in closed form.
\rev{The implementation is verified against LAMMPS for binary Cu--Zn and ternary Ni--Al--Co alloys.}
The estimator is exact for a given potential \rev{and} free of strained configurations and fitting.
The computational cost scales approximately linearly with system size.
On $\alpha$-brass, the calculated elastic moduli reproduce the measured composition and temperature trends for 0--30 at.\% Zn between 5 and 300~K, and agree with zero-temperature reference values for ordered Cu--Zn structures.
Replica studies place the statistical scatter of the NVT estimator at a few tenths of a percent \rev{at 300~K and at most about 2\% at 30 at.\% Zn and 800~K}, well below the ${\sim}10\%$ deviation from experiment; the comparison is therefore limited by the potential, not by sampling.
Paired kinetic and configurational temperatures provide a runtime \rev{consistency} check on the forces.

\end{abstract}
\end{frontmatter}

\section*{Program summary}
\noindent\textit{Program title:} mdelast\\
\textit{CPC Library link to program files:} (to be added by Technical Editor)\\
\textit{Developer's repository link:} \rev{\url{https://github.com/driven-physics/mdelast}} (archived at \url{https://doi.org/10.5281/zenodo.21380002})\\
\textit{Licensing provisions:} MIT license\\
\textit{Programming language:} C++, with Python bindings\\
\textit{Nature of problem:} Finite-temperature isothermal elastic constants of multi-component EAM crystals from equilibrium stress fluctuations in a single trajectory, with a runtime force-consistency check from paired kinetic and configurational temperatures.\\
\textit{Solution method:} Time-reversible, measure-preserving Nos\'e--Hoover-chain integrators for the NVT and NPT ensembles; closed-form multi-component EAM expressions for the pressure tensor, Born stress, Born elastic constants, and the configurational-temperature Laplacian; stress-fluctuation formulas for the full elasticity tensor in both ensembles\rev{. The NVT estimator is recommended for the tensor, and the NPT run supplies the zero-pressure volume and the bulk modulus}.\\
\textit{Additional comments including restrictions and unusual features:} Restricted to EAM-type potentials; isotropic barostat \rev{(non-cubic cells require prescribed lattice parameters)}; serial execution; validated on cubic and tetragonal crystals \rev{of binary (Cu--Zn) and ternary (Ni--Al--Co) alloys}.
A comprehensive derivation of the formulas evaluated by the code is provided.
\rev{Documented benchmark inputs, expected outputs with tolerances, and a verification script are distributed with the program (\ref{app:benchmarks}).}

\section{Introduction}

Atomistic simulations connect microscopic interatomic interactions to macroscopic thermoelastic response.
Elastic constants sit at the center of that connection: they determine the linear mechanical response of crystalline solids, enter continuum descriptions of defects and microstructures, and probe the curvature of the potential-energy surface.
For metallic systems, molecular-dynamics simulations with embedded-atom-method (EAM) potentials~\cite{daw1984embedded,mendelev2008analysis} are a standard tool for mechanical properties.
These calculations are also central to the development of machine-learned interatomic potentials~\cite{behler2007generalized,bartok2010gaussian,mishin2021machine,batzner2022e3}, which must reproduce not only energies and forces but also stresses, elastic constants, and their temperature and composition dependence.
Recent benchmarks demonstrated that curvature-sensitive properties expose force errors that test-set metrics miss~\cite{loew2025universal,bigi2025dark}.
Those failures have been attributed to models that predict forces directly rather than as energy gradients.

The standard explicit-deformation method for elastic constants requires several strained configurations and can be sensitive to strain amplitudes and to the fitting procedure.
Equilibrium fluctuation formulas offer an alternative: the isothermal elastic constants are the sum of a Born term, a stress-fluctuation term, and a kinetic ideal-gas contribution~\cite{squire1969isothermal,lutsko1989generalized}.
A single canonical (NVT) equilibrium trajectory then yields the full elastic tensor~\cite{ray1985molecular,ray1988elastic,clavier2017computation}.
EAM embedding energy introduces non-pairwise strain derivatives~\cite{wolf1992temperature}, so the Born stress and Born elastic constants need explicit many-body expressions.
Closed forms for single-species EAM were derived in Ref.~\cite{krief2021calculation}.
The same formalism extends to local elastic constants in nanocrystalline solids, disordered alloys, and interfaces~\cite{krief2024spatial}.

The development of machine-learned potentials involves screening many candidate models, and this screening needs an estimator of finite-temperature elastic constants that is exact \rev{and} simple to run.
A single equilibrium trajectory supplies that estimator: no strained configurations, no fitting, and identical thermodynamic conditions for every candidate.
The present code implements the estimator for EAM potentials; screening a machine-learned model additionally requires its Born terms, supplied analytically, by automatic differentiation, or by finite differences\rev{, and the configurational-temperature diagnostic requires its coordinate Laplacian.}

Several established tools compute elastic constants from atomistic simulations; they fall into zero-temperature and finite-temperature approaches.
At zero temperature, ElaStic~\cite{golesorkhtabar2013elastic} and ElasTool~\cite{liu2022elastool,ekuma2024elastool} use explicit deformations with first-principles energy or stress calculations.
Grie{\ss}er \textit{et al.} derived analytic Born elastic coefficients, nonaffine corrections, and Hessians for generic many-body potentials, including EAM; the routines are distributed in the open-source MatSciPy package~\cite{griesser2023analytic}.
These are exact per-configuration derivatives; the package does not generate thermostatted or barostatted trajectories, accumulate the fluctuation formulas, or monitor runtime diagnostics.
At finite temperature, and closest to the present work, Clavier and Thompson implemented the stress-fluctuation method in LAMMPS, with analytic Born-matrix derivatives for pair, bond-angle, and dihedral interactions~\cite{clavier2023computation}.
For many-body potentials, including EAM, that implementation falls back on finite differences, and it provides no NPT stress-fluctuation formula.
Pereverzev and Sewell proposed an alternative formulation that rewrites the Born term \rev{in terms of} group virials and avoids second derivatives~\cite{pereverzev2022isothermal}.
The present code fills the remaining gap: closed-form Born terms for multi-component EAM potentials, stress-fluctuation formulas for the full elasticity tensor in both the NVT and NPT ensembles, and a runtime configurational-temperature diagnostic.
A direct cross-check against the LAMMPS \texttt{compute born/matrix} finite-difference implementation~\cite{clavier2023computation, LAMMPS} at one state point (6 at.\% Zn, 300~K, 500 atoms) confirms that the Born elastic constants $C_{11}^{B}$, $C_{12}^{B}$, and $C_{44}^{B}$ agree to better than 0.02\% (Sec.~\ref{subsec:workflow-6pct}).
\rev{Section~\ref{subsec:validation-full-tensor} validates the full tensor at further alloy state points and for tetragonal $\mathrm{L}1_0$ CuZn.}

Of the three components just listed, the configurational-temperature diagnostic is the least familiar.
Whereas the kinetic temperature probes the momentum distribution, the configurational temperature depends on the forces and on the curvature of the potential-energy surface~\cite{jepps2000microscopic,lue2000configurational,delhommelle2001configurational,travis2008configurational}.
\rev{Agreement between the two provides an independent consistency check on the sampled coordinates and forces.}
Because it is sensitive to the local force environment, configurational temperature has been used in studies of thermostatting, nonequilibrium systems, structural disorder, and local softening~\cite{casas2003temperature,powles2005temperatures,branka2010configurational,Yang2021ConfigurationalSoftening,Yang2022ShearBandingGlassLiquid}.
The effective structural temperature in the softening studies is related to, but distinct from, the $T_{\mathrm{conf}}$ used here.
Configurational temperature has also served as a correctness check for sampling algorithms: in Monte Carlo simulations, a mismatch with the input temperature revealed a coding error and a potential truncation artifact~\cite{butler1998configurational}.
For EAM systems, the evaluation needs an explicit Laplacian with both pair and embedding contributions.

Long trajectories require an accurate integrator to reliably accumulate stress fluctuations, Born terms, and configurational-temperature estimates.
Nos\'e--Hoover chains are widely used for canonical and isothermal--isobaric sampling~\cite{nose1984unified,hoover1985canonical,martyna1992nose,martyna1994constant}, but simple Taylor-series schemes can produce systematic drift in the conserved extended quantities.
Time-reversible, measure-preserving Liouville-operator splitting~\cite{tuckerman2001non,tuckerman2006liouville,yu2010measure}, with higher-order Suzuki--Yoshida factorization~\cite{yoshida1990construction,suzuki1991general,martyna1996explicit}, integrates the thermostat and barostat variables stably and conserves the extended Hamiltonian well.

In this work, we present an open-source molecular-dynamics code that makes two contributions.
First, it is a \rev{dedicated} reference implementation of the isothermal elastic-constant formalism for multi-component EAM alloys: the pressure tensor, closed-form Born stress and Born elastic constants, and stress-fluctuation formulas in both the NVT and NPT ensembles, with time-reversible, measure-preserving Nos\'e--Hoover-chain propagators.
The multi-component closed forms, the alloy configurational-temperature Laplacian, and the EAM specialization of the NPT fluctuation formula of Ref.~\cite{lips2018stress} are new; they generalize the single-species NVT expressions of Ref.~\cite{krief2021calculation}.
Second, the code evaluates an EAM configurational temperature from that Laplacian; agreement with the kinetic temperature tests force consistency at runtime.
We demonstrate the workflow on crystalline Cu--Zn alloys ($\alpha$-brass) over a range of compositions and temperatures: NPT runs determine the zero-pressure volumes, and NVT runs compute the elastic tensor.
Cu--Zn is a demanding test because its thermoelastic properties depend strongly on composition~\cite{rayne1959elastic} and recent EAM potentials have been optimized for its mechanical behavior~\cite{Clement_2023}.
For this alloy, the statistical scatter of the computed constants is a few tenths of a percent \rev{at 300~K (at most about 2\% at 30 at.\% Zn and 800~K)}, well below the ${\sim}10\%$ accuracy of current potentials, so measured deviations from experiment are resolved properties of the potential.
The sections that follow derive the EAM quantities and the reversible NVT and NPT integrators, apply the elastic-constant and configurational-temperature formulas to Cu--Zn, and close with implications for potential calibration and force-consistency testing.

\section{Molecular dynamics for an EAM potential}

This section introduces the molecular-dynamics quantities required for the elastic-constant calculation with EAM potentials~\cite{ray1984statistical,ray1985molecular,ray1988elastic,wolf1992temperature,clavier2017computation,lips2018stress}.
We first define the Hamiltonian, potential energy, and interatomic forces, and then give the expressions for the kinetic temperature, configurational temperature, and virial pressure tensor.

The Hamiltonian of a system containing $N$ particles is

\begin{align}
\mathcal{H}\left(\boldsymbol{r}^{N},\boldsymbol{p}^{N}\right) & =
\sum_{i}\frac{p_{i}^{2}}{2m_{i}}
+\mathcal{V}\left(\boldsymbol{r}_{1},...,\boldsymbol{r}_{N}\right),
\label{eq:hamiltonian}
\end{align}
where $m_{i}$, $\boldsymbol{r}^{N}$, and $\boldsymbol{p}^{N}$ are, respectively, the particle masses, positions, and momenta.
An EAM potential is defined by a pair potential $v_{ab}=v_{ab}\left(r\right)$, an embedding function $F_{a}=F_{a}\left(\rho\right)$, and a density function $\rho_{a}=\rho_{a}\left(r\right)$, so that the potential energy takes the form

\begin{equation}
\begin{split}
\mathcal{V}\left(\boldsymbol{r}_{1},...,\boldsymbol{r}_{N}\right)=
 & \sum_{i}F_{a_{i}}\left(\rho_{i}\right) +\sum_{i<j}v_{a_{i}a_{j}}\left(r_{ij}\right),
\end{split}
\label{eq:EAM}
\end{equation}
where $a_{i}$ denotes the chemical species of particle $i$, $\boldsymbol{r}_{ij}=\boldsymbol{r}_{i}-\boldsymbol{r}_{j}$ is the interatomic displacement vector, and the density around particle $i$ is given by:

\begin{equation}
\rho_{i}=\sum_{j\neq i}\rho_{a_{j}}\left(r_{ij}\right).
\end{equation}
The total force acting on particle $i$ is $\boldsymbol{f}_{i}=-\partial\mathcal{V}/\partial\boldsymbol{r}_{i}$.
For an EAM potential of the form of Eq.~\ref{eq:EAM}, the force can be written as:
\begin{equation}
\boldsymbol{f}_{i}=\sum_{j\neq i}f_{ij}\frac{\boldsymbol{r}_{ij}}{r_{ij}},\label{eq:Fi}
\end{equation}
where
\begin{equation}
\begin{split}
f_{ij}=-\Big(&v'_{a_{i}a_{j}}\left(r_{ij}\right)
 +F'_{a_{i}}\left(\rho_{i}\right)\rho'_{a_{j}}\left(r_{ij}\right) \\
 & +F'_{a_{j}}\left(\rho_{j}\right)\rho'_{a_{i}}\left(r_{ij}\right)\Big).
\end{split}
\label{eq:Fij_eam}
\end{equation}

The instantaneous kinetic temperature is given by:

\begin{equation}
\frac{1}{2}k_{B}T_{K}=\frac{1}{g}\sum_{i}\frac{p_{i}^{2}}{2m_{i}},\label{eq:temp_kin}
\end{equation}
where $k_{B}$ is Boltzmann's constant and $g=3\left(N-1\right)$ is the number of degrees of freedom; the reduction from $3N$ removes the three center-of-mass momentum components, which are set to zero at initialization.

In the canonical ensemble, the kinetic energy is distributed according to a chi-square distribution. Since $2K/\left(k_BT\right) \sim \chi_g^2$, where $K = \sum_i p_i^2 / \left(2m_i\right)$, the instantaneous kinetic temperature defined in Eq.~\ref{eq:temp_kin} satisfies
\begin{equation}
\left\langle T_K \right\rangle = T, \qquad \frac{\sigma\left(T_K\right)}{T} = \sqrt{\frac{2}{g}} = \sqrt{\frac{2}{3\left(N-1\right)}}.
\label{eq:tk_fluctuations}
\end{equation}

In addition to the kinetic temperature $T_{K}$, one may define a configurational temperature $T_{\mathrm{conf}}$, which depends only on the potential-energy surface and the instantaneous forces \cite{allen2017computer,jepps2000microscopic,lue2000configurational,delhommelle2001configurational,delhommelle2001configurational2,delhommelle2001comparison,delhommelle2001configurationalthermostat,lue2002configurational,casas2003temperature,powles2005temperatures,travis2006configurational,travis2008configurational,branka2010configurational}:
\begin{align}
\frac{1}{k_{B}T_{\mathrm{conf}}} =
\left\langle \frac{\nabla^{2}\mathcal{V}}{\boldsymbol{\nabla}\mathcal{V}\cdot\boldsymbol{\nabla}\mathcal{V}}\right\rangle
 =\left\langle \frac{\sum_{i}\nabla_{i}^{2}\mathcal{V}}{\sum_{i}\left|\boldsymbol{f}_{i}\right|^{2}}\right\rangle ,
\label{eq:tconf_def}
\end{align}
where $\left\langle \cdot\right\rangle $ denotes an ensemble average and we used $\left(\boldsymbol{\nabla}\mathcal{V}\right)_{i}=-\boldsymbol{f}_{i}$.
Equation~\ref{eq:tconf_def} keeps the leading term of the exact geometric temperature identity~\cite{rugh1997dynamical,jepps2000microscopic}; the neglected term is smaller by a factor of order $1/N$.
In the simulations, we evaluate the instantaneous ratio $\sum_{i}\nabla_{i}^{2}\mathcal{V}/\sum_{i}|\boldsymbol{f}_{i}|^{2}$ at each timestep and convert each sample to an instantaneous temperature estimate.
We report $T_{\mathrm{conf}}$ as the mean of these samples and its fluctuations as their standard deviation (\ref{app:tconf_harmonic}).
Averaging the per-step estimates differs from the reciprocal-of-average prescription of Eq.~\ref{eq:tconf_def} only at $O(1/N)$ (Sec.~\ref{subsec:tconf-results}).

\ref{app:ConfigTemp} gives the explicit EAM expression for $\sum_{i}\nabla_{i}^{2}\mathcal{V}$ used in the simulations.

The instantaneous pressure tensor $P_{\alpha\beta}$ follows from the virial theorem:

\begin{align*}
P_{\alpha\beta}V & =\sum_{i}\left(\frac{p_{i,\alpha}p_{i,\beta}}{m_{i}}+r_{i,\alpha}f_{i,\beta}\right).
\end{align*}
The average of the diagonal components gives the total instantaneous pressure:
\begin{equation}
P_{\mathrm{inst}}=\frac{1}{3}\left(P_{11}+P_{22}+P_{33}\right).\label{eq:total_pressure}
\end{equation}
For an EAM potential, using Eq.~\ref{eq:Fi} we have the relation:
\begin{align*}
\sum_{i}r_{i,\alpha}f_{i,\beta} & =\sum_{i<j}f_{ij}\frac{r_{ij,\alpha}r_{ij,\beta}}{r_{ij}},
\end{align*}
from which we get the following form for the instantaneous pressure tensor:

\begin{align}
P_{\alpha\beta}V  =\sum_{i}\frac{p_{i,\alpha}p_{i,\beta}}{m_{i}}
  \quad+\sum_{i<j}f_{ij}\frac{r_{ij,\alpha}r_{ij,\beta}}{r_{ij}},
\label{eq:pressure_tensor}
\end{align}
while the total instantaneous pressure is given by:

\begin{equation}
P_{\mathrm{inst}}V=\frac{1}{3}\sum_{i}\frac{p_{i}^{2}}{m_{i}}+\frac{1}{3}\sum_{i<j}f_{ij}r_{ij}.\label{eq:pinst}
\end{equation}

\section{NVT ensemble\label{Sec:NVT}}

This section presents the Nos\'e--Hoover-chain (NHC) equations of motion for the canonical (NVT) ensemble~\cite{martyna1992nose,tuckerman2010statistical,allen2017computer} and the propagators used in the numerical integrator.

\subsection{Equations of motion}

The equations of motion for the $i=1,\ldots,N$ particles are

\begin{equation}
\frac{d\boldsymbol{r}_{i}}{dt}=\frac{\boldsymbol{p}_{i}}{m_{i}},\label{eq:app_eom_first}
\end{equation}
\begin{equation}
\frac{d\boldsymbol{p}_{i}}{dt}=\boldsymbol{f}_{i}-\left(\frac{p_{\eta_{1}}}{Q_{1}}\right)\boldsymbol{p}_{i}.
\end{equation}
The equations of motion for the $j=1,\ldots,M$ thermostat variables, with coordinates $\eta_{j}$ and momenta $p_{\eta_{j}}$, are
\begin{equation}
\frac{d\eta_{j}}{dt}=\frac{p_{\eta_{j}}}{Q_{j}},
\end{equation}

\begin{equation}
\frac{dp_{\eta_{j}}}{dt}=\begin{cases}
G_{j}-\left(\frac{p_{\eta_{j+1}}}{Q_{j+1}}\right)p_{\eta_{j}}, & j=1,\ldots,M-1\\
G_{M}, & j=M
\end{cases}\label{eq:eq:app_eom_last}
\end{equation}
where the generalized forces are:
\begin{equation}
G_{j}=\begin{cases}
\sum_{i}\frac{p_{i}^{2}}{m_{i}}-gk_{B}T, & j=1\\
\frac{p_{\eta_{j-1}}^{2}}{Q_{j-1}}-k_{B}T. & j=2,\ldots,M
\end{cases}
\end{equation}
The thermostat masses $Q_{j}$ are written in terms of a thermostat relaxation time $\tau_{T}$ as
\begin{equation}
Q_{j}=\begin{cases}
gk_{B}T\tau_{T}^{2}, & j=1\\
k_{B}T\tau_{T}^{2}. & j=2,\ldots,M
\end{cases}\label{eq:thermostat_masses}
\end{equation}
The non-Hamiltonian system of Eqs.~\ref{eq:app_eom_first}--\ref{eq:eq:app_eom_last} has the conserved quantity \cite{martyna1992nose,tuckerman2010statistical}:

\begin{equation}
\begin{split}
E_{\text{cons}}= & \ \mathcal{H}\left(\boldsymbol{r}^{N},\boldsymbol{p}^{N}\right)
+\sum_{j=1}^{M}\frac{p_{\eta_{j}}^{2}}{2Q_{j}} \\
 & +gk_{B}T\eta_{1}+\sum_{j=2}^{M}k_{B}T\eta_{j},
\end{split}
\label{eq:econst_nvt}
\end{equation}
where $\mathcal{H}$ is the system Hamiltonian given by Eq.~\ref{eq:hamiltonian}.
The phase space distribution of the non-Hamiltonian system of Eqs.~\ref{eq:app_eom_first}--\ref{eq:eq:app_eom_last} has the desired canonical form:

\begin{equation}
\begin{split}
 & \exp\left(-\mathcal{H}\left(\boldsymbol{r}^{N},\boldsymbol{p}^{N}\right)/k_{B}T\right)
 \prod_{j=1}^{M}\exp\left(-\frac{p_{\eta_{j}}^{2}}{2Q_{j}k_{B}T}\right).
\end{split}
\end{equation}
Therefore, when initializing a system at temperature $T$, the initial momenta $p_{i}$ and $p_{\eta_{j}}$ are sampled from Gaussian distributions with variances $\sigma_{p_{i}}^{2}=m_{i}k_{B}T$ and $\sigma_{p_{\eta_{j}}}^{2}=Q_{j}k_{B}T$, respectively.

\subsection{A measure-preserving integrator\label{subsec:A-Symplectic-Integrator}}

A Taylor-series scheme such as that of Ref.~\cite{jang1997simple} violates phase-space measure conservation and typically produces substantial drift in the conserved energy (Eq.~\ref{eq:econst_nvt}) \cite{tuckerman2001non,tuckerman2006liouville}.
The NHC equations, Eqs.~\ref{eq:app_eom_first}--\ref{eq:eq:app_eom_last}, therefore need a different construction.
We use the Liouville-operator method to construct a time-reversible, measure-preserving integrator for this non-Hamiltonian system.

In the Liouville operator method, the solution is written as:

\begin{equation}
\Gamma\left(\Delta t\right)=U\left(\Delta t\right)\Gamma\left(0\right),\label{eq:nhc_sol}
\end{equation}
where we \rev{define} the phase-space vector of the dynamical variables:

\begin{equation}
\Gamma=\left(\boldsymbol{r}_{i},\boldsymbol{p}_{i},\eta_{j},p_{\eta_{j}}\right),
\end{equation}
 the propagator operator:
\begin{equation}
U\left(\Delta t\right)=e^{iL\Delta t},\label{eq:NVT_propagator_def}
\end{equation}
and the total Liouville operator

\begin{equation}
iL=iL_{1}+iL_{2}+iL_{\text{NHC}},
\end{equation}
where the partial translational and kinetic Liouville operators are:

\begin{equation}
iL_{1}=\sum_{i=1}^{N}\frac{\boldsymbol{p}_{i}}{m_{i}}\cdot\frac{\partial}{\partial\boldsymbol{r}_{i}},
\end{equation}
\begin{equation}
iL_{2}=\sum_{i=1}^{N}\boldsymbol{f}_{i}\cdot\frac{\partial}{\partial\boldsymbol{p}_{i}}.
\end{equation}
These operators define the velocity-Verlet integrator through a symmetric Trotter factorization \cite{trotter1959product}
\begin{equation}
e^{i\left(L_{1}+L_{2}\right)\Delta t}=U_{2}\left(\frac{\Delta t}{2}\right)U_{1}\left(\Delta t\right)U_{2}\left(\frac{\Delta t}{2}\right)+O\left(\Delta t^{3}\right),
\end{equation}
where $U_{1}\left(\Delta t\right)=\exp\left(iL_{1}\Delta t\right)$ and $U_{2}\left(\Delta t\right)=\exp\left(iL_{2}\Delta t\right)$.
The NHC Liouville operator is

\begin{align}
iL_{\text{NHC}} & =-\left(\frac{p_{\eta_{1}}}{Q_{1}}\right)\sum_{i=1}^{N}\boldsymbol{p}_{i}\cdot\frac{\partial}{\partial\boldsymbol{p}_{i}}
 +\sum_{j=1}^{M}\frac{p_{\eta_{j}}}{Q_{j}}\frac{\partial}{\partial\eta_{j}}
\label{eq:LNHC} \\
 & +\sum_{j=1}^{M-1}\left(G_{j}-\left(\frac{p_{\eta_{j+1}}}{Q_{j+1}}\right)p_{\eta_{j}}\right)\frac{\partial}{\partial p_{\eta_{j}}}
+G_{M}\frac{\partial}{\partial p_{\eta_{M}}},
\nonumber
\end{align}
whose propagator can be symmetrically Trotter factorized as:

\begin{align*}
 & U_{\text{NHC}}\left(\Delta t\right)\equiv\exp\left(iL_{\text{NHC}}\Delta t\right)\\
 & =\exp\left(\frac{\Delta t}{2}G_{M}\frac{\partial}{\partial p_{\eta_{M}}}\right)\\
 & \times\prod_{j=M-1}^{1}\exp\left(\frac{\Delta t}{2}\left(G_{j}-\left(\frac{p_{\eta_{j+1}}}{Q_{j+1}}\right)p_{\eta_{j}}\right)\frac{\partial}{\partial p_{\eta_{j}}}\right)\\
 & \times\prod_{i=1}^{N}\exp\left(-\Delta t\left(\frac{p_{\eta_{1}}}{Q_{1}}\right)\boldsymbol{p}_{i}\cdot\frac{\partial}{\partial\boldsymbol{p}_{i}}\right)\\
 & \times\prod_{j=1}^{M}\exp\left(\Delta t\left(\frac{p_{\eta_{j}}}{Q_{j}}\right)\frac{\partial}{\partial\eta_{j}}\right)\\
 & \times\prod_{j=1}^{M-1}\exp\left(\frac{\Delta t}{2}\left(G_{j}-\left(\frac{p_{\eta_{j+1}}}{Q_{j+1}}\right)p_{\eta_{j}}\right)\frac{\partial}{\partial p_{\eta_{j}}}\right)\\
 & \times\exp\left(\frac{\Delta t}{2}G_{M}\frac{\partial}{\partial p_{\eta_{M}}}\right)+O\left(\Delta t^{3}\right),
\end{align*}
which we write as:

\begin{equation}
\begin{split}
U_{\text{NHC}}\left(\Delta t\right)= & \ U_{4,\text{out}}\left(\frac{\Delta t}{2}\right)
U_{3}\left(\Delta t\right) U_{4,\text{in}}\left(\frac{\Delta t}{2}\right)+O\left(\Delta t^{3}\right),
\end{split}
\label{eq:UNHC}
\end{equation}
with the following propagators:

\begin{align}
U_{3}\left(\Delta t\right) & =
\prod_{i=1}^{N}\exp\left(-\Delta t\left(\frac{p_{\eta_{1}}}{Q_{1}}\right)\boldsymbol{p}_{i}\cdot\frac{\partial}{\partial\boldsymbol{p}_{i}}\right)
\nonumber \\
 & \quad\times\prod_{j=1}^{M}\exp\left(\Delta t\frac{p_{\eta_{j}}}{Q_{j}}\frac{\partial}{\partial\eta_{j}}\right),
\label{eq:U3}
\end{align}
where $U_{4,\text{in}}\left(\Delta t\right)=\prod_{j=1}^{M}U_{4,j}\left(\Delta t\right)$ and $U_{4,\text{out}}\left(\Delta t\right)=\prod_{j=M}^{1}U_{4,j}\left(\Delta t\right)$ are ordered products of
\begin{equation}
U_{4,j}\left(\Delta t\right)=\begin{cases}
\exp\!\left(\Delta t\left(G_{j}-\left(\frac{p_{\eta_{j+1}}}{Q_{j+1}}\right)p_{\eta_{j}}\right)\frac{\partial}{\partial p_{\eta_{j}}}\right), & j<M\\
\exp\!\left(\Delta tG_{M}\frac{\partial}{\partial p_{\eta_{M}}}\right). & j=M
\end{cases}\label{eq:U4}
\end{equation}
Hence, the total propagator (Eq.~\ref{eq:NVT_propagator_def}) is factorized as:

\begin{align}
U\left(\Delta t\right) & =U_{\text{NHC}}\left(\frac{\Delta t}{2}\right)
\nonumber \\
 & \quad\times U_{2}\left(\frac{\Delta t}{2}\right)U_{1}\left(\Delta t\right)U_{2}\left(\frac{\Delta t}{2}\right)
\nonumber \\
 & \quad\times U_{\text{NHC}}\left(\frac{\Delta t}{2}\right)+O\left(\Delta t^{3}\right).
\label{eq:U_dt3}
\end{align}

Because the thermostat variables may evolve on timescales that differ substantially from those of the physical particles, the second-order Trotter factorization in Eq.~\ref{eq:U_dt3} may not provide sufficient accuracy for the NHC subdynamics \cite{martyna1996explicit}.
We therefore replace each NHC propagation step by a higher-order symmetric composition.
Specifically, we use the Suzuki--Yoshida (SY) factorization \cite{yoshida1990construction,suzuki1991general}, in which a symmetric second-order approximant $S\left(\Delta t\right)$ is evaluated successively at the weighted timesteps $w_{\alpha}\Delta t$, with $\alpha=1,\ldots,n_{\text{SY}}$:
\begin{equation}
\begin{split}
S\left(\Delta t\right)\rightarrow
 & \prod_{\alpha=1}^{n_{\text{SY}}}S\left(w_{\alpha}\Delta t\right).
\end{split}
\end{equation}
The coefficients obey $\sum_{\alpha=1}^{n_{\text{SY}}}w_{\alpha}=1$ and are selected so that the leading error terms of the second-order approximation cancel in the full composition.
In this work, we use $n_{\text{SY}}=7$ with the sixth-order solution A of Yoshida~\cite{yoshida1990construction}, whose composition error is $O\left(\Delta t^{7}\right)$:

\begin{align*}
w_{1} & =w_{7}=0.784513610477560,\\
w_{2} & =w_{6}=0.235573213359357,\\
w_{3} & =w_{5}=-1.17767998417887,\\
w_{4} & =1-2\left(w_{1}+w_{2}+w_{3}\right).
\end{align*}
Accordingly, the NHC propagator in Eq.~\ref{eq:UNHC} is factorized as

\begin{equation}
U_{\text{NHC}}\left(\frac{\Delta t}{2}\right)=
 \prod_{\alpha=1}^{n_{\text{SY}}}S_{\text{NHC}}\left(w_{\alpha}\frac{\Delta t}{2}\right) 
  +O\left(\Delta t^{7}\right),
\label{eq:UNHC_SY}
\end{equation}
where $S_{\text{NHC}}\left(\Delta t\right)\equiv U_{4,\text{out}}\left(\frac{\Delta t}{2}\right)U_{3}\left(\Delta t\right)U_{4,\text{in}}\left(\frac{\Delta t}{2}\right)$ is the symmetric second-order approximant of Eq.~\ref{eq:UNHC}.
Combining this higher-order treatment of the NHC steps with the second-order splitting of the remaining propagators gives

\begin{align}
U\left(\Delta t\right) & =
\prod_{\alpha=1}^{n_{\text{SY}}}S_{\text{NHC}}\left(w_{\alpha}\frac{\Delta t}{2}\right)
\nonumber \\
 & \quad\times U_{2}\left(\frac{\Delta t}{2}\right)U_{1}\left(\Delta t\right)U_{2}\left(\frac{\Delta t}{2}\right)
\nonumber \\
 & \quad\times\prod_{\alpha=1}^{n_{\text{SY}}}S_{\text{NHC}}\left(w_{\alpha}\frac{\Delta t}{2}\right)
+O\left(\Delta t^{3}\right).
\label{eq:NVT_U_final}
\end{align}

To construct the numerical scheme for the solution (Eq.~\ref{eq:nhc_sol}), the factorized operators are written as analytic updates of the particle and NHC variables $\Gamma$.
To that end, we employ the general operator identity
\begin{align}
\exp\left(\sum_{i}\left[a_{i}x_{i}+b_{i}\right]\frac{\partial}{\partial x_{i}}\right)x_{k}
 & =x_{k}e^{a_{k}}
\nonumber \\
 & \quad+\frac{b_{k}}{a_{k}}\left(e^{a_{k}}-1\right),
\label{eq:exp_id}
\end{align}
valid when the coefficients $a_{i}$ and $b_{i}$ do not depend on the propagated variables $x_{i}$.
This identity follows by solving, for each component, the ordinary differential equation $dy_{k}/ds=a_{k}y_{k}+b_{k}$ with initial condition $y_{k}\left(0\right)=x_{k}$, and evaluating at $s=1$. For the special case $a_{k}=0$, Eq.~\ref{eq:exp_id} is reduced to the translation formula:
\begin{equation}
\exp\left(\sum_{i}b_{i}\frac{\partial}{\partial x_{i}}\right)x_{k}=x_{k}+b_{k},\label{eq:translation}
\end{equation}
which leads to the velocity-Verlet propagators \cite{swope1982computer,allen2017computer}:

\begin{equation}
U_{1}\left(\Delta t\right)\boldsymbol{r}_{i}=\boldsymbol{r}_{i}+\frac{\boldsymbol{p}_{i}}{m_{i}}\Delta t,
\end{equation}
\begin{equation}
U_{2}\left(\Delta t\right)\boldsymbol{p}_{i}=\boldsymbol{p}_{i}+\boldsymbol{f}_{i}\Delta t.
\end{equation}
The propagator $U_{3}$, defined in Eq.~\ref{eq:U3}, acts in closed form as

\begin{align}
U_{3}\left(\Delta t\right)\left(\begin{array}{c}
\boldsymbol{p}_{i}\\
\eta_{j}
\end{array}\right) & =\left(\begin{array}{c}
\boldsymbol{p}_{i}\exp\left(-\Delta t\frac{p_{\eta_{1}}}{Q_{1}}\right)\\
\eta_{j}+\frac{p_{\eta_{j}}}{Q_{j}}\Delta t
\end{array}\right).\label{eq:U3_closed_form}
\end{align}
The propagator $U_{4,j}$, given in Eq.~\ref{eq:U4}, reads, for $j=1,\ldots,M-1$,
\begin{align}
U_{4,j}\left(\Delta t\right)p_{\eta_{j}} & =
\begin{array}{c}
p_{\eta_{j}}e^{-\frac{p_{\eta_{j+1}}}{Q_{j+1}}\Delta t}
+\Delta tG_{j}\left(\frac{1-e^{-\frac{p_{\eta_{j+1}}}{Q_{j+1}}\Delta t}}{\frac{p_{\eta_{j+1}}}{Q_{j+1}}\Delta t}\right)
\end{array},
\label{eq:u4j}
\end{align}
while for $j=M$ it is given simply by translation:
\begin{equation}
U_{4,M}\left(\Delta t\right)p_{\eta_{M}}=p_{\eta_{M}}+\Delta tG_{M}.\label{eq:U4M_closed_form}
\end{equation}
In practice, to avoid numerical instabilities in the second term of Eq.~\ref{eq:u4j} for small $x=\Delta tp_{\eta_{j+1}}/Q_{j+1}$, we use the approximation
\begin{equation}
\begin{split}
\frac{1-e^{-x}}{x}=1-\frac{x}{2}+\frac{x^{2}}{6}-\frac{x^{3}}{24}
+\frac{x^{4}}{120}-\frac{x^{5}}{720}+O\left(x^{6}\right),
\end{split}
\label{eq:taylor_approx}
\end{equation}
which is employed for $\left|x\right|<10^{-3}$.

\subsection{Elastic constants}

In the NVT ensemble, the isothermal elastic constants are given by the following expression \cite{squire1969isothermal,lutsko1989generalized,ccaugin1999thermal,van2005isothermal,barrat2006microscopic,clavier2017computation,lips2018stress}, derived in \ref{app:Elastic-constant} for completeness:

\begin{align}
C_{\alpha\beta\gamma\delta} & =\left\langle C_{\alpha\beta\gamma\delta}^{B}\right\rangle
-\frac{V}{k_{B}T}\Big[\left\langle \sigma_{\alpha\beta}^{B}\sigma_{\gamma\delta}^{B}\right\rangle
-\left\langle \sigma_{\alpha\beta}^{B}\right\rangle \left\langle \sigma_{\gamma\delta}^{B}\right\rangle \Big]
\nonumber \\
 & \quad+\frac{Nk_{B}T}{V}\left(\delta_{\alpha\gamma}\delta_{\beta\delta}+\delta_{\alpha\delta}\delta_{\beta\gamma}\right),
\label{eq:elastic_micro}
\end{align}
where $\left\langle \cdot\right\rangle $ represents the NVT ensemble average and $V$ is the system volume.
There are three terms in Eq.~\ref{eq:elastic_micro}: the first is known as the Born term, which is a canonical average of the zero-temperature elastic-constant expression~\cite{born1954dynamical,clavier2017computation,ray1985molecular}, the second term is the stress-fluctuation contribution~\cite{schlegel2016local,cui2019nonaffine}, and the last term is a kinetic (ideal gas) contribution.
This formalism can also be extended to the spatial distribution of local elastic moduli~\cite{krief2024spatial,pant2022role}.
The Born stress tensor $\sigma_{\alpha\beta}^{B}$ and elastic constant $C_{\alpha\beta\gamma\delta}^{B}$ in Eq.~\ref{eq:elastic_micro} are the first and second derivatives of the potential energy with respect to strain, evaluated at zero applied strain. For an EAM potential of the form of Eq.~\ref{eq:EAM}, the Born stress is (\ref{app:Elastic-constant}):

\begin{equation}
V\sigma_{\alpha\beta}^{B}=-\sum_{i<j}f_{ij}\frac{r_{ij,\alpha}r_{ij,\beta}}{r_{ij}},\label{eq:sigma_born_F}
\end{equation}
and the Born elastic constant takes the form \cite{lutsko1989generalized,wolf1992temperature,chantasiriwan1996higher,ccaugin1999thermal}:
\begin{align}
VC_{\alpha\beta\gamma\delta}^{B} & =\sum_{i<j}X_{ij}\frac{r_{ij,\alpha}r_{ij,\beta}r_{ij,\gamma}r_{ij,\delta}}{r_{ij}^{2}}\nonumber \\
 & +\sum_{i}F''_{a_{i}}\left(\rho_{i}\right)g_{i,\alpha\beta}g_{i,\gamma\delta},\label{eq:cborn_micro}
\end{align}
where

\begin{align}
X_{ij} & =v''_{a_{i}a_{j}}\left(r_{ij}\right)-\frac{1}{r_{ij}}v'_{a_{i}a_{j}}\left(r_{ij}\right)
\nonumber \\
 & \quad+F'_{a_{i}}\left(\rho_{i}\right)\left(\rho''_{a_{j}}\left(r_{ij}\right)-\frac{1}{r_{ij}}\rho'_{a_{j}}\left(r_{ij}\right)\right)
\nonumber \\
 & \quad+F'_{a_{j}}\left(\rho_{j}\right)\left(\rho''_{a_{i}}\left(r_{ij}\right)-\frac{1}{r_{ij}}\rho'_{a_{i}}\left(r_{ij}\right)\right),
\label{eq:Xij}
\end{align}
and:
\begin{equation}
g_{i,\alpha\beta}=\sum_{k\neq i}\rho'_{a_{k}}\left(r_{ik}\right)\frac{r_{ik,\alpha}r_{ik,\beta}}{r_{ik}}.\label{eq:g_def}
\end{equation}

\section{NPT ensemble\label{Sec:NPT}}

This section presents the NHC equations of motion in the isothermal--isobaric (NPT) ensemble, following the notation of Refs.~\cite{martyna1994constant,tuckerman2006liouville,tuckerman2010statistical,yu2010measure,allen2017computer}.

\subsection{Equations of motion}

As in Sec.~\ref{Sec:NVT}, we use a chain of $M$ thermostats, with coordinates $\eta_{j}$ and momenta $p_{\eta_{j}}$, coupled to the particle equations of motion. The following equations are the isotropic Martyna--Tobias--Klein (MTK) equations written in the notation used by the present implementation~\cite{martyna1994constant,tuckerman2006liouville,yu2010measure,krief2021calculation}.
 In the NPT ensemble, the volume $V=V\left(t\right)$ is also treated as a dynamical variable through the generalized barostat coordinate
\begin{equation}
\epsilon\left(t\right)\equiv\frac{1}{3}\ln\left(\frac{V\left(t\right)}{V\left(0\right)}\right).
\end{equation}
The barostat has mass $W$ and momentum $p_{\epsilon}$, and is coupled to an additional chain of $M'$ thermostats with coordinates $\eta_{j}'$ and momenta $p_{\eta_{j}'}$.
The equations of motion for the $i=1,\ldots,N$ particles are

\begin{equation}
\begin{split}
\frac{d\boldsymbol{r}_{i}}{dt}=
 & \frac{\boldsymbol{p}_{i}}{m_{i}}+\frac{p_{\epsilon}}{W}\boldsymbol{r}_{i},
\end{split}
\label{eq:eq:app_eom_npt_first}
\end{equation}
\begin{equation}
\begin{split}
\frac{d\boldsymbol{p}_{i}}{dt}=
 & \boldsymbol{f}_{i}-\alpha\left(\frac{p_{\epsilon}}{W}\right)\boldsymbol{p}_{i}
-\left(\frac{p_{\eta_{1}}}{Q_{1}}\right)\boldsymbol{p}_{i},
\end{split}
\label{eq:eom_p_npt}
\end{equation}
where $\alpha=1+3/g$.
The barostat coordinate and momentum evolve according to:

\begin{equation}
\frac{d\epsilon}{dt}=\frac{p_{\epsilon}}{W},\label{eq:deps_dt}
\end{equation}

\begin{align}
\frac{dp_{\epsilon}}{dt} & =3\left(P_{\mathrm{inst}}V-PV\right)
+\frac{3}{g}\sum_{i=1}^{N}\frac{p_{i}^{2}}{m_{i}}
-\left(\frac{p_{\eta_{1}'}}{Q_{1}'}\right)p_{\epsilon},
\label{eq:dpe_0}
\end{align}
where $P$ is the applied external pressure defining the ensemble, and the instantaneous pressure is given by the virial theorem, Eq.~\ref{eq:pinst}.
Therefore, Eq.~\ref{eq:dpe_0} becomes
\begin{equation}
\begin{split}
\frac{dp_{\epsilon}}{dt}=
 & \alpha\sum_{i}\frac{p_{i}^{2}}{m_{i}}+\sum_{i<j}f_{ij}r_{ij}-3PV \\
 & -\left(\frac{p_{\eta_{1}'}}{Q_{1}'}\right)p_{\epsilon}.
\end{split}
\label{eq:dpeps_dt}
\end{equation}
As in Sec.~\ref{Sec:NVT}, the equations of motion for the $j=1,\ldots,M$ particle-coupled thermostat variables are given by
\begin{equation}
\frac{d\eta_{j}}{dt}=\frac{p_{\eta_{j}}}{Q_{j}},\label{eq:deta_dt_npt}
\end{equation}

\begin{equation}
\frac{dp_{\eta_{j}}}{dt}=\begin{cases}
G_{j}-\left(\frac{p_{\eta_{j+1}}}{Q_{j+1}}\right)p_{\eta_{j}}, & j=1,\ldots,M-1\\
G_{M}, & j=M
\end{cases}\label{eq:dpeta_dt_npt}
\end{equation}
with the generalized forces:
\begin{equation}
G_{j}=\begin{cases}
\sum_{i}\frac{p_{i}^{2}}{m_{i}}-gk_{B}T, & j=1\\
\frac{p_{\eta_{j-1}}^{2}}{Q_{j-1}}-k_{B}T. & j=2,\ldots,M
\end{cases}
\end{equation}
Similarly, the equations of motion for the $j=1,\ldots,M'$ barostat-coupled thermostat variables are

\begin{equation}
\frac{d\eta_{j}'}{dt}=\frac{p_{\eta_{j}'}}{Q_{j}'},\label{eq:detatag_dt}
\end{equation}

\begin{equation}
\frac{dp_{\eta_{j}'}}{dt}=\begin{cases}
G_{j}'-\left(\frac{p_{\eta_{j+1}'}}{Q_{j+1}'}\right)p_{\eta_{j}'}, & j=1,\ldots,M'-1\\
G_{M'}', & j=M'
\end{cases}\label{eq:dpetatag_dt}
\end{equation}
with the generalized forces:
\begin{equation}
G_{j}'=\begin{cases}
\frac{p_{\epsilon}^{2}}{W}-k_{B}T, & j=1\\
\frac{p_{\eta_{j-1}'}^{2}}{Q_{j-1}'}-k_{B}T. & j=2,\ldots,M'
\end{cases}
\end{equation}
The particle-coupled thermostat masses $Q_{j}$ are given in terms of a thermostat relaxation time $\tau_{T}$ as in Eq.~\ref{eq:thermostat_masses}, while the barostat mass $W$ and the barostat-coupled thermostat masses $Q_{j}'$ are written in terms of a barostat relaxation time $\tau_{P}$ as $W=gk_{B}T\tau_{P}^{2}$ and $Q_{j}'=k_{B}T\tau_{P}^{2}$.
The non-Hamiltonian system of Eqs.~\ref{eq:eq:app_eom_npt_first}--\ref{eq:dpetatag_dt} has the conserved quantity \cite{martyna1994constant,tuckerman2006liouville,yu2010measure}:

\begin{align}
E_{\text{cons}} & =\mathcal{H}\left(\boldsymbol{r}^{N},\boldsymbol{p}^{N}\right)
+\frac{p_{\epsilon}^{2}}{2W}+PV
\nonumber \\
 & \quad+\sum_{j=1}^{M}\frac{p_{\eta_{j}}^{2}}{2Q_{j}}+\sum_{j=1}^{M'}\frac{p_{\eta_{j}'}^{2}}{2Q_{j}'}
\nonumber \\
 & \quad+gk_{B}T\eta_{1}+\sum_{j=2}^{M}k_{B}T\eta_{j}+\sum_{j=1}^{M'}k_{B}T\eta_{j}',
\label{eq:econst_npt}
\end{align}
where $\mathcal{H}$ is the system Hamiltonian given by Eq.~\ref{eq:hamiltonian}.
The phase space distribution of the non-Hamiltonian system of Eqs.~\ref{eq:eq:app_eom_npt_first}--\ref{eq:dpetatag_dt}, over the particle coordinates, momenta, and volume, has the desired isothermal--isobaric form:

\begin{align}
 & \exp\left(-\left[\mathcal{H}\left(\boldsymbol{r}^{N},\boldsymbol{p}^{N}\right)+PV\right]/k_{B}T\right)
 \exp\left(-\frac{p_{\epsilon}^{2}}{2Wk_{B}T}\right)
\nonumber \\
 & \times\prod_{j=1}^{M}\exp\left(-\frac{p_{\eta_{j}}^{2}}{2Q_{j}k_{B}T}\right)
 \prod_{j=1}^{M'}\exp\left(-\frac{p_{\eta_{j}'}^{2}}{2Q_{j}'k_{B}T}\right).
\end{align}
Therefore, when initializing a system at temperature $T$, the initial momenta $p_{i},p_{\eta_{j}},p_{\eta_{j}'},p_{\epsilon}$ are sampled from Gaussian distributions with variances $\sigma_{p_{i}}^{2}=m_{i}k_{B}T$, $\sigma_{p_{\eta_{j}}}^{2}=Q_{j}k_{B}T$, $\sigma_{p_{\eta_{j}'}}^{2}=Q_{j}'k_{B}T$, and $\sigma_{p_{\epsilon}}^{2}=Wk_{B}T$, respectively.

\subsection{A measure-preserving integrator}

As in Sec.~\ref{subsec:A-Symplectic-Integrator}, we use the Liouville-operator method to construct a time-reversible, measure-preserving integrator for the non-Hamiltonian system defined by Eqs.~\ref{eq:eq:app_eom_npt_first}--\ref{eq:eom_p_npt}, \ref{eq:deps_dt}, \ref{eq:dpeps_dt}--\ref{eq:dpeta_dt_npt}, and \ref{eq:detatag_dt}--\ref{eq:dpetatag_dt}.
The solution is again written as:

\begin{equation}
\Gamma\left(\Delta t\right)=U\left(\Delta t\right)\Gamma\left(0\right),\label{eq:nhc_sol-1}
\end{equation}
where the phase-space vector of the dynamical variables is

\begin{equation}
\Gamma=\left(\boldsymbol{r}_{i},\boldsymbol{p}_{i},\epsilon,p_{\epsilon},\eta_{j},p_{\eta_{j}},\eta_{j}',p_{\eta_{j}'}\right),
\end{equation}
and the propagator operator:
\begin{equation}
U\left(\Delta t\right)=e^{iL\Delta t},\label{eq:NPT_propagator_def}
\end{equation}
with the total Liouville operator written as

\begin{equation}
iL=iL_{1}+iL_{1}'+iL_{2}+iL_{2}'+iL_{\text{NHC}}+iL_{\text{NHC'}},
\end{equation}
where we have defined the following operators:
\begin{equation}
iL_{1}=\sum_{i=1}^{N}\left(\frac{\boldsymbol{p}_{i}}{m_{i}}+\frac{p_{\epsilon}}{W}\boldsymbol{r}_{i}\right)\cdot\frac{\partial}{\partial\boldsymbol{r}_{i}},
\end{equation}
\begin{equation}
iL_{1}'=\frac{p_{\epsilon}}{W}\frac{\partial}{\partial\epsilon},
\end{equation}
\begin{equation}
iL_{2}=\sum_{i=1}^{N}\left(\boldsymbol{f}_{i}-\alpha\left(\frac{p_{\epsilon}}{W}\right)\boldsymbol{p}_{i}\right)\cdot\frac{\partial}{\partial\boldsymbol{p}_{i}},
\end{equation}
\begin{equation}
iL_{2}'=\left(\alpha\sum_{i}\frac{p_{i}^{2}}{m_{i}}+\sum_{i<j}f_{ij}r_{ij}-3PV\right)\frac{\partial}{\partial p_{\epsilon}},
\end{equation}
\begin{align}
iL_{\text{NHC}} & =-\left(\frac{p_{\eta_{1}}}{Q_{1}}\right)\sum_{i=1}^{N}\boldsymbol{p}_{i}\cdot\frac{\partial}{\partial\boldsymbol{p}_{i}}+\sum_{j=1}^{M}\frac{p_{\eta_{j}}}{Q_{j}}\frac{\partial}{\partial\eta_{j}}\\
 & +\sum_{j=1}^{M-1}\left(G_{j}-\left(\frac{p_{\eta_{j+1}}}{Q_{j+1}}\right)p_{\eta_{j}}\right)\frac{\partial}{\partial p_{\eta_{j}}}+G_{M}\frac{\partial}{\partial p_{\eta_{M}}},\nonumber 
\end{align}
\begin{align}
iL_{\text{NHC'}} & =-\left(\frac{p_{\eta_{1}'}}{Q_{1}'}\right)p_{\epsilon}\frac{\partial}{\partial p_{\epsilon}}+\sum_{j=1}^{M'}\frac{p_{\eta_{j}'}}{Q_{j}'}\frac{\partial}{\partial\eta_{j}'}\\
 & +\sum_{j=1}^{M'-1}\left(G_{j}'-\left(\frac{p_{\eta_{j+1}'}}{Q_{j+1}'}\right)p_{\eta_{j}'}\right)\frac{\partial}{\partial p_{\eta_{j}'}}+G_{M'}'\frac{\partial}{\partial p_{\eta_{M'}'}}.\nonumber 
\end{align}
The total propagator (Eq.~\ref{eq:NPT_propagator_def}) is Trotter and Suzuki--Yoshida factorized as (see Eq.~\ref{eq:NVT_U_final}):
\begin{align}
U\left(\Delta t\right) & =\prod_{\alpha=1}^{n_{\text{SY}}}S_{\text{NHC'}}\left(w_{\alpha}\frac{\Delta t}{2}\right)\prod_{\alpha=1}^{n_{\text{SY}}}S_{\text{NHC}}\left(w_{\alpha}\frac{\Delta t}{2}\right)\\
\times & U_{2}'\left(\frac{\Delta t}{2}\right)U_{2}\left(\frac{\Delta t}{2}\right)U_{1}'\left(\Delta t\right)\nonumber \\
\times & U_{1}\left(\Delta t\right)U_{2}\left(\frac{\Delta t}{2}\right)U_{2}'\left(\frac{\Delta t}{2}\right)\nonumber \\
\times & \prod_{\alpha=1}^{n_{\text{SY}}}S_{\text{NHC}}\left(w_{\alpha}\frac{\Delta t}{2}\right)\prod_{\alpha=1}^{n_{\text{SY}}}S_{\text{NHC'}}\left(w_{\alpha}\frac{\Delta t}{2}\right)+O\left(\Delta t^{3}\right),\nonumber 
\end{align}
where the higher-order Suzuki--Yoshida decomposition is applied to both the particle- and barostat-coupled thermostat chains, as in Sec.~\ref{subsec:A-Symplectic-Integrator} (see Eq.~\ref{eq:NVT_U_final}); $S_{\text{NHC}}$ is the approximant defined below Eq.~\ref{eq:UNHC_SY}, and $S_{\text{NHC'}}$ is the analogous approximant of the barostat-coupled chain, defined below.
Each propagator is defined from its Liouville operator as $U_{x}\left(\Delta t\right)=\exp\left(iL_{x}\Delta t\right)$, for $x=1,1',2,2',\text{NHC},\text{NHC'}$.
Using the operator identities of Eqs.~\ref{eq:exp_id}--\ref{eq:translation}, we obtain the following closed-form expressions

\begin{align}
U_{1}\left(\Delta t\right)\boldsymbol{r}_{i} & =
\boldsymbol{r}_{i}e^{\frac{p_{\epsilon}}{W}\Delta t}
\nonumber \\
 & \quad+\frac{\boldsymbol{p}_{i}}{m_{i}}\Delta t\left(\frac{e^{\frac{p_{\epsilon}}{W}\Delta t}-1}{\frac{p_{\epsilon}}{W}\Delta t}\right),
\label{eq:u1_npt}
\end{align}
\begin{equation}
U_{1}'\left(\Delta t\right)\epsilon=\epsilon+\Delta t\frac{p_{\epsilon}}{W},
\end{equation}
\begin{align}
U_{2}\left(\Delta t\right)\boldsymbol{p}_{i} & =
\boldsymbol{p}_{i}e^{-\frac{\alpha p_{\epsilon}}{W}\Delta t}
\nonumber \\
 & \quad+\Delta t\boldsymbol{f}_{i}\left(\frac{1-e^{-\frac{\alpha p_{\epsilon}}{W}\Delta t}}{\frac{\alpha p_{\epsilon}}{W}\Delta t}\right),
\label{eq:u2_npt}
\end{align}
\begin{align}
U_{2}'\left(\Delta t\right)p_{\epsilon} & =p_{\epsilon}
\nonumber \\
 & \quad+\left(\alpha\sum_{i}\frac{p_{i}^{2}}{m_{i}}+\sum_{i<j}f_{ij}r_{ij}-3PV\right)\Delta t.
\end{align}
The particle-coupled NHC propagator $U_{\text{NHC}}$ is given in Eqs.~\ref{eq:UNHC}--\ref{eq:U4}, and is written in closed form in Eqs.~\ref{eq:U3_closed_form}--\ref{eq:U4M_closed_form}. Similarly, the barostat-coupled NHC propagator $U_{\text{NHC'}}$ is Trotter factorized as:

\begin{equation}
\begin{split}
U_{\text{NHC'}}\left(\Delta t\right)=
 & U'_{4,\text{out}}\left(\frac{\Delta t}{2}\right)U_{3}'\left(\Delta t\right)
U'_{4,\text{in}}\left(\frac{\Delta t}{2}\right) \\
 & +O\left(\Delta t^{3}\right),
\end{split}
\end{equation}
and $S_{\text{NHC'}}\left(\Delta t\right)\equiv U'_{4,\text{out}}\left(\frac{\Delta t}{2}\right)U_{3}'\left(\Delta t\right)U'_{4,\text{in}}\left(\frac{\Delta t}{2}\right)$ denotes the corresponding symmetric second-order approximant,
where
\begin{align}
U_{3}'\left(\Delta t\right) & =
\exp\left(-\Delta t\left(\frac{p_{\eta_{1}'}}{Q_{1}'}\right)p_{\epsilon}\frac{\partial}{\partial p_{\epsilon}}\right)
\nonumber \\
 & \quad\times\prod_{j=1}^{M'}\exp\left(\Delta t\frac{p_{\eta_{j}'}}{Q_{j}'}\frac{\partial}{\partial\eta_{j}'}\right),
\end{align}
which is written in closed form as:

\begin{align}
U_{3}'\left(\Delta t\right)\left(\begin{array}{c}
p_{\epsilon}\\
\eta_{j}'
\end{array}\right) & =\left(\begin{array}{c}
p_{\epsilon}\exp\left(-\Delta t\frac{p_{\eta_{1}'}}{Q_{1}'}\right)\\
\eta_{j}'+\frac{p_{\eta_{j}'}}{Q_{j}'}\Delta t
\end{array}\right).
\end{align}
The propagators $U'_{4,\text{in}}\left(\Delta t\right)=\prod_{j=1}^{M'}U'_{4,j}\left(\Delta t\right)$ and $U'_{4,\text{out}}\left(\Delta t\right)=\prod_{j=M'}^{1}U'_{4,j}\left(\Delta t\right)$ are ordered products of
\begin{equation}
U'_{4,j}\left(\Delta t\right)=\begin{cases}
\exp\left(\Delta t\left(G'_{j}-\left(\frac{p_{\eta_{j+1}'}}{Q_{j+1}'}\right)p_{\eta_{j}'}\right)\frac{\partial}{\partial p_{\eta_{j}'}}\right), & j<M'\\
\exp\left(\Delta tG'_{M'}\frac{\partial}{\partial p_{\eta_{M'}'}}\right). & j=M'
\end{cases}
\end{equation}
Using the operator identity of Eq.~\ref{eq:exp_id}, for $j=1,\ldots,M'-1$, we find:
\begin{align}
U'_{4,j}\left(\Delta t\right)p_{\eta_{j}'} & =
\begin{array}{c}
p_{\eta_{j}'}e^{-\frac{p_{\eta_{j+1}'}}{Q_{j+1}'}\Delta t}
+\Delta tG'_{j}\left(\frac{1-e^{-\frac{p_{\eta_{j+1}'}}{Q_{j+1}'}\Delta t}}{\frac{p_{\eta_{j+1}'}}{Q_{j+1}'}\Delta t}\right)
\end{array},
\label{eq:u4jnpt}
\end{align}
 and for $j=M'$, we have (see Eq.~\ref{eq:translation}):
\begin{equation}
U'_{4,M'}\left(\Delta t\right)p_{\eta_{M'}'}=p_{\eta_{M'}'}+\Delta tG'_{M'}.\label{eq:U4M_closed_form-1}
\end{equation}
To avoid numerical problems, the approximation of Eq.~\ref{eq:taylor_approx} is again used for $\left|x\right|<10^{-3}$ in Eqs.~\ref{eq:u1_npt}, \ref{eq:u2_npt}, and \ref{eq:u4jnpt} with $x=p_{\epsilon}\Delta t/W$, $x=\alpha p_{\epsilon}\Delta t/W$, and $x=p_{\eta_{j+1}'}\Delta t/Q_{j+1}'$, respectively; in Eq.~\ref{eq:u1_npt}, the factor is first rewritten with the identity $\left(e^{x}-1\right)/x=e^{x}\left(1-e^{-x}\right)/x$, which is the form evaluated by the code.

\subsection{Thermal expansion coefficient}

The volumetric thermal expansion coefficient follows from the volume--enthalpy cross-fluctuations in the NPT ensemble~\cite{allen2017computer}:

\begin{equation}
\begin{split}
\alpha_{V}\equiv
  \frac{1}{\left\langle V\right\rangle }\left(\frac{\partial\left\langle V\right\rangle }{\partial T}\right)_{P}  =\frac{\left\langle \Delta V\Delta\left(\mathcal{H}+PV\right)\right\rangle }{k_{B}T^{2}\left\langle V\right\rangle }.
\end{split}
\label{eq:alpha_v}
\end{equation}

\subsection{Elastic constants}

A formula for the elastic constants in the NPT ensemble was derived in Ref.~\cite{lips2018stress} from the ensemble-transformation formula~\cite{lebowitz1967ensemble,allen2017computer,lips2018stress}
\begin{equation}
\begin{split}
\left\langle \Delta\mathcal{A}\Delta\mathcal{B}\right\rangle _{F}=
 & \left\langle \Delta\mathcal{A}\Delta\mathcal{B}\right\rangle _{f} \\
 & -k_{B}T\left(\frac{\partial f}{\partial F}\right)\left(\frac{\partial}{\partial f}\left\langle \mathcal{A}\right\rangle _{f}\right)\left(\frac{\partial}{\partial f}\left\langle \mathcal{B}\right\rangle _{f}\right),
\end{split}
\end{equation}
where $f$ denotes the extensive variable held fixed in one ensemble (here the volume) and $F$ the conjugate intensive variable defining the other (here the pressure).
\rev{Applying it to the Born-stress fluctuation term in Eq.~\ref{eq:elastic_micro}, with the volume fluctuating at fixed cell shape, gives~\cite{lips2018stress} (\ref{app:npt-elastic})}
\begin{align}
{\color{blue}C_{\alpha\beta\gamma\delta}} & {\color{blue}=\left\langle C_{\alpha\beta\gamma\delta}^{B}\right\rangle
-\frac{\left\langle V\right\rangle }{k_{B}T}\Big[\left\langle \sigma_{\alpha\beta}'\sigma_{\gamma\delta}'\right\rangle
-\left\langle \sigma_{\alpha\beta}'\right\rangle \left\langle \sigma_{\gamma\delta}'\right\rangle \Big]}
\nonumber \\
 & {\color{blue}\quad+\left\langle \frac{1}{V}\right\rangle Nk_{B}T\left(\delta_{\alpha\gamma}\delta_{\beta\delta}+\delta_{\alpha\delta}\delta_{\beta\gamma}\right)
+K\delta_{\alpha\beta}\delta_{\gamma\delta},}
\label{eq:elastic_micro-1}
\end{align}
\rev{where $\left\langle \cdot\right\rangle $ represents the NPT ensemble average, $\sigma'_{\alpha\beta}\equiv\sigma^{B}_{\alpha\beta}-(Nk_BT/V)\,\delta_{\alpha\beta}$ is the Born stress with the instantaneous ideal-gas pressure subtracted, and the bulk modulus is given by:}
\begin{equation}
{\color{blue}K=k_{B}T\frac{\left\langle V\right\rangle }{\left\langle \Delta V^{2}\right\rangle }.}
\label{eq:K_npt}
\end{equation}
\rev{Equation~\ref{eq:elastic_micro-1} assumes cubic symmetry, which keeps the stress hydrostatic as the volume changes, and \ref{app:npt-elastic} gives the general fixed-shape form.}

\section{Results}

The NVT and NPT formulations above were applied to crystalline Cu--Zn alloys.
This section presents the workflow for a representative alloy, tests the method over a range of compositions and temperatures, examines configurational temperature as an equilibration diagnostic, and quantifies the computational cost.

All simulations used a molecular-dynamics code that implements the reversible Nos\'e--Hoover-chain propagators of Secs.~\ref{Sec:NVT} and \ref{Sec:NPT}.
The computationally intensive routines, including time integration, EAM force evaluation, pressure-tensor evaluation, Born elastic-constant evaluation, and configurational-temperature estimation, are written in C++.
Python bindings set up simulations, run parameter sweeps, and generate figures.

The Cu--Zn alloy calculations, including the 0~at.\% Zn (pure Cu) points in the composition and elastic figures, used the EAM potential of Clement and Auger~\cite{Clement_2023}, retrieved from the NIST Interatomic Potentials Repository~\cite{becker2013considerations, hale2018evaluating}.
The single-component Cu potential of Mishin \textit{et al.}~\cite{mishin2001structural} was used only for the runtime-scaling rows labeled~(s).
\rev{The ternary Ni--Al--Co validation test used the potential of Purja Pun \textit{et al.}~\cite{purjapun2015interatomic} (\ref{app:validation}).}

Unless otherwise stated, the systems contained 500 atoms initially placed on an ideal face-centered cubic lattice.
\rev{In each alloy cell, $\mathrm{round}(cN)$ Zn atoms, with $c$ the Zn fraction, occupy random lattice sites without imposed short-range order, so each cell is one realization of an ideal random solid solution.}
\rev{A fixed seed gives all temperatures of a composition the same Zn arrangement, and the effect of the arrangement was sampled separately (Sec.~\ref{subsec:uncertainty}).}
The initial velocities were sampled from a Maxwell--Boltzmann distribution at the target temperature, and the total momentum was then set to zero, consistent with the $g=3(N-1)$ convention of Eq.~\ref{eq:temp_kin}.
Periodic boundary conditions were applied in all directions.
The equations of motion were integrated with a \rev{time step} of 2~fs.
A timestep sweep from 0.2 to 10~fs at one state point (6 at.\% Zn at 300~K, NPT) verified this choice: at 2~fs, the tightly converged Born and ideal-gas contributions match the small-timestep reference to better than 0.02\%, and a systematic offset (${\sim}0.1\%$) appears only at 10~fs (Fig.~\ref{fig:timestep-convergence}(a)).
Each production run consisted of $5\times10^4$ equilibration steps followed by $1\times10^5$ sampling steps.
The Nos\'e--Hoover thermostat chain length was $M=10$, with a relaxation time $\tau_T=50$~fs.
The NPT calculations used the isotropic barostat described in Sec.~\ref{Sec:NPT} at zero applied pressure, with a barostat relaxation time $\tau_P=500$~fs and a barostat-coupled thermostat chain length $M'=10$.
\rev{All NPT elastic constants are evaluated with Eq.~\ref{eq:elastic_micro-1}.}
Interatomic forces were evaluated using a neighbor list.
The potential cutoff was 6.8~\AA, and the neighbor list extended to 1.2 times this cutoff (8.16~\AA, corresponding to a 1.36~\AA{} skin) and was rebuilt every 20 steps.

Each point in the composition and temperature sweeps below comes from a single production run.
The statistical uncertainty of the elastic constants, and the convergence properties that set it, are quantified in Sec.~\ref{subsec:uncertainty}.

\subsection{Complete workflow for 6 at.\% Zn at 300~K\label{subsec:workflow-6pct}}

A single calculation for $\alpha$-brass with 6 at.\% Zn at $T=300$~K shows the workflow used throughout; \ref{app:workflow} gives a graphical summary.
\rev{This calculation is distributed with the code as benchmark Z1 (\ref{app:benchmarks}).}
An NPT run first equilibrates the lattice volume at zero pressure.
The resulting box length is then used in an NVT run that evaluates the Born, stress-fluctuation, and ideal-gas contributions to the elastic constants.

\begin{figure*}[t]
\centering
\includegraphics[width=0.9\textwidth]{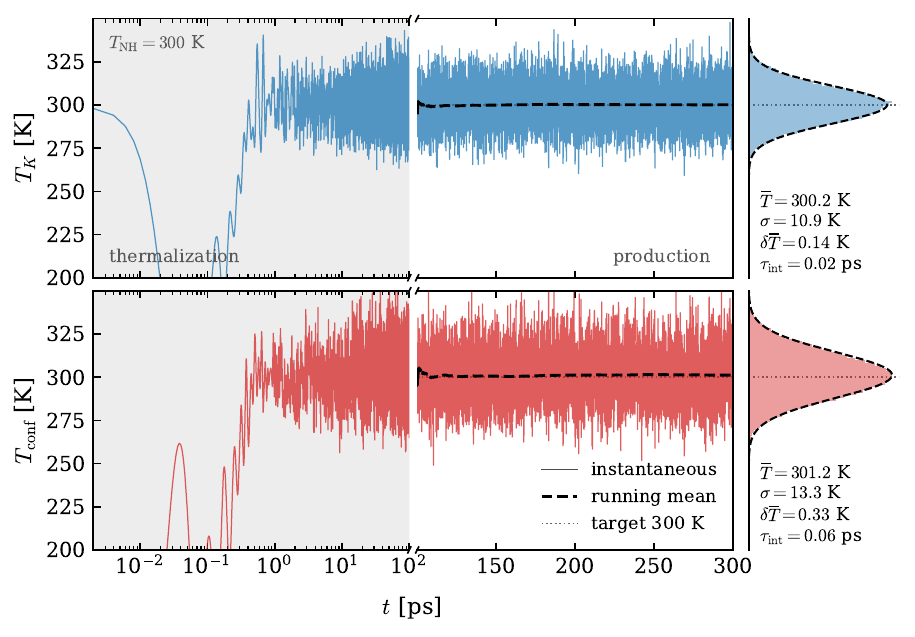}
\caption{Kinetic temperature $T_K$ (top) and configurational temperature $T_{\mathrm{conf}}$ (bottom) in an NPT molecular-dynamics simulation of 6 at.\% Zn $\alpha$-brass at $T=300$~K and zero applied pressure. Each row shows the instantaneous estimator and its running average over the production phase; the time axis is logarithmic during thermalization (shaded) and linear during production. The panels on the right show the production-phase distributions with Gaussian fits; the mean and standard deviation are annotated.
\rev{Here $\sigma$ is the per-step standard deviation, and $\delta\overline{T}$ is the block-averaged standard error of the mean, with integrated autocorrelation time $\tau_{\mathrm{int}}$.}
The dotted line marks the thermostat target temperature.}
\label{fig:temp-hist}
\end{figure*}

Figure~\ref{fig:temp-hist} shows the kinetic and configurational temperatures for the representative NPT run.
After an initial transient (Sec.~\ref{subsec:tconf-results}), both estimators fluctuate around the imposed thermostat temperature.

\begin{figure*}[htbp]
\centering
\includegraphics[width=0.9\textwidth]{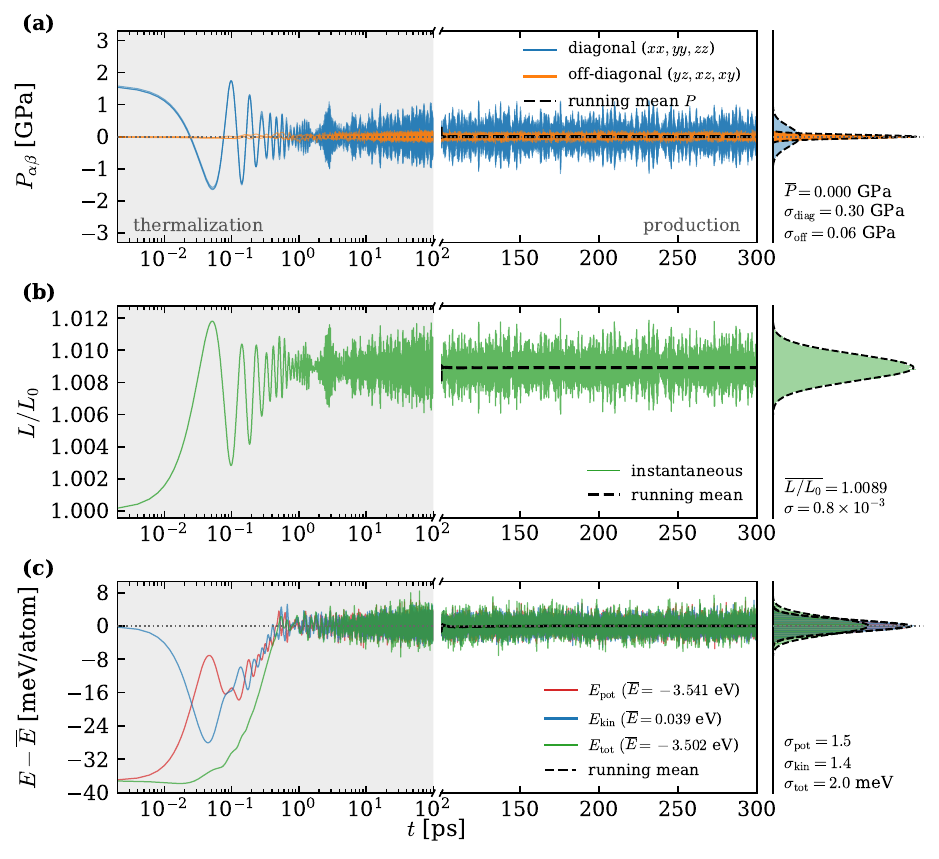}
\caption{NPT molecular-dynamics characterization of 6 at.\% Zn $\alpha$-brass at 300~K and zero applied pressure.
(a) Pressure-tensor components, grouped into diagonal and off-diagonal families; the dashed line is the running mean of the instantaneous pressure, which converges to zero.
(b) Normalized box length with its running mean.
(c) Energy components per atom, shown as deviations from their production means (quoted in the legend); the running means of the deviations converge to zero.
Time axes are logarithmic during thermalization (shaded) and linear during production. The panels on the right show the production-phase distributions with Gaussian fits; in (a) the histogram pools the diagonal and off-diagonal families, whose widths are annotated separately.}
\label{fig:npt-characterization}
\end{figure*}

Figure~\ref{fig:npt-characterization} shows the NPT equilibration in detail.
The pressure-tensor components fluctuate around zero applied pressure after equilibration, and the running mean of the instantaneous pressure converges to zero.
The normalized box length reaches a stationary distribution, giving the zero-pressure volume used for the subsequent NVT elastic-constant calculation.
The energy components are stationary after the early relaxation stage.

\begin{figure*}[tbp]
\centering
\includegraphics[width=0.9\textwidth]{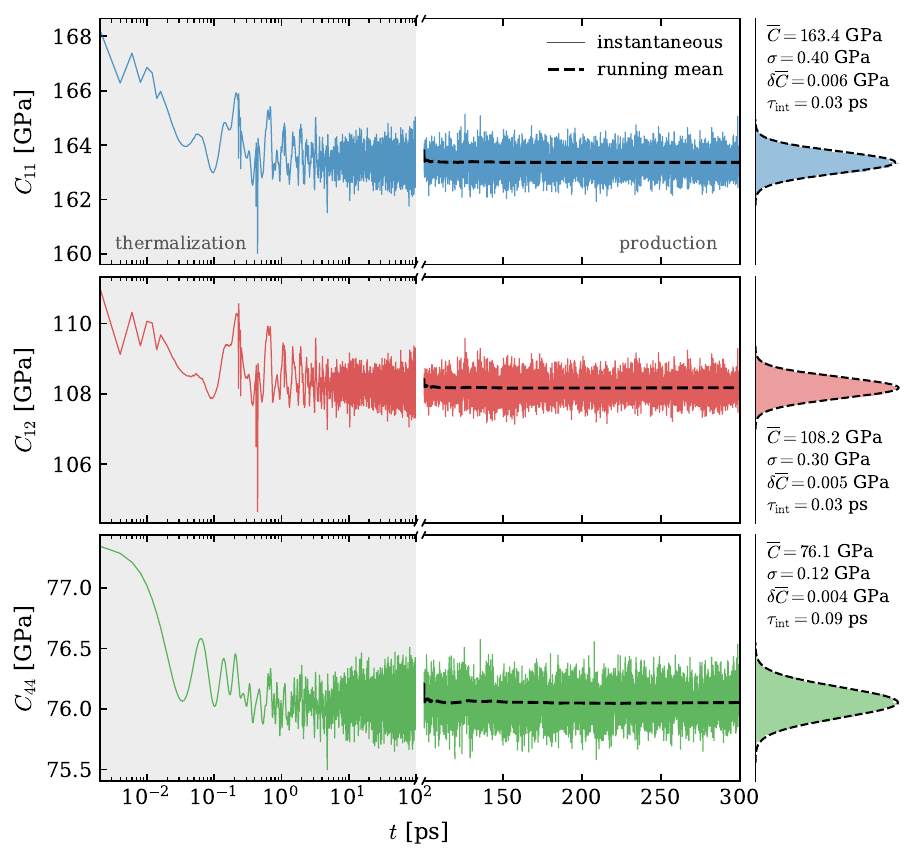}
\caption{Convergence and distribution of the Born contributions to $C_{11}$, $C_{12}$, and $C_{44}$ in an NVT simulation of 6 at.\% Zn $\alpha$-brass at $T=300$~K. Each row shows the instantaneous estimator and its running average over the production phase; the time axis is logarithmic during thermalization (shaded) and linear during production. The panels on the right show the production-phase distributions with Gaussian fits; the mean and standard deviation are annotated.
\rev{As in Fig.~\ref{fig:temp-hist}, $\sigma$ is the per-step standard deviation, $\delta\overline{C}$ the standard error of the mean (below 0.01~GPa), and $\tau_{\mathrm{int}}$ the autocorrelation time.}
The simulation volume corresponds to the zero-pressure equilibrium volume obtained from the NPT calculation.}
\label{fig:born-elastic-convergence}
\end{figure*}

\begin{figure*}[tbp]
\centering
\includegraphics[width=0.9\textwidth]{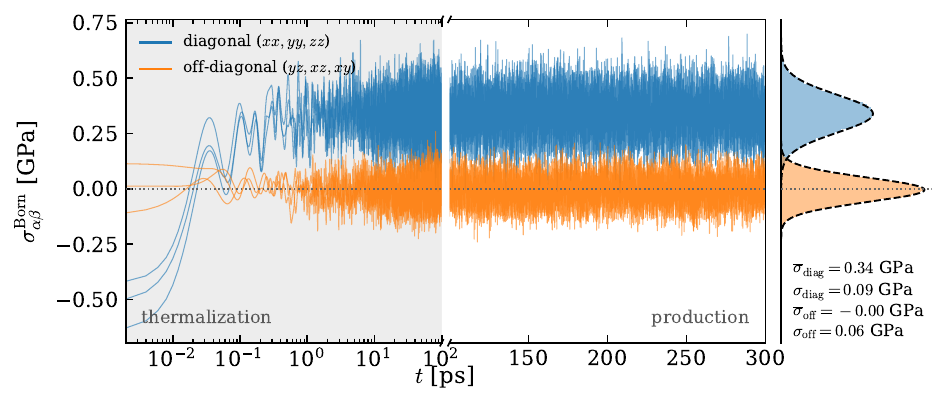}
\caption{Born stress fluctuations in an NVT simulation of 6 at.\% Zn $\alpha$-brass at $T=300$~K. The six independent components of the instantaneous Born stress tensor are grouped into diagonal and off-diagonal families; the time axis is logarithmic during thermalization (shaded) and linear during production. The panels on the right show the pooled production-phase distribution of each family with Gaussian fits; the family means and standard deviations are annotated. The simulation volume was chosen such that the total pressure vanishes.}
\label{fig:born_stress_tensor}
\end{figure*}

Figures~\ref{fig:born-elastic-convergence} and \ref{fig:born_stress_tensor} show the corresponding NVT elastic-constant analysis at the zero-pressure volume obtained from the NPT run.
The running averages of the Born elastic constants $C_{11}^{B}$, $C_{12}^{B}$, and $C_{44}^{B}$ converge rapidly compared with the full trajectory length.
The Born stress tensor fluctuates around the values dictated by cubic symmetry.
The diagonal components are finite and statistically equivalent, as expected for cubic symmetry, while the off-diagonal components are centered close to zero.
As an independent cross-check, we computed the Born elastic constants at this state point in a separate NPT simulation using the LAMMPS \texttt{compute born/matrix} command~\cite{clavier2023computation}, which evaluates the EAM Born matrix by numerical finite differences.
The converged values of $C_{11}^{B}$, $C_{12}^{B}$, and $C_{44}^{B}$ from LAMMPS agree with the closed-form results of the present code to better than 0.02\%.

\begin{figure}[tbp]
\centering
\includegraphics[width=0.95\columnwidth]{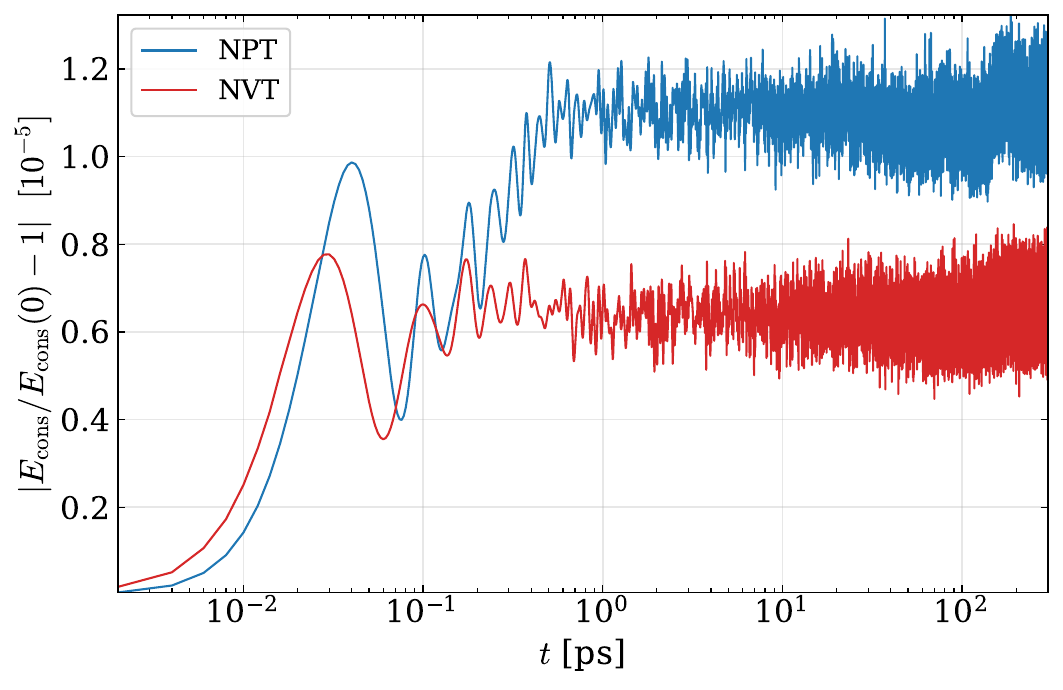}
\caption{Relative error between the instantaneous conserved energy and the initial value for representative NPT and NVT molecular-dynamics simulations of 6 at.\% Zn $\alpha$-brass at $T=300$~K and zero applied pressure.
The NVT calculation uses the equilibrium volume obtained from the NPT run.
In both ensembles, the conserved quantity remains bounded over the full trajectory with no systematic drift.}
\label{fig:conservation}
\end{figure}

Conservation of the extended Hamiltonian directly tests the integrators.
Figure~\ref{fig:conservation} shows the relative deviation of the conserved quantity for the representative NPT and NVT simulations.
In both ensembles, the conserved quantity remains bounded over the full trajectory, with no systematic drift on the simulation timescale.

\subsection{Elastic constants across compositions and temperatures\label{subsec:elastic-sweeps}}

\begin{figure*}[t]
\centering
\begin{subfigure}[b]{0.24\textwidth}
\centering
\includegraphics[width=\linewidth]{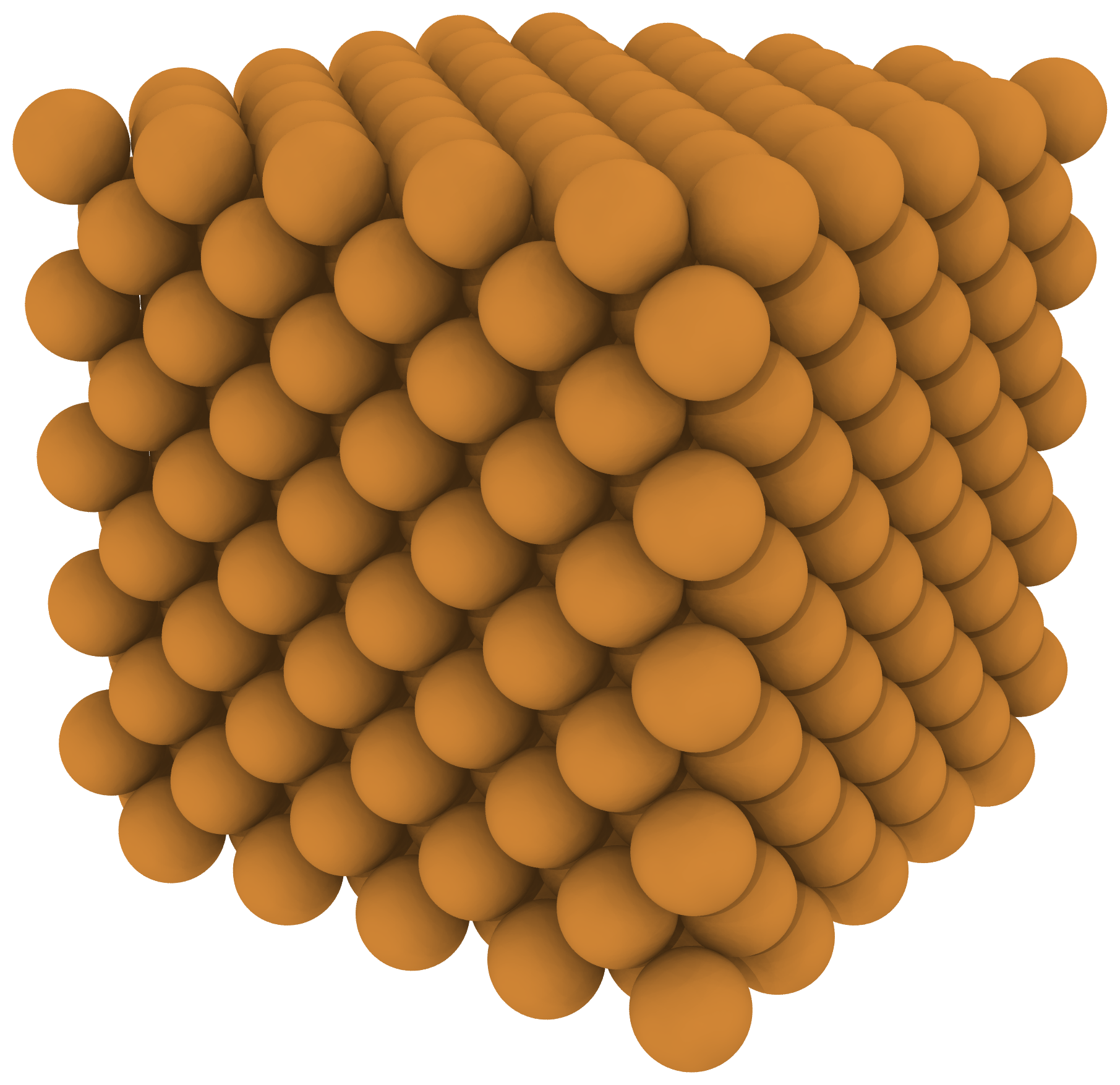}
\caption{0 at.\% Zn}
\end{subfigure}
\hfill
\begin{subfigure}[b]{0.24\textwidth}
\centering
\includegraphics[width=\linewidth]{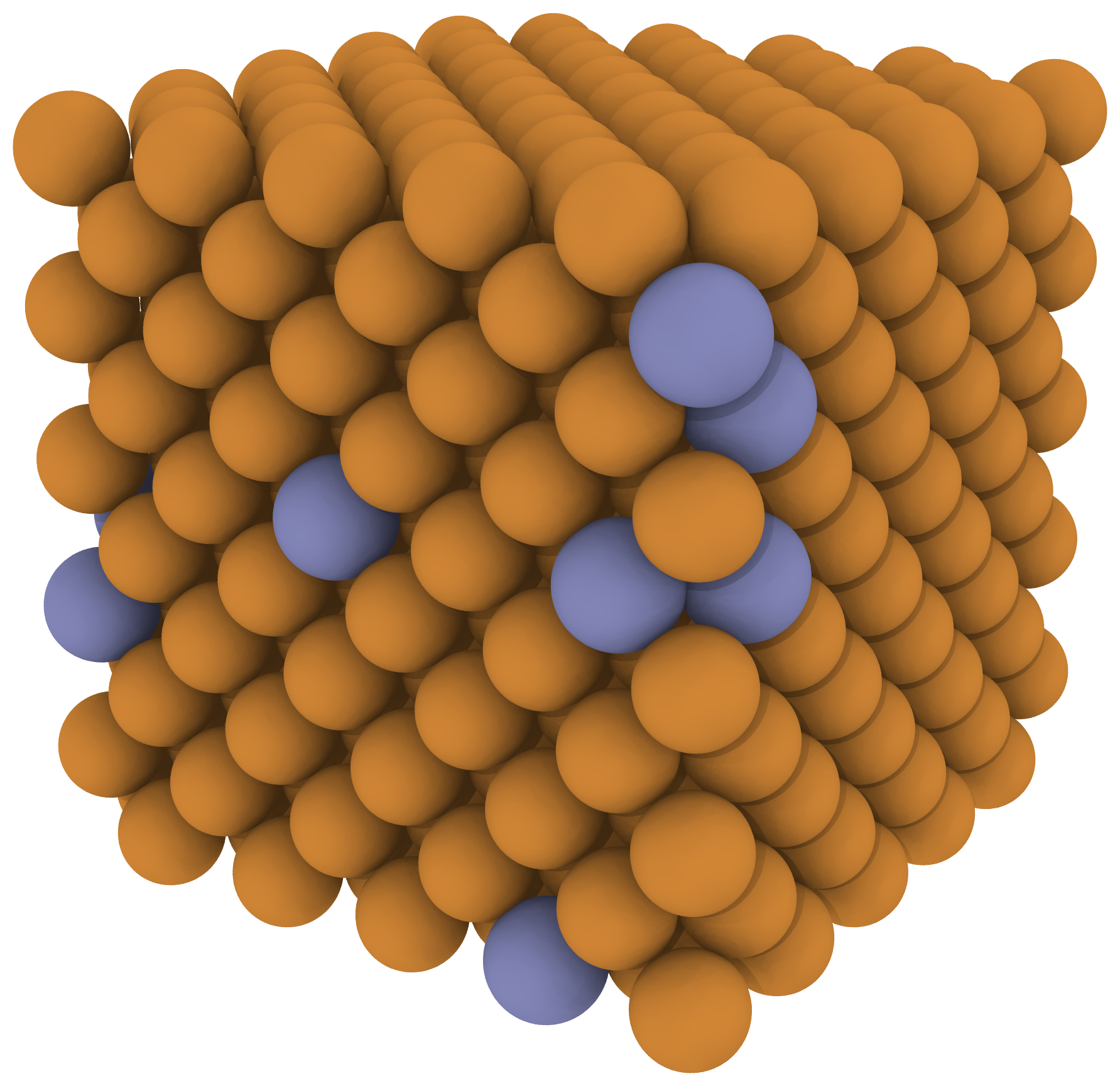}
\caption{6 at.\% Zn}
\end{subfigure}
\hfill
\begin{subfigure}[b]{0.24\textwidth}
\centering
\includegraphics[width=\linewidth]{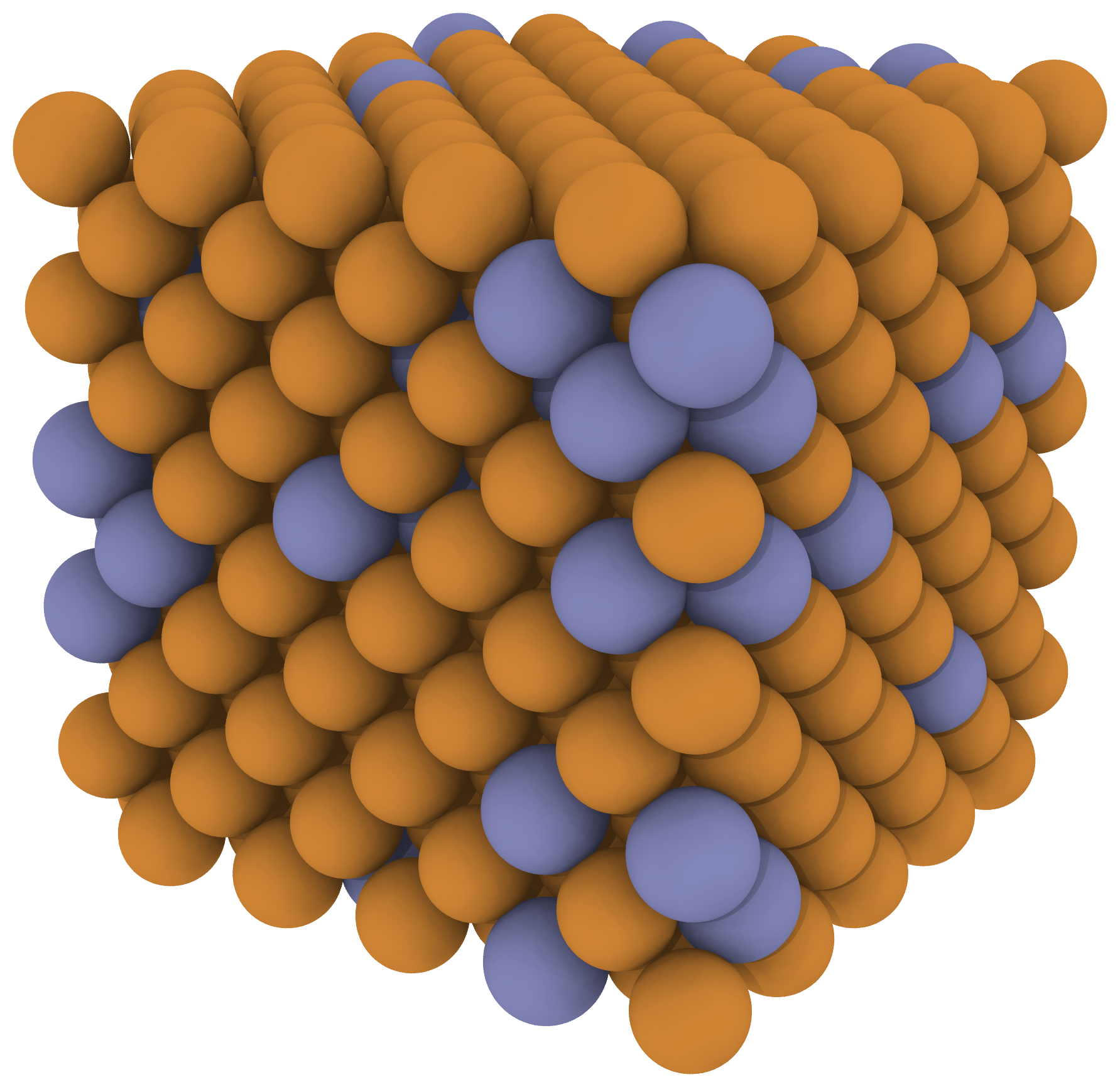}
\caption{17 at.\% Zn}
\end{subfigure}
\hfill
\begin{subfigure}[b]{0.24\textwidth}
\centering
\includegraphics[width=\linewidth]{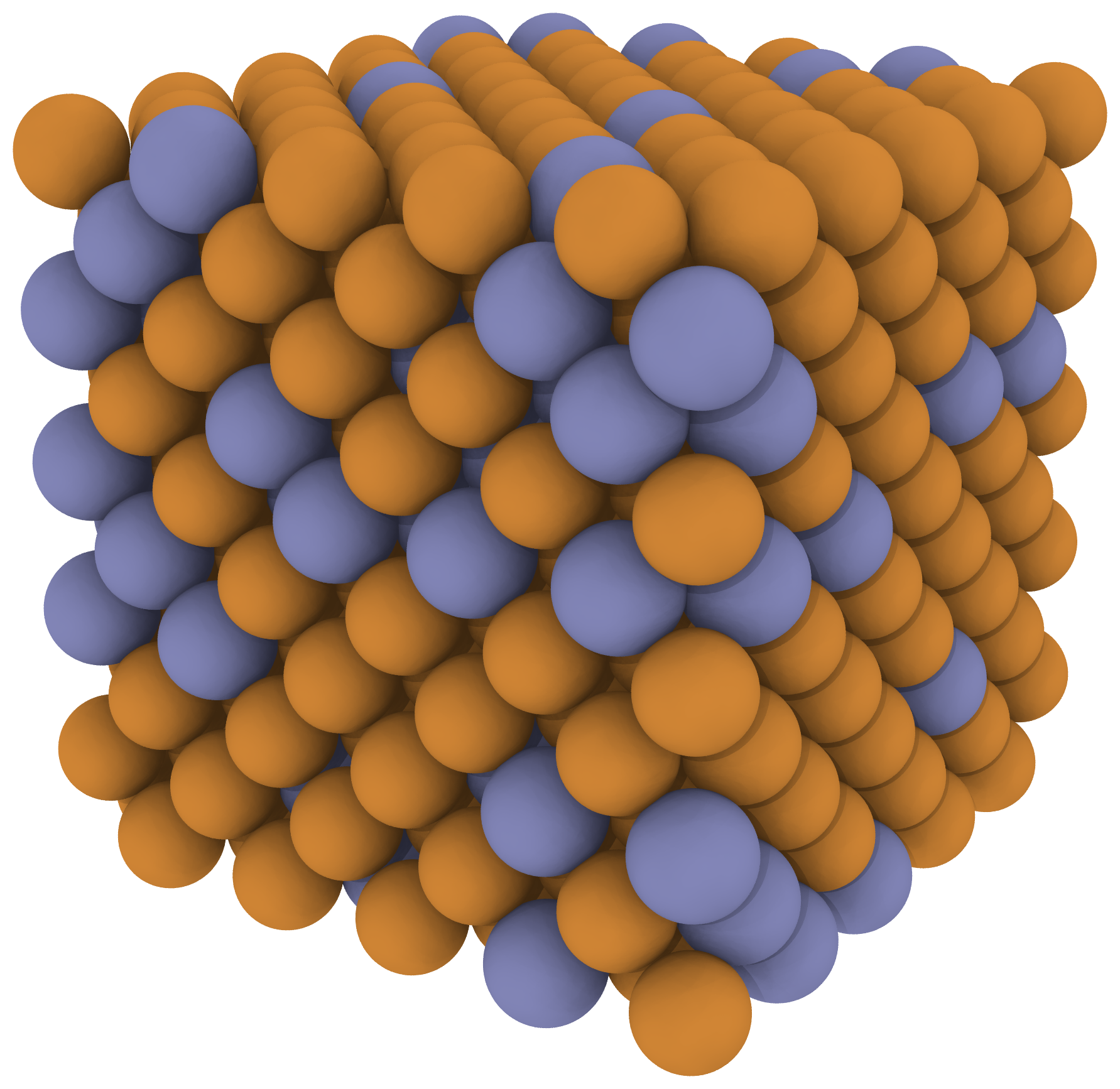}
\caption{30 at.\% Zn}
\end{subfigure}
\caption{Atomic configurations of the simulated $\alpha$-brass alloys at increasing Zn concentration. Each panel shows a 500-atom random fcc solid solution. Cu atoms are orange; Zn atoms are purple.}
\label{fig:atomic_configurations}
\end{figure*}

The same NPT/NVT workflow was applied over a range of temperatures and Zn concentrations.
Figure~\ref{fig:atomic_configurations} shows atomic configurations of the simulated $\alpha$-brass alloys at four representative Zn concentrations.
The NPT calculations supply the equilibrium volume for the NVT elastic-constant calculation at each state point.

\begin{figure}[tbp]
\centering
\includegraphics[width=0.95\columnwidth]{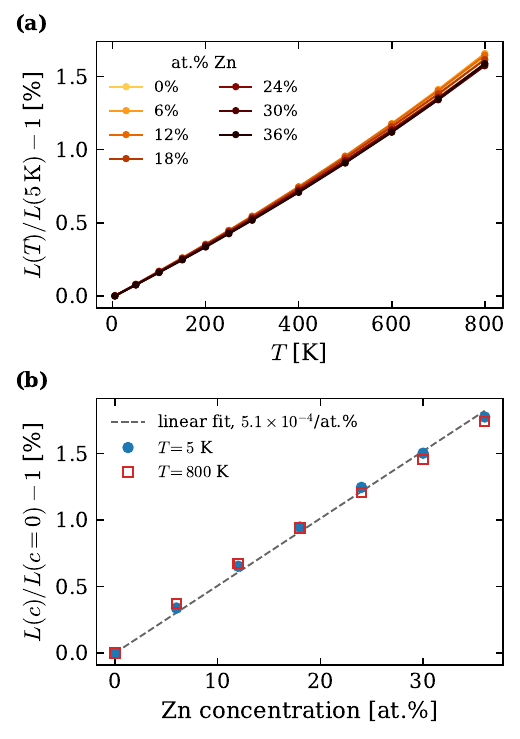}
\caption{Lattice strain of $\alpha$-brass, separated into its two contributions.
(a) Thermal strain at fixed composition, $L(T)/L(5\,\mathrm{K})-1$, for each Zn concentration.
(b) Compositional dilation at fixed temperature, $L(c)/L(c{=}0)-1$, at 5~K (filled circles) and 800~K (open squares); the dashed line is a linear fit to the 5~K data with slope $5.1\times10^{-4}$ per at.\% Zn.}
\label{fig:box-size}
\end{figure}

Figure~\ref{fig:box-size} separates the lattice strain of $\alpha$-brass into its thermal and compositional contributions.
The thermal strain at fixed composition (Fig.~\ref{fig:box-size}a) is nearly independent of the Zn content, with a slight decrease at high concentrations visible above ${\sim}500$~K; its slope determines the linear thermal expansion coefficient.
The compositional dilation at fixed temperature (Fig.~\ref{fig:box-size}b) grows linearly with the Zn concentration, with a fitted slope of $5.1\times10^{-4}$ per at.\% Zn, and is nearly temperature independent between 5 and 800~K.
The sweep extends to 36 at.\% Zn, at the upper edge of the experimental $\alpha$-phase solubility range; the simulated cells remain single-phase random fcc solid solutions by construction.
We extract the volumetric thermal expansion coefficient with two independent estimators: a linear fit of $L(T)$ over 250--500~K, $\alpha_V=3(dL/dT)/L$, and the enthalpy--volume fluctuation formula (Eq.~\ref{eq:alpha_v}) at 300~K.
Both estimators give $\alpha_V\approx55$--$60\times10^{-6}$~K$^{-1}$ across 0--36 at.\% Zn, inside the experimental range of $54$--$62\times10^{-6}$~K$^{-1}$ for $\alpha$-brass~\cite{smithells2004physical}, although the simulated composition dependence differs from the experimental trend.
The agreement between the two $\alpha_V$ estimators validates the implementation; the residual deviation is a property of the potential and is not pursued here.

\begin{figure}[tbp]
\centering
\includegraphics[width=0.98\columnwidth]{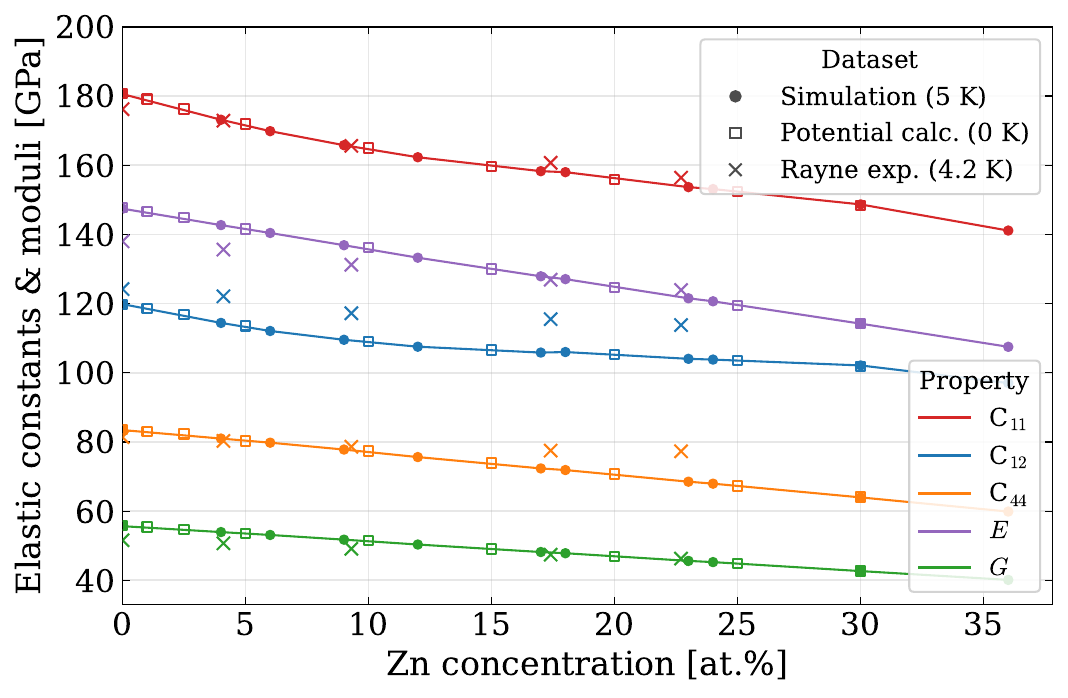}
\caption{Elastic constants and moduli of $\alpha$-brass versus Zn concentration. Marker styles denote the dataset, and colors denote the elastic properties: the single-crystal constants $C_{11}$, $C_{12}$, and $C_{44}$, the Young's modulus $E$, and the shear modulus $G$ (see legends). The experimental values are Rayne's 4.2~K measurements~\cite{rayne1959elastic}.
\rev{Simulation points are 5~K NVT runs (500 atoms), whose per-run standard errors (Sec.~\ref{subsec:uncertainty}), at most 0.30~GPa, are smaller than the symbols.
Open squares are 0~K constants of the same potential from the NIST repository~\cite{becker2013considerations,hale2018evaluating}, with $E$ and $G$ from the same average.}}
\label{fig:GE_brass}
\end{figure}

Using the NVT fluctuation formula, we determine the full elasticity tensor and the corresponding elastic moduli.
The code computes and reports the full tensor; the polycrystalline moduli quoted below are obtained from the single-crystal constants in post-processing, using the Voigt--Reuss--Hill averaging scheme~\cite{hill1952elastic}.
Figure~\ref{fig:GE_brass} shows the elastic constants and moduli as a function of Zn concentration for $\alpha$-brass.
Table~\ref{tab:elastic-avg} compares the calculated 5~K elastic constants with the 0~K reference values reported for the same potential \cite{Clement_2023} in the NIST Interatomic Potentials Repository~\cite{becker2013considerations,hale2018evaluating} for the ordered $\mathrm{L}1_0$ (CuZn) and $\mathrm{L}1_2$ (CuZn$_3$) structures.
The table also lists the published 0~K values for the $\mathrm{L}1_2$ Cu$_3$Zn structure from the potential publication~\cite{Clement_2023}.
The agreement is close for all three structures: CuZn ($\mathrm{L}1_0$), CuZn$_3$ ($\mathrm{L}1_2$), and Cu$_3$Zn ($\mathrm{L}1_2$).
The 5~K values lie systematically below the 0~K references by up to ${\sim}0.2\%$, beyond the quoted standard errors; this offset is the expected classical thermal softening between 0 and 5~K, not a discrepancy.
Because the isotropic barostat cannot relax the $c/a$ ratio of the tetragonal $\mathrm{L}1_0$ cell \rev{(Sec.~\ref{subsec:uncertainty})}, that cell was initialized with the exact 0~K lattice parameters reported in the NIST repository; the residual stress anisotropy in the NVT production runs was verified to be below 0.005~GPa, negligible on the scale of the elastic constants.
These ordered structures lie outside the $\alpha$-brass composition range for which the potential was fitted.
The comparison, therefore, tests the Born and stress-fluctuation implementation at low temperature, not the potential's physical accuracy.

\rev{For ternary Ni$_{80}$Al$_{10}$Co$_{10}$ at 300~K with the potential of Ref.~\cite{purjapun2015interatomic}, the full elastic constants agree with LAMMPS within 0.08\% and two standard errors (Table~\ref{tab:B6-ternary}, \ref{app:validation}).}

The simulated moduli deviate by up to \rev{${\sim}10\%$} from Rayne's 4.2~K experimental measurements \cite{rayne1959elastic}.
The simulations are classical: zero-point motion is absent, and the low-temperature approach to the athermal limit is linear in $T$ rather than flattening below the Debye temperature (${\sim}345$~K for Cu).
\rev{A heuristic Debye estimate places the zero-point correction to the low-temperature elastic moduli at a few percent.}
\rev{The classical softening between 0 and 5~K does not bound this correction.}
The neglect of quantum statistics affects the low-temperature comparison with experiment, but not the validation against the 0~K reference values, which are static-lattice results for the same potential.
This deviation is consistent with the baseline accuracy of the EAM potential itself, rather than with a numerical error in the molecular-dynamics procedure.
The potential's authors reported a deviation of similar magnitude from the same measurements, concentrated in $C_{12}$ at high Zn content~\cite{Clement_2023}.

The experimental crosses correspond to the compositions in Rayne's Table~I (0, 4.1, 9.3, 17.4, and 22.7 at.\% Zn), plotted at their rounded values; the simulated compositions do not exactly match them.
Rayne's ultrasonic moduli are adiabatic, whereas the fluctuation formulas give isothermal constants.
The two coincide for the shear modulus and for $C_{11}-C_{12}$.
For $C_{11}$ and $C_{12}$, the two differ by the additive amount $B_{T}\left(C_{p}/C_{V}-1\right)$, and the bulk modulus by the factor $C_{p}/C_{V}$: negligible at the 5~K validation point and ${\sim}3\%$ near 300~K, well below the ${\sim}10\%$ deviation attributed to the potential.

\begin{table}[tbp]
\centering
\caption{Elastic constants (GPa) of the ordered CuZn
($\mathrm{L}1_0$), CuZn$_3$ ($\mathrm{L}1_2$), and Cu$_3$Zn
($\mathrm{L}1_2$) structures: $0$~K reference values for the
Clement and Auger potential, as reported in the NIST Interatomic
Potentials Repository~\cite{becker2013considerations,hale2018evaluating}
(CuZn and CuZn$_3$) and in the potential
publication~\cite{Clement_2023} (Cu$_3$Zn), compared with $5$~K
molecular-dynamics results. The simulation values are means over nine
independent replicas with different initial-velocity seeds. Numbers in
parentheses denote the standard error of the mean,
$\sigma/\sqrt{N}$, in the last quoted digits. Each replica was first
equilibrated in the NPT ensemble at zero pressure and then sampled in
the NVT ensemble at the resulting mean volume.
The $\mathrm{L}1_0$ cell contains 512 atoms ($8\times8\times4$ unit cells);
each $\mathrm{L}1_2$ cell contains 500 atoms ($5\times5\times5$ unit cells).}
\label{tab:elastic-avg}

\begin{tabular}{lcc}
\hline
Elastic constant & $0$~K reference & $5$~K MD result \\
\hline
\multicolumn{3}{l}{CuZn, $\mathrm{L}1_0$}\\
\hline
$C_{11}$ & 188.366 & 188.138(3) \\
$C_{33}$ & 184.324 & 184.003(2) \\
$C_{12}$ & 73.878  & 73.834(2)  \\
$C_{13}$ & 92.738  & 92.643(2)  \\
$C_{16}$ & 0       & 0.001(1)   \\
$C_{44}$ & 58.408  & 58.331(1)  \\
$C_{66}$ & 11.132  & 11.117(1)  \\
\hline
\multicolumn{3}{l}{CuZn$_3$, $\mathrm{L}1_2$}\\
\hline
$C_{11}$ & 97.638 & 97.634(1) \\
$C_{12}$ & 60.838 & 60.824(1) \\
$C_{44}$ & 42.885 & 42.841(1) \\
\hline
\multicolumn{3}{l}{Cu$_3$Zn, $\mathrm{L}1_2$~\cite{Clement_2023}}\\
\hline
$C_{11}$ & 181.7 & 181.573(2) \\
$C_{12}$ & 125.6 & 125.516(1) \\
$C_{44}$ & 71.40 & 71.324(1) \\
\hline
\end{tabular}
\end{table}

\begin{table}[tbp]
\centering
\caption{\rev{Elastic constants (GPa) of random fcc Ni$_{80}$Al$_{10}$Co$_{10}$ at 300~K from the present code and LAMMPS~\cite{LAMMPS}.
$C^{B}$ is the Born term and $C_{ij}$ the full constant, averaged over four runs, with standard errors in the last digits in parentheses.}}
\label{tab:B6-ternary}
\begin{tabular}{lccc}
\hline
\rev{Constant} & \rev{Present code} & \rev{LAMMPS} & \rev{Difference} \\
\hline
\rev{$C_{11}^{B}$} & \rev{233.624(23)} & \rev{233.587(12)} & \rev{$+0.037(26)$} \\
\rev{$C_{12}^{B}$} & \rev{138.895(14)} & \rev{138.876(5)}  & \rev{$+0.019(15)$} \\
\rev{$C_{44}^{B}$} & \rev{106.774(13)} & \rev{106.755(5)}  & \rev{$+0.019(14)$} \\
\hline
\rev{$C_{11}$} & \rev{222.02(10)} & \rev{221.95(4)} & \rev{$+0.06(11)$} \\
\rev{$C_{12}$} & \rev{138.66(6)}  & \rev{138.56(3)} & \rev{$+0.11(6)$} \\
\rev{$C_{44}$} & \rev{102.36(4)}  & \rev{102.38(1)} & \rev{$-0.02(4)$} \\
\hline
\end{tabular}
\end{table}

\begin{figure}[tbp]
\centering
\includegraphics[width=0.95\columnwidth]{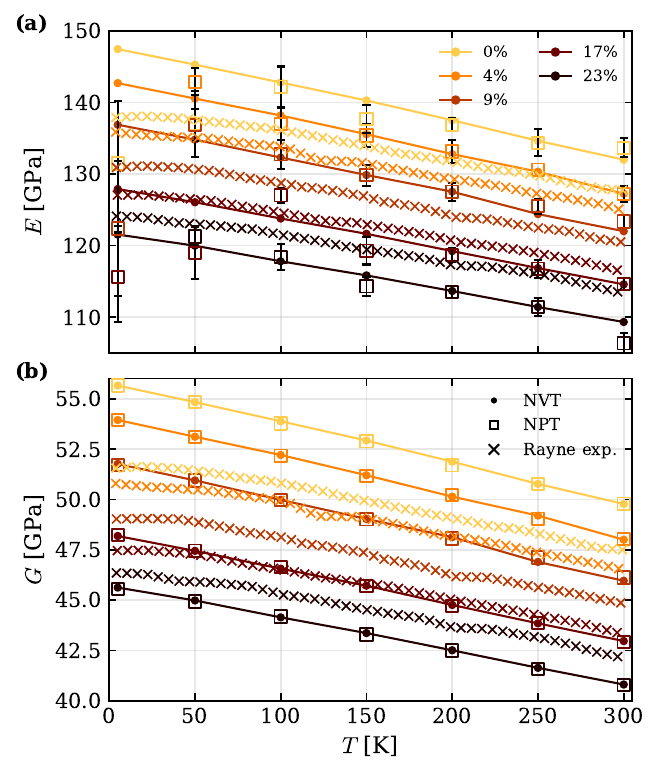}
\caption{Temperature dependence of (a) the Young's modulus and (b) the shear modulus of $\alpha$-brass for Cu and Cu--Zn alloys containing 4, 9, 17, and 23 at.\% Zn. Filled circles denote NVT simulation results, open squares denote NPT simulation results, and crosses denote experimental measurements by Rayne~\cite{rayne1959elastic}. Colors indicate the Zn concentration. The polycrystalline moduli are obtained from the single-crystal elastic constants using the Voigt--Reuss--Hill averaging scheme~\cite{hill1952elastic}.
\rev{Error bars are per-run standard errors without the Zn-arrangement variability, and only those of the NPT $E$ exceed the symbols.
Two 5~K NPT values of $E$ lie below panel (a).}}
\label{fig:moduli_vs_temp}
\end{figure}

Figure~\ref{fig:moduli_vs_temp} shows the temperature dependence of the Young's and shear moduli for several Cu--Zn alloys.
The absolute values inherit the limitations of the EAM potential, but the calculations reproduce the expected decrease of the elastic moduli with temperature.
The NVT and NPT results agree well for the shear modulus over the full temperature range.
For the Young's modulus, the two ensembles agree at intermediate and high temperatures to within about 5\%, whereas a larger discrepancy appears at lower temperatures.
This discrepancy \rev{is consistent with} the slow convergence of the NPT stress-fluctuation estimates of the longitudinal elastic constants $C_{11}$ and $C_{12}$ \rev{(Sec.~\ref{subsec:uncertainty})}, \rev{as analyzed by} Lips and Maass~\cite{lips2018stress}.
\rev{At 5~K, the short period of the barostat mode biases the NPT values low (\ref{app:npt-sensitivity}).}
In contrast, the shear modulus is less sensitive to the individual convergence of these longitudinal constants and is dominated by combinations that are better converged.
These results support the NPT-then-NVT workflow used here.

\begin{figure*}[t]
\centering
\includegraphics[width=0.95\textwidth]{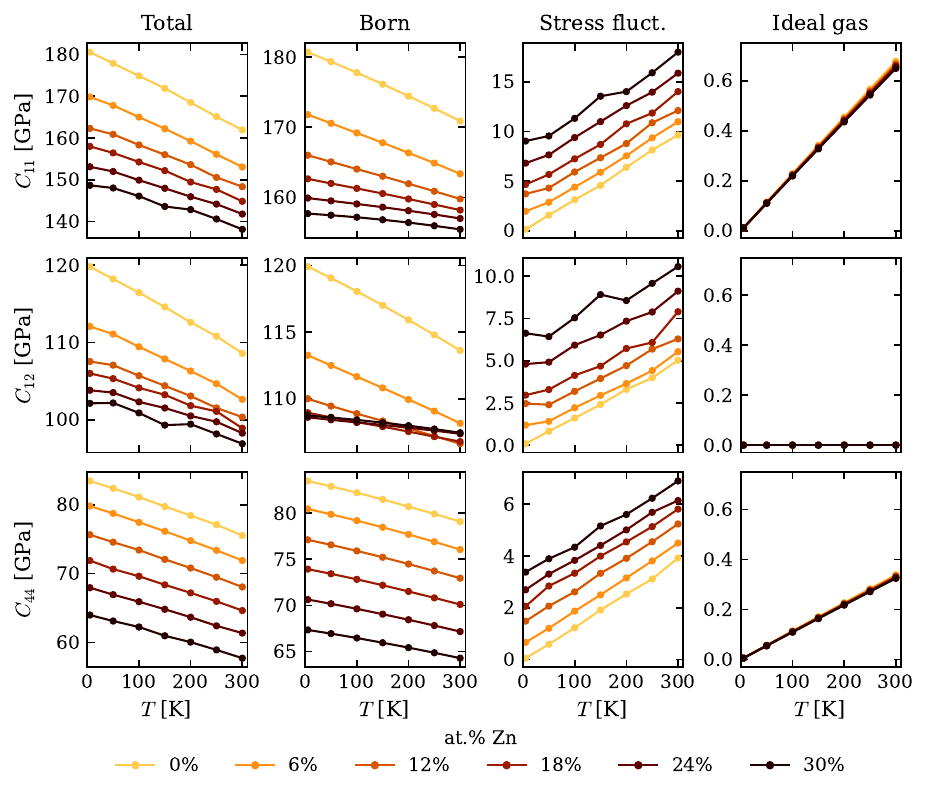}
\caption{Decomposition of the isothermal elastic constants into Born, stress-fluctuation, and ideal-gas contributions. Results are shown for $C_{11}$, $C_{12}$, and $C_{44}$ as functions of temperature and Zn concentration. In each row, the columns are related by Eq.~\ref{eq:elastic_micro}: total = Born $-$ stress fluctuation $+$ ideal gas. The stress-fluctuation column shows the subtracted term. The ideal-gas column uses a common scale for the three constants; this kinetic contribution vanishes identically for $C_{12}$.}
\label{fig:elastic_contributions}
\end{figure*}

Figure~\ref{fig:elastic_contributions} decomposes the isothermal elastic constants into Born, stress-fluctuation, and ideal-gas contributions.
The Born term dominates over the full temperature and composition ranges, whereas the ideal-gas contribution remains negligible.
For pure Cu, the stress-fluctuation correction approaches zero toward the athermal limit and increases in magnitude with temperature.
At the lowest simulated temperature, however, the correction is already finite at nonzero Zn concentrations and grows with increasing Zn content.
This behavior is consistent with substitutional disorder breaking the equivalence of the local atomic environments and producing a disorder-induced nonaffine correction \cite{krausser2017non,zaccone2023theory}.
\rev{No systematic size dependence of this excess is resolved (\ref{app:finite-size}).}
Increasing the Zn concentration also lowers $C_{11}$, $C_{12}$, and $C_{44}$, as expected for the compositional softening of $\alpha$-brass.
The decomposition shows that this softening arises from both a reduction in the Born contribution and an increase in the magnitude of the subtracted stress-fluctuation correction.

\subsection{Statistical uncertainty and convergence\label{subsec:uncertainty}}

\begin{figure*}[tbp]
\centering
\includegraphics[width=\textwidth]{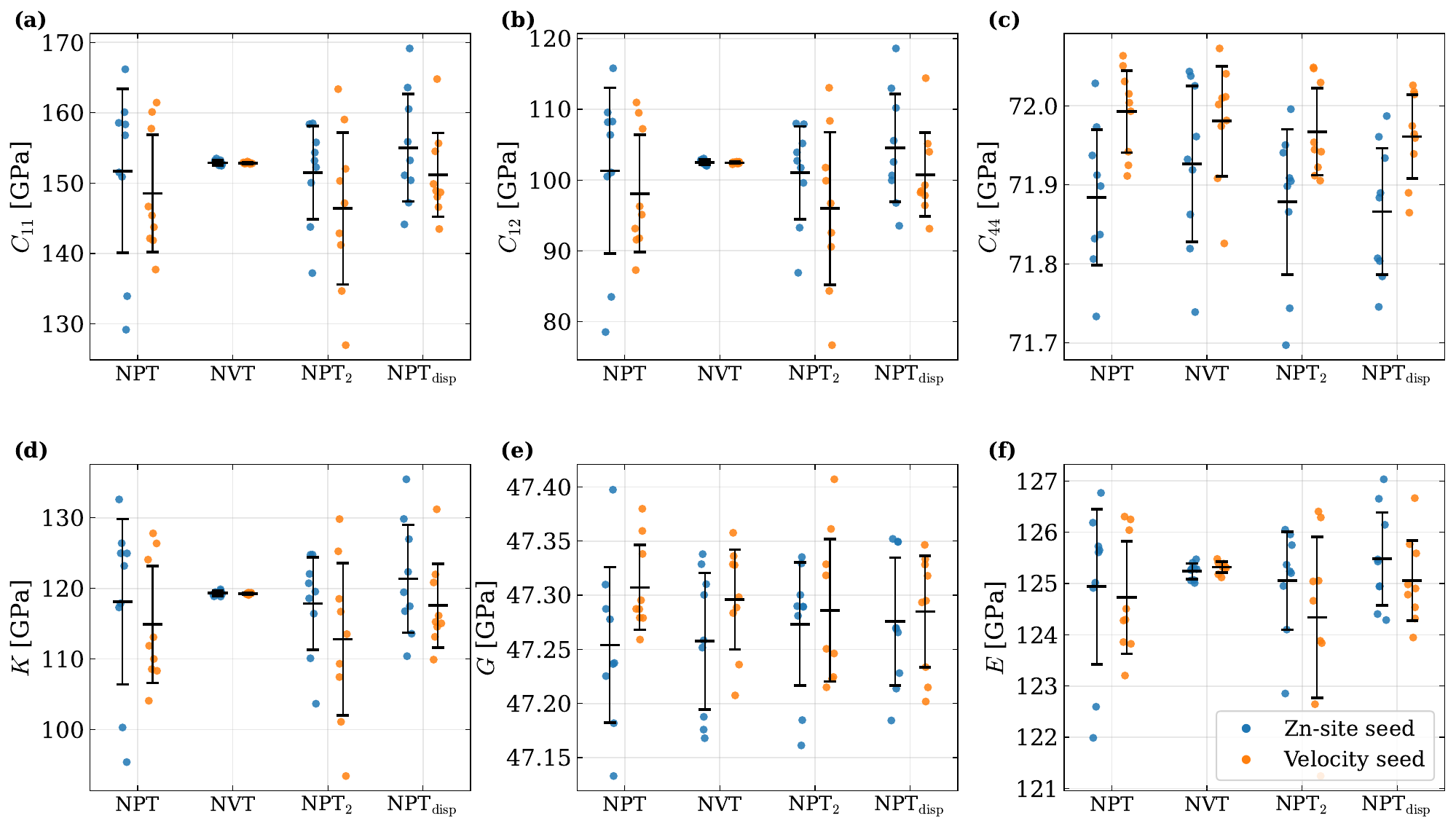}
\caption{Replica-to-replica variation of the elastic constants and moduli for 6 at.\% Zn $\alpha$-brass at 300~K.
Each panel compares four protocols.
NPT denotes the original isothermal--isobaric simulation initialized from the ideal lattice.
NVT denotes a fixed-volume simulation initialized from the final dump of the corresponding NPT run.
NPT$_2$ denotes a second NPT simulation initialized from the same final NPT dump.
NPT$_{\mathrm{disp}}$ denotes an NPT simulation initialized from the lattice after adding random atomic displacements.
Blue symbols show replicas in which the random Zn-site placement is varied, and the velocity seed is fixed.
Orange symbols show replicas in which the Zn placement is fixed and the velocity seed is varied.
In the original NPT runs of the orange set, the atoms start at ideal lattice sites with zero imposed displacement.
Dots show individual replicas, and black bars indicate the mean and standard deviation.}
\label{fig:error-bars-combined}
\end{figure*}

To quantify the statistical uncertainty in the elastic constants, we conducted a dedicated replica study for 6 at.\% Zn at 300~K (Fig.~\ref{fig:error-bars-combined}).
Two sets of nine independent replicas varied either the random placement of Zn sites or the initial velocities.
The resulting standard deviations are below 0.1~GPa for the shear modulus in both ensembles, and about 0.2~GPa (NVT) versus \rev{1--2}~GPa (NPT) for the Young's modulus (polycrystalline Voigt--Reuss--Hill averages, Sec.~\ref{subsec:elastic-sweeps}).
\rev{The study was repeated at 800~K for 6 and 30~at.\% Zn (\ref{app:errors}).}

Each replica was analyzed with four protocols, defined in the caption of Fig.~\ref{fig:error-bars-combined}: the original NPT run initialized from the ideal lattice, an NVT run, a second NPT run restarted from the final configuration of the original NPT run, and a diagnostic NPT run started from a randomly displaced lattice.
Three observations follow from the figure.
First, all NPT-based protocols show similarly increased scatter.
\rev{Second, alloy-site disorder and initial-velocity sampling contribute comparable uncertainties to the NPT-based protocols and to $G$.}
\rev{For the NVT $C_{11}$, $C_{12}$, and $K$, the Zn arrangement dominates (0.36~GPa versus 0.11--0.12~GPa).}
Third, the NVT scatter matches the NPT-based scatter for $G$ and $C_{44}$ but is an order of magnitude smaller for $C_{11}$, $C_{12}$, $K$, and $E$, reflecting slow convergence of the stress--volume correlations in the NPT estimator.
The NPT scatter, therefore, measures the convergence of the estimator rather than differences between realizations, and the NVT production step of the workflow provides the more precise longitudinal constants.

\begin{figure}[tbp]
\centering
\includegraphics[width=0.95\columnwidth]{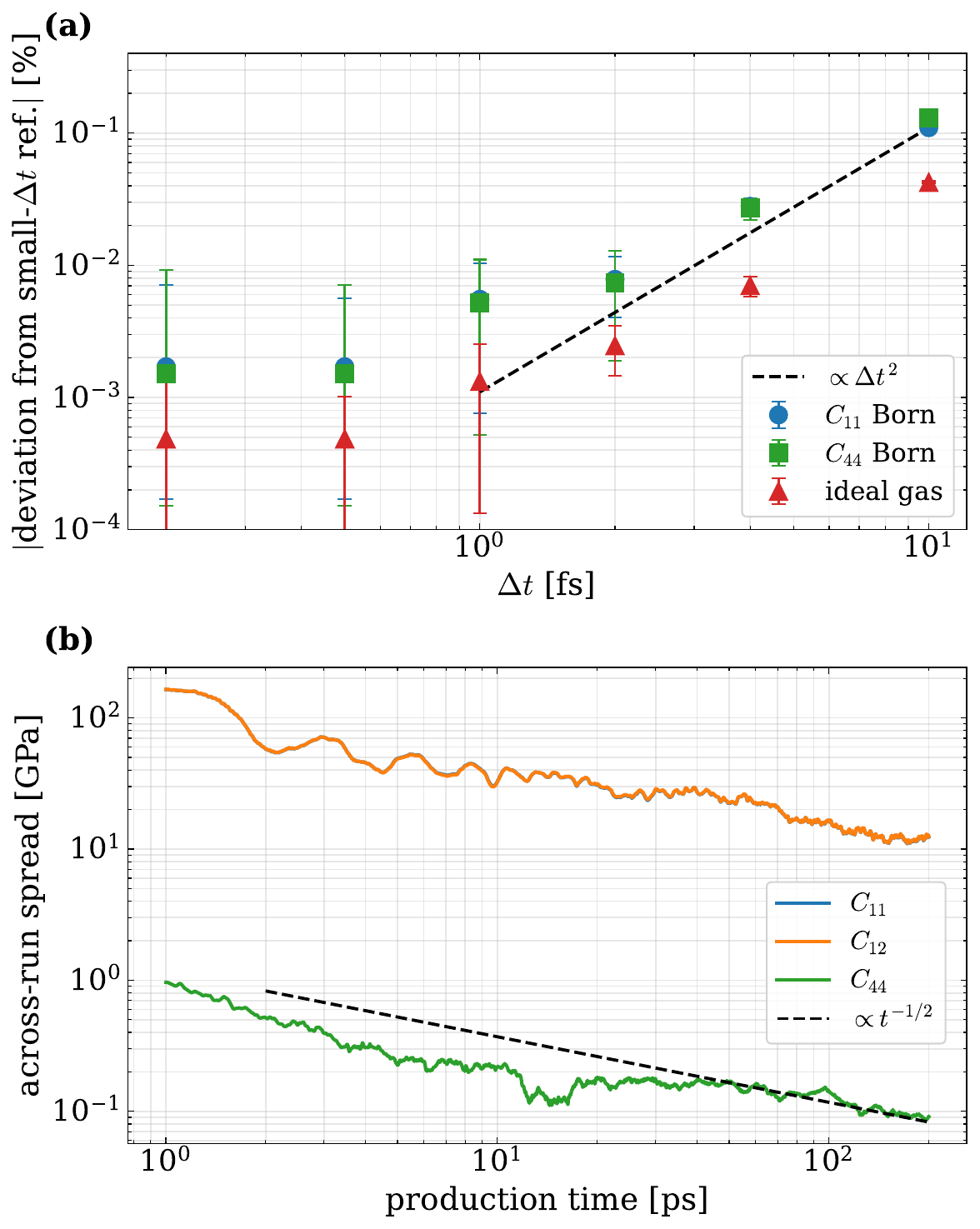}
\caption{Convergence of the NPT elastic-constant estimator for 6 at.\% Zn $\alpha$-brass at 300~K (500 atoms).
(a) Discretization bias: absolute relative deviation of the Born and ideal-gas terms from the small-timestep reference (mean of the 0.2 and 0.5~fs runs) for NPT runs with 200~ps of production time at timesteps between 0.2 and 10~fs.
Error bars are block-averaging standard errors; the dashed line is a $\Delta t^{2}$ guide.
At the 2~fs production timestep all biases are below $0.02\%$; a systematic offset appears only at 10~fs.
(b) Statistical convergence: standard deviation of the running averages of the total $C_{11}$, $C_{12}$, and $C_{44}$ across nine independent placement-seed NPT replicas (all at $\Delta t=2$~fs), with a $t^{-1/2}$ guide.
The volume-coupled $C_{11}$ and $C_{12}$ remain about two orders of magnitude above the $C_{44}$ spread throughout the 200~ps production window.}
\label{fig:timestep-convergence}
\end{figure}

The larger NPT scatter has an identifiable origin in the tensor components that couple to volume.
\rev{For $C_{11}$ and $C_{12}$, the sampled volume variance $\left\langle\Delta V^{2}\right\rangle$ enters both the stress-fluctuation term and $K$, and the sampling errors of the two terms add.}
Shear components such as $C_{44}$, which do not couple to volume, converge in the NPT ensemble as well as in the NVT ensemble: their across-run spread follows the $t^{-1/2}$ decay expected for equilibrium sampling and is about two orders of magnitude smaller than that of $C_{11}$ at 200~ps (Fig.~\ref{fig:timestep-convergence}(b)).
The spread is statistical, not a timestep effect: the discretization bias, isolated by the tightly converged Born and ideal-gas terms, follows the expected $\Delta t^{2}$ scaling and is resolved only at 10~fs (Fig.~\ref{fig:timestep-convergence}(a)).

\rev{Equation~\ref{eq:elastic_micro-1} is exact to leading order in $1/N$ for a cubic crystal, so the issue is its efficiency, not its validity (\ref{app:npt-elastic}).}
\rev{\ref{app:npt-sensitivity} quantifies its dependence on the barostat relaxation time and the trajectory length.}
The workflow, therefore, computes the full elasticity tensor in the NVT ensemble \rev{at the zero-pressure volume, which needs no assumption about the cell shape}, while the NPT run provides the equilibrium volume and the bulk modulus.

\rev{Slow convergence is a known cost of constant-pressure fluctuation estimators~\cite{parrinello1982strain,sprik1984second}, and for fcc argon NPT results depend strongly on the barostat parameter, whereas NVT stress-fluctuation results do not~\cite{clavier2017computation}.}
The NVT estimator implemented here, with closed-form Born terms, avoids this cost: it reaches a few-tenths-of-a-percent precision within the same 200~ps trajectory (Fig.~\ref{fig:error-bars-combined}).

\rev{The isotropic barostat changes the volume at fixed cell shape, so it does not relax the $c/a$ ratio of a tetragonal cell or any cell shear.
For a lower-symmetry crystal, $k_BT\left\langle V\right\rangle/\left\langle\Delta V^{2}\right\rangle$ is then the fixed-shape (Voigt) modulus rather than the bulk modulus (\ref{app:npt-elastic}).}
\rev{The tetragonal $\mathrm{L}1_0$ structure was therefore computed in NVT at prescribed lattice parameters (Sec.~\ref{subsec:elastic-sweeps} and \ref{app:validation}), and a flexible-cell barostat~\cite{martyna1994constant,yu2010measure} is left for future work.}

\rev{Every sweep point carries its own standard error, from a block bootstrap of the stored per-step series of its run, validated against the scatter of the velocity-seed replicas (\ref{app:errors}).}
\rev{The errors grow with temperature and Zn content, and the Zn arrangement adds further scatter, so the 300~K error estimate does not transfer across the sweeps.}

\rev{A size series up to $N=10{,}976$ resolves no systematic $1/N$ dependence at the tested state points, while individual 500-atom cells show arrangement-dependent deviations up to 0.43\% (\ref{app:finite-size}).}

\subsection{\rev{Validation of the full elasticity tensor at finite temperature}\label{subsec:validation-full-tensor}}

\rev{To validate the full tensor, we compared the present code with LAMMPS~\cite{LAMMPS} stress-fluctuation calculations~\cite{clavier2023computation} and explicit strains of $\pm0.25\%$ and $\pm0.5\%$.}
\rev{The tests cover random $\alpha$-brass with 6, 17, and 30 at.\% Zn at 300, 100, and 800~K and tetragonal $\mathrm{L}1_0$ CuZn at 300~K (Fig.~\ref{fig:B1-validation}, \ref{app:validation}).}
\rev{The NVT constants agree with both references within 1.8 combined standard errors.}
\rev{In NPT, $C_{44}$ agrees with the fluctuation reference within 0.2~GPa, whereas $C_{11}$ and $C_{12}$ carry standard errors of 4--13~GPa.}

\subsection{Configurational temperature\label{subsec:tconf-results}}

The configurational temperature derived in \ref{app:ConfigTemp} probes aspects of the equilibrium state that the kinetic temperature does not.
Throughout, ``configurational'' refers to the coordinate-space sector of phase space, as in the configurational partition function.
The kinetic and configurational temperatures are, respectively, momentum-based and force-based estimators of one thermodynamic temperature.
Neither term refers to sampling structural or chemical configurations: each run samples thermal displacements about a defect-free crystal with a fixed Zn arrangement, and slower degrees of freedom---such as site exchange, point-defect populations, grain boundaries, twins, or competing phases---are not explored.
The configurational temperature is known to match the target temperature even in systems far from structural equilibrium~\cite{butler1998configurational}.
Whereas $T_K$ depends only on the momenta, $T_{\mathrm{conf}}$ is set by the forces and by the curvature of the EAM potential-energy surface.
That distinction is visible in the representative NPT run in Fig.~\ref{fig:temp-hist}.
The kinetic temperature remains at the imposed value. In contrast, the configurational temperature starts far from it: the atoms begin at ideal lattice positions, so the initial forces do not yet reflect thermal displacements.
Within approximately a picosecond, a vibrational timescale, $T_{\mathrm{conf}}$ relaxes to the thermostat temperature; the subsequent agreement between the two estimators \rev{provides a consistency check on the thermal displacements sampled by the trajectory}.
The transient thus reflects relaxation from the undisplaced starting configuration rather than a distinct slow degree of freedom.

\begin{figure}[tbp]
\centering
\includegraphics[width=0.95\columnwidth]{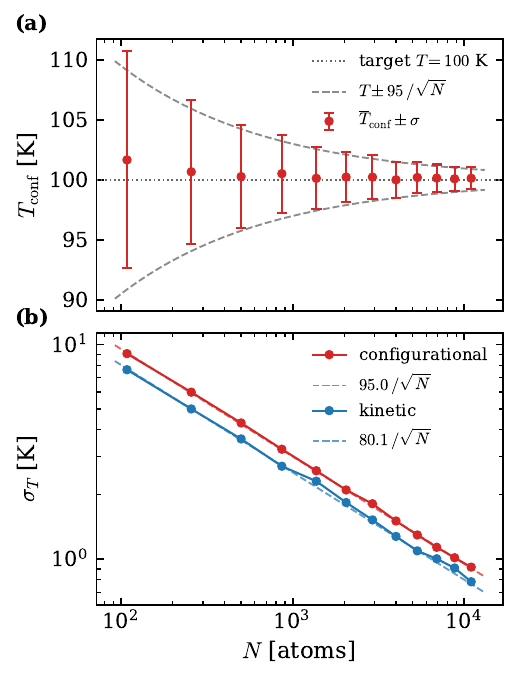}
\caption{System-size behavior of the temperature estimators for a 6 at.\% Zn $\alpha$-brass alloy at a target temperature of 100~K.
(a) Mean configurational temperature in the \rev{NVT} ensemble with $\pm\sigma$ error bars; the dashed curves show the fitted $\pm 95/\sqrt{N}$~K envelope.
(b) Standard deviations of the kinetic and configurational temperatures versus system size \rev{in the NVT ensemble}, with $1/\sqrt{N}$ fits.}
\label{fig:tconf-size-scaling}
\end{figure}

To test whether this behavior is a finite-size artifact, we repeated the calculation for 6 at.\% Zn $\alpha$-brass at a target temperature of 100~K in the \rev{NVT} ensemble while varying the number of atoms.
The mean configurational temperature approaches the imposed temperature with increasing system size, as shown in Fig.~\ref{fig:tconf-size-scaling}(a).
Averaging the per-step estimates differs from the reciprocal-of-average prescription of Eq.~\ref{eq:tconf_def} at $O(1/N)$ (the average of a ratio differs from the ratio of the averages)~\cite{delhommelle2001configurational}\rev{.}
The fluctuation scaling below is therefore a more stringent finite-size test than the mean.
The data in Fig.~\ref{fig:tconf-size-scaling} are the mean and standard deviation of the per-step samples, the estimator analyzed in \ref{app:tconf_harmonic}.
Figure~\ref{fig:tconf-size-scaling}(b) shows that the standard deviations of both the kinetic and configurational temperatures decrease approximately as $N^{-1/2}$, as expected for equilibrium fluctuations of intensive quantities.
For the kinetic temperature, Eq.~\ref{eq:tk_fluctuations} predicts a prefactor of $T\sqrt{2/3}=81.6$~K for the $1/\sqrt{N}$ scaling at $T=100$~K.
The fitted value in Fig.~\ref{fig:tconf-size-scaling}(b), ${\color{blue}80.1}$~K, agrees with this prediction.

The corresponding configurational-temperature prefactor can be estimated using a harmonic approximation.
Near mechanical equilibrium, the potential energy may be expanded as $\mathcal{V} = \mathcal{V}_0 + \mathbf u^T K \mathbf u / 2$, where $K$ is the force-constant matrix.
Then $\mathbf f=-K\mathbf u$ and $\sum_i \nabla_i^2 \mathcal{V} = \mathrm{Tr}\,K$, so the instantaneous configurational temperature becomes $T_{\mathrm{conf}}^{\mathrm{inst}} = \mathbf u^T K^2 \mathbf u / (k_B \mathrm{Tr}\,K)$.
The derivation is given in \ref{app:tconf_harmonic}.
For canonical harmonic fluctuations, this gives
\begin{equation}
\frac{\sigma(T_{\mathrm{conf}})}{T}
=
\frac{\sqrt{2\mathrm{Tr}\,K^2}}{\mathrm{Tr}\,K}
=
\sqrt{
\frac{2}{g}
\frac{\langle \lambda^2\rangle}{\langle \lambda\rangle^2}
},
\label{eq:tconf_fluctuations}
\end{equation}
where $\lambda$ are the nonzero eigenvalues of $K$ and $g=3(N-1)$.
In a simple Debye estimate, the vibrational density of states in three dimensions satisfies $D(\omega)\propto\omega^2$, because the number of modes grows as the surface area of a sphere in wave-vector space.
With the acoustic relation $\lambda\propto\omega^2$, this gives $\langle \lambda^2\rangle/\langle \lambda\rangle^2 = \langle \omega^4\rangle/\langle \omega^2\rangle^2 = 25/21$.
Therefore,
\begin{equation}
\frac{\sigma(T_{\mathrm{conf}})}{T}
\approx
\sqrt{
\frac{2}{3(N-1)}
\frac{25}{21}
}.
\label{eq:tconf_fluctuations_debye}
\end{equation}

For $T=100$~K, Eq.~\ref{eq:tconf_fluctuations_debye} gives a $1/\sqrt{N}$ prefactor of $100\sqrt{50/63}\approx 89.1$~K.
This value is close to the fitted configurational-temperature prefactor of ${\color{blue}95.0}$~K in Fig.~\ref{fig:tconf-size-scaling}(b).
The remaining difference is consistent with the approximations in the Debye estimate.
Two effects, both neglected in the estimate, act in the same direction: chemical disorder broadens the force-constant spectrum, increasing $\langle \lambda^2 \rangle / \langle \lambda \rangle^2$, and anharmonicity makes the Laplacian itself fluctuate, which the harmonic estimate excludes.
In addition, the identification $\lambda\propto\omega^{2}$ assumes equal masses, a minor effect for Cu--Zn.
The system-size scaling and harmonic estimate together show that the configurational-temperature estimator behaves as an equilibrium temperature estimator while retaining sensitivity to the local structure of the alloy.

In the present simulations, this role is diagnostic rather than thermostatic.
Although configurational thermostats can be formulated \cite{delhommelle2001configurationalthermostat,lue2002configurational,travis2008configurational}, their friction acts on the coordinate equations rather than on the particle momenta.
Such thermostats cannot be obtained by simply replacing the kinetic-temperature Nos\'e--Hoover force in the NHC propagator used here.
That change would require a new non-Hamiltonian Liouville operator and a corresponding symmetric splitting that preserves the target invariant measure.

\rev{Controlled force and derivative errors show that $T_{\mathrm{conf}}$ can miss errors in a minor energy term and consistent changes of the potential (\ref{app:tconf-sensitivity}).}
\rev{Agreement between $T_K$ and $T_{\mathrm{conf}}$ is therefore necessary but not sufficient evidence of consistent forces and equilibration, and it complements conservation of the extended energy.}

\subsection{Runtime scaling}

Finally, we examine the computational cost of the implementation.
\rev{The timings use version 1.2 of the code compiled with \texttt{-O3}, on a single core of an Intel Xeon Gold 6534 processor, with the elastic-constant observables sampled every $n_s$-th step.}
\rev{All other calculations in this work used $n_s=1$.}
Each simulation comprised $1.5\times10^{5}$ timesteps\rev{, and the times per step below refer to the last $10^{5}$ steps, the production run}.
We timed pure Cu in both the NVT and NPT ensembles and $\alpha$-brass at four Zn concentrations (0, 6, 12, and 25 at.\%) in the NPT ensemble, varying the system size from $N=108$ to $N=10{,}976$ atoms\rev{, each with $n_s=1$ and $n_s=10$}.

\begin{figure}[tbp]
\centering
\includegraphics[width=0.95\columnwidth]{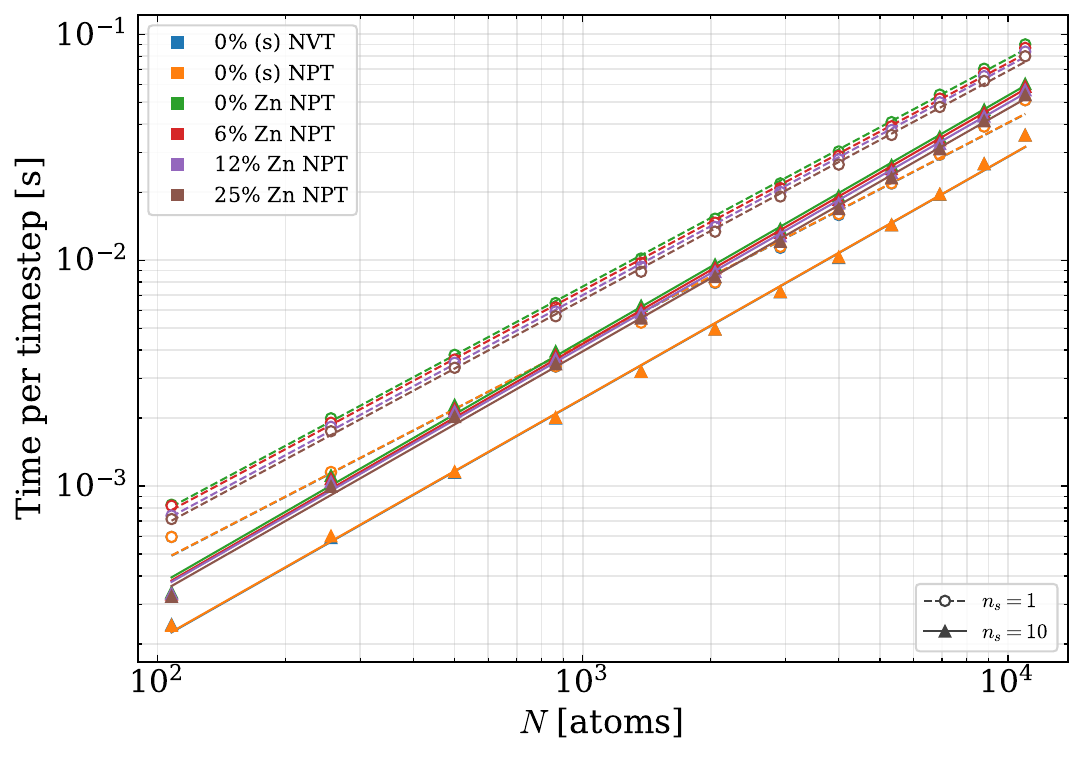}
\caption{Wall-clock time per timestep as a function of the number of atoms $N$ for various Zn concentrations\rev{, for code version 1.2 compiled with \texttt{-O3}.
Open circles and dashed lines: sampling at every step ($n_s=1$). Filled triangles and solid lines: sampling every tenth step ($n_s=10$)}.
Datasets labeled (s) used the single-component Cu potential of Mishin \textit{et al.}~\cite{mishin2001structural}; all others used the Cu--Zn alloy potential~\cite{Clement_2023}.
The data are shown on a log-log scale; the \rev{lines} are power-law fits whose coefficients are given in Table~\ref{tab:scaling-fits}.}
\label{fig:time_vs_atoms}
\end{figure}

Figure~\ref{fig:time_vs_atoms} shows the wall-clock time per timestep as a function of $N$ on a log-log scale.
The data are fitted to a power law $t = a\,N^b$; the resulting coefficients are listed in Table~\ref{tab:scaling-fits}.
Across all systems and ensembles, the fitted exponent is $b\approx 1.0$ \rev{(0.97--1.08)}, confirming approximately linear scaling.
That scaling matches the expected cost of neighbor-list force evaluations at fixed cutoff and roughly constant density.
\rev{Sampling every tenth step shortens a step by a factor of 2.2--2.5 at $N=108$, 1.6--1.8 at $N=500$, and 1.4--1.5 at $N=10{,}976$.}

\rev{At the benchmark state point of Sec.~\ref{subsec:workflow-6pct}, a step with the Born term takes 3.7 times longer in LAMMPS with \texttt{compute born/matrix} than in the present code, and the two codes are within 3\% when the observables are sampled every tenth step.}
\rev{Explicit deformation needs four strained runs and 14--49 times more production steps for the same standard error, about 6 to 20 times the production CPU time of a single fluctuation run.}

\begin{table}[tbp]
\centering
\caption{Power-law fit coefficients $t = a\,N^b$ for the wall-clock time per timestep shown in Fig.~\ref{fig:time_vs_atoms}. Since $b\approx1$, $a$ is approximately the wall-clock time per atom per timestep\rev{, given in units of $10^{-5}$~s, for sampling at every step ($n_s=1$) and every tenth step ($n_s=10$)}.}
\label{tab:scaling-fits}
\setlength{\tabcolsep}{8pt}
\rev{\begin{tabular}{lcccc}
\hline
 & \multicolumn{2}{c}{$n_s=1$} & \multicolumn{2}{c}{$n_s=10$} \\
\cline{2-3}\cline{4-5}
at.\% Zn & $a$ & $b$ & $a$ & $b$ \\
\hline
0\% NVT$^{(s)}$   & 0.513 & 0.97 & 0.150 & 1.07 \\
0\% NPT$^{(s)}$   & 0.515 & 0.97 & 0.151 & 1.07 \\
0\% NPT    & 0.719 & 1.01 & 0.245 & 1.08 \\
6\% NPT    & 0.705 & 1.01 & 0.238 & 1.08 \\
12\% NPT   & 0.636 & 1.01 & 0.242 & 1.08 \\
25\% NPT   & 0.614 & 1.01 & 0.235 & 1.07 \\
\hline
\end{tabular}}\\[4pt]
{\small $^{(s)}$ Single-component EAM potential.}
\end{table}

\section{Summary and discussion}

An open-source molecular-dynamics code evaluates the isothermal elastic constants of multi-component EAM alloys from a single equilibrium trajectory in the NVT and NPT ensembles.
The integrators are time-reversible, measure-preserving Nos\'e--Hoover chains.
On $\alpha$-brass (Cu--Zn), the elastic moduli for 0--30 at.\% Zn between 5 and 300~K reproduce the measured composition and temperature trends, including thermal softening.
Lattice-strain sweeps extend to 36 at.\% Zn and 800~K.
At low temperature, the results agree with potential-based reference values for the ordered Cu--Zn structures, which validates the elastic-constant implementation.
\rev{The full tensor is also validated against LAMMPS fluctuation and deformation calculations, including tetragonal and ternary tests (Sec.~\ref{subsec:validation-full-tensor}, Table~\ref{tab:B6-ternary}).}
Deviations from Rayne's 4.2~K measurements~\cite{rayne1959elastic} reach about 10\%.

The full elasticity tensor is obtained from a single NVT run at the zero-pressure volume, fixed by a preceding NPT equilibration\rev{, because the NPT formula, Eq.~\ref{eq:elastic_micro-1}, converges slowly for the volume-coupled constants}.
Closed-form Born terms replace finite differences; cells of a few hundred atoms suffice; no strain sweeps or fitting are required.
The estimator is therefore exact for a given potential \rev{and} simple to automate\rev{.}
The same single-trajectory output can calibrate interatomic potentials and map local elastic moduli in heterogeneous microstructures~\cite{krief2024spatial}.

An explicit EAM configurational-temperature estimator provides a second diagnostic.
\rev{Agreement between $T_{\mathrm{conf}}$ and $T_K$ is a necessary but not sufficient check that both distributions have equilibrated and that the forces are consistent with the potential.}
Because $T_{\mathrm{conf}}$ depends on the local curvature of the potential-energy surface, it may also be useful in studies of structural instability~\cite{Yang2021ConfigurationalSoftening,Yang2022ShearBandingGlassLiquid}, which invoke a related but distinct effective structural temperature.
For architectures that predict forces directly rather than as energy gradients, non-conservative forces can bias the sampled ensemble even when a thermostat hides the energy drift~\cite{bigi2025dark}.
Evaluating $T_{\mathrm{conf}}$ then requires the force divergence; a persistent gap with $T_K$ signals a force--energy inconsistency during the production run.
Its statistical error falls as $N^{-1/2}$, whereas energy-conservation violations of direct-force models grow with system size~\cite{bigi2025dark,eissler2026simple}.
Together with the fluctuation-based elastic constants---among the first properties to degrade when forces are inconsistent~\cite{loew2025universal}---the paired temperatures offer a runtime consistency check independent of potential form.
For the Gibbs distribution $p\propto\exp(-\mathcal{V}/k_BT)$, the forces are, up to the factor $k_BT$, the score $\boldsymbol{\nabla}\ln p$; the same integration-by-parts (Stein) identity underlies both the configurational-temperature relation~\cite{rugh1997dynamical,jepps2000microscopic} and the score-matching objective used in statistical learning~\cite{hyvarinen2005estimation}, and agreement between $T_{\mathrm{conf}}$ and $T_K$ is its physical form.
A similar force-based temperature estimator has recently been explored as a consistency diagnostic for lattice-gauge Monte Carlo simulations~\cite{dhindsa2025gradient}.

The replica scatter of the NVT estimator (Sec.~\ref{subsec:uncertainty}) lies well below the deviation from experiment, so a measured discrepancy reflects the accuracy of the potential and residual systematic errors, not sampling noise.
That separation is what potential calibration requires: candidates can be ranked by finite-temperature elastic response under identical conditions, at a cost that scales approximately linearly with system size.
The same output serves multiscale continuum models, which assign each grain an anisotropic stiffness tensor and currently assemble this input from fixed reference values~\cite{galvis2020multiscale}.

\section*{Declaration of competing interest}
The authors declare that they have no known competing financial interests or personal relationships that could have appeared to influence the work reported in this paper.

\section*{CRediT authorship contribution statement}
\textbf{Rann Shikler:} Software, Investigation, Writing -- original draft, Writing -- review \& editing.
\textbf{Menahem Krief:} Conceptualization, Software, Investigation, Writing -- original draft, Writing -- review \& editing.
\textbf{Yinon Ashkenazy:} Conceptualization, Investigation, Writing -- original draft, Writing -- review \& editing.

\section*{Data availability}
The source code is available at \rev{\url{https://github.com/driven-physics/mdelast}} and is archived at \url{https://doi.org/10.5281/zenodo.21380002}.
\rev{The benchmark inputs, expected outputs, and verification script of \ref{app:benchmarks} are part of the code repository (version 1.2).}
The simulation outputs and figure data are available at \rev{\url{https://doi.org/10.5281/zenodo.21412244}}.

\section*{Funding}
Computational resources and support for RS were provided through the Interdisciplinary Computational Physics Lab (\url{https://icpl.huji.ac.il}).

\section*{Declaration of generative AI use}
During the preparation of this work, the authors used \rev{Claude (Anthropic)} for assistance in code and editing.
The authors reviewed and edited the output as needed and take full responsibility for the content of the published article.

\bibliographystyle{elsarticle-num}
\bibliography{refs}

\appendix

\section{Configurational temperature\label{app:ConfigTemp}}

This appendix derives the explicit EAM expression for the Laplacian $\sum_{i}\nabla_{i}^{2}\mathcal{V}$ that enters the configurational temperature (Eq.~\ref{eq:tconf_def}),
\begin{equation}
\frac{1}{k_{B}T_{\mathrm{conf}}} = \left\langle \frac{\sum_{i}\nabla_{i}^{2}\mathcal{V}}{\sum_{i}\left|\boldsymbol{f}_{i}\right|^{2}}\right\rangle.
\end{equation}
Starting from the EAM potential energy (Eq.~\ref{eq:EAM}),
\begin{equation}
\mathcal{V}=\sum_{i}F_{a_{i}}\left(\rho_{i}\right)+\sum_{i<j}v_{a_{i}a_{j}}\left(r_{ij}\right),
\end{equation}
we write:
\begin{equation}
\begin{split}
\sum_{k}\nabla_{k}^{2}\mathcal{V}=
 & \sum_{k}\nabla_{k}^{2}\left[\sum_{i}F_{a_{i}}\left(\rho_{i}\right)\right] \\
 & +\sum_{k}\nabla_{k}^{2}\left[\sum_{i<j}v_{a_{i}a_{j}}\left(r_{ij}\right)\right].
\end{split}
\label{eq:lap_split}
\end{equation}

\subsection{Pair contribution}

For a central pair function $u=u\left(r\right)$ in three dimensions, the Laplacian is
\begin{equation}
\nabla^{2}u\left(r\right)=u''\left(r\right)+\frac{2}{r}u'\left(r\right).\label{eq:lap_central}
\end{equation}
Using
\begin{equation}
\begin{split}
\nabla_{k}^{2}v_{a_{i}a_{j}}\left(r_{ij}\right)=
 & \left(\delta_{ki}+\delta_{kj}\right)\nabla_{i}^{2}v_{a_{i}a_{j}}\left(r_{ij}\right),
\end{split}
\end{equation}
we obtain:
\begin{align}
 & \sum_{k}\nabla_{k}^{2}\left[\sum_{i<j}v_{a_{i}a_{j}}\left(r_{ij}\right)\right]
\nonumber \\
 & \quad=\sum_{i<j}\Big(\nabla_{i}^{2}v_{a_{i}a_{j}}\left(r_{ij}\right)
+\nabla_{j}^{2}v_{a_{i}a_{j}}\left(r_{ij}\right)\Big)
\nonumber \\
 & \quad=2\sum_{i<j}\left(v''_{a_{i}a_{j}}\left(r_{ij}\right)
+\frac{2}{r_{ij}}v'_{a_{i}a_{j}}\left(r_{ij}\right)\right).
\label{eq:lap_pair}
\end{align}

\subsection{Embedding contribution}

The density is $\rho_{i}=\sum_{j\neq i}\rho_{a_{j}}\left(r_{ij}\right)$.
For notational convenience, define $\hat{\boldsymbol{r}}_{ij}\equiv\boldsymbol{r}_{ij}/r_{ij}$ and
\begin{equation}
\boldsymbol{h}_{i}\equiv\sum_{j\neq i}\rho'_{a_{j}}\left(r_{ij}\right)\hat{\boldsymbol{r}}_{ij}.\label{eq:hi_app}
\end{equation}
The gradients of the densities are:
\begin{align}
\boldsymbol{\nabla}_{i}\rho_{i} & =\sum_{k\neq i}\rho'_{a_{k}}\left(r_{ik}\right)\hat{\boldsymbol{r}}_{ik}
\nonumber \\
 & =\boldsymbol{h}_{i},
\label{eq:grad_rhoi}\\
\boldsymbol{\nabla}_{i}\rho_{j} & =\rho'_{a_{i}}\left(r_{ij}\right)\hat{\boldsymbol{r}}_{ij}
\qquad\left(j\neq i\right).
\label{eq:grad_rhoj}
\end{align}
Therefore:
\begin{align}
\boldsymbol{\nabla}_{i}\left[\sum_{j}F_{a_{j}}\left(\rho_{j}\right)\right]
 =\sum_{j}F'_{a_{j}}\left(\rho_{j}\right)\boldsymbol{\nabla}_{i}\rho_{j}
\nonumber \\
  =\sum_{j\neq i}\Big[F'_{a_{i}}\left(\rho_{i}\right)\rho'_{a_{j}}\left(r_{ij}\right)
+F'_{a_{j}}\left(\rho_{j}\right)\rho'_{a_{i}}\left(r_{ij}\right)\Big]
\hat{\boldsymbol{r}}_{ij}.
\label{eq:grad_embed}
\end{align}
Taking another divergence and using the identity $\boldsymbol{\nabla}_{i}\cdot\hat{\boldsymbol{r}}_{ij}=2/r_{ij}$, we obtain
\begin{align}
\sum_{i}\nabla_{i}^{2}\left[\sum_{j}F_{a_{j}}\left(\rho_{j}\right)\right]
 & =\sum_{i}\sum_{j\neq i}\boldsymbol{\nabla}_{i}\cdot\left(A_{ij}\hat{\boldsymbol{r}}_{ij}\right)
\nonumber \\
 & =\sum_{i}\sum_{j\neq i}\left[\boldsymbol{\nabla}_{i}A_{ij}\cdot\hat{\boldsymbol{r}}_{ij}+A_{ij}\frac{2}{r_{ij}}\right],
\label{eq:lap_embed_1}
\end{align}
where we defined
\begin{equation}
A_{ij}\equiv F'_{a_{i}}\left(\rho_{i}\right)\rho'_{a_{j}}\left(r_{ij}\right)
+F'_{a_{j}}\left(\rho_{j}\right)\rho'_{a_{i}}\left(r_{ij}\right).
\end{equation}
By the chain rule:
\begin{align}
\boldsymbol{\nabla}_{i}A_{ij} & =F''_{a_{i}}\left(\rho_{i}\right)\boldsymbol{\nabla}_{i}\rho_{i}\,\rho'_{a_{j}}\left(r_{ij}\right)
\nonumber \\
 & \quad+F'_{a_{i}}\left(\rho_{i}\right)\rho''_{a_{j}}\left(r_{ij}\right)\hat{\boldsymbol{r}}_{ij}
\nonumber \\
 & \quad+F''_{a_{j}}\left(\rho_{j}\right)\boldsymbol{\nabla}_{i}\rho_{j}\,\rho'_{a_{i}}\left(r_{ij}\right)
\nonumber \\
 & \quad+F'_{a_{j}}\left(\rho_{j}\right)\rho''_{a_{i}}\left(r_{ij}\right)\hat{\boldsymbol{r}}_{ij}.
\label{eq:grad_Aij}
\end{align}
Dotting with $\hat{\boldsymbol{r}}_{ij}$ and using Eqs.~\ref{eq:grad_rhoi}--\ref{eq:grad_rhoj} yields:
\begin{align}
\boldsymbol{\nabla}_{i}A_{ij}\cdot\hat{\boldsymbol{r}}_{ij}
 & =F''_{a_{i}}\left(\rho_{i}\right)\left(\boldsymbol{h}_{i}\cdot\hat{\boldsymbol{r}}_{ij}\right)\rho'_{a_{j}}\left(r_{ij}\right)
\nonumber \\
 & \quad+F''_{a_{j}}\left(\rho_{j}\right)\rho'_{a_{i}}\left(r_{ij}\right)^{2}
\nonumber \\
 & \quad+F'_{a_{i}}\left(\rho_{i}\right)\rho''_{a_{j}}\left(r_{ij}\right)
+F'_{a_{j}}\left(\rho_{j}\right)\rho''_{a_{i}}\left(r_{ij}\right).
\label{eq:grad_Aij_dot}
\end{align}
Substituting Eq.~\ref{eq:grad_Aij_dot} into Eq.~\ref{eq:lap_embed_1} and rearranging the double sums gives:
\begin{align}
 & \sum_{i}\nabla_{i}^{2}\left[\sum_{j}F_{a_{j}}\left(\rho_{j}\right)\right]
\nonumber \\
 & \quad=\sum_{i}F''_{a_{i}}\left(\rho_{i}\right)\left|\boldsymbol{h}_{i}\right|^{2}
\nonumber \\
 & \qquad+\sum_{i<j}\Big[F''_{a_{i}}\left(\rho_{i}\right)\rho'_{a_{j}}\left(r_{ij}\right)^{2}
+F''_{a_{j}}\left(\rho_{j}\right)\rho'_{a_{i}}\left(r_{ij}\right)^{2}\Big]
\nonumber \\
 & \qquad+2\sum_{i<j}\Big[
F'_{a_{j}}\left(\rho_{j}\right)\Big(\rho''_{a_{i}}\left(r_{ij}\right)
+\frac{2}{r_{ij}}\rho'_{a_{i}}\left(r_{ij}\right)\Big)
\nonumber \\
 & \qquad\quad+F'_{a_{i}}\left(\rho_{i}\right)\Big(\rho''_{a_{j}}\left(r_{ij}\right)
+\frac{2}{r_{ij}}\rho'_{a_{j}}\left(r_{ij}\right)\Big)\Big].
\label{eq:lap_embed_final}
\end{align}

Finally, combining the embedding contribution (Eq.~\ref{eq:lap_embed_final}) with the pair contribution (Eq.~\ref{eq:lap_pair}) in Eq.~\ref{eq:lap_split} gives the explicit EAM Laplacian used in the simulations.

\subsection{Harmonic estimate of configurational-temperature fluctuations\label{app:tconf_harmonic}}

The finite-size scaling of $T_{\mathrm{conf}}$ can be estimated by expanding the potential energy around a mechanically stable configuration.
Let $\mathbf {u} $ be the vector of Cartesian displacements from this reference configuration and write
\begin{equation}
\mathcal{V}\left(\mathbf u\right)=\mathcal{V}_{0}+\frac{1}{2}\mathbf u^{T}K\mathbf u,
\label{eq:tconf_harmonic_potential_app}
\end{equation}
where $K$ is the force-constant matrix.
In this approximation,
\begin{equation}
\mathbf f=-K\mathbf u,
\label{eq:tconf_harmonic_force_app}
\end{equation}
and therefore
\begin{equation}
\sum_i \left|\mathbf f_i\right|^{2}
=
\mathbf f^{T}\mathbf f
=
\mathbf u^{T}K^{2}\mathbf u.
\label{eq:tconf_harmonic_force_square_app}
\end{equation}
The configurational-temperature denominator is the potential's Laplacian in coordinate \rev{space}.
Because $\nabla\nabla\mathcal{V}=K$ in the harmonic approximation,
\begin{equation}
\sum_i \nabla_i^2\mathcal{V}=\mathrm{Tr}\,K.
\label{eq:tconf_harmonic_lap_app}
\end{equation}
The instantaneous estimator is thus
\begin{equation}
T_{\mathrm{conf}}^{\mathrm{inst}}
=
\frac{\mathbf u^{T}K^{2}\mathbf u}{k_B\mathrm{Tr}\,K}.
\label{eq:tconf_harmonic_inst_app}
\end{equation}

To evaluate its canonical fluctuations, diagonalize the nonzero part of the force-constant matrix.
The three translational zero modes do not contribute to either trace.
With $K=Q\Lambda Q^{T}$ and $\mathbf q=Q^{T}\mathbf u$, Eq.~\ref{eq:tconf_harmonic_inst_app} becomes
\begin{equation}
T_{\mathrm{conf}}^{\mathrm{inst}}
=
\frac{1}{k_B\sum_{\alpha=1}^{g}\lambda_{\alpha}}
\sum_{\alpha=1}^{g}\lambda_{\alpha}^{2}q_{\alpha}^{2},
\label{eq:tconf_harmonic_modes_app}
\end{equation}
where $g=3(N-1)$ and $\lambda_{\alpha}>0$ are the nonzero eigenvalues.
The harmonic canonical distribution factorizes into independent Gaussian normal modes,
\begin{equation}
P\left(\{q_{\alpha}\}\right)\propto
\exp\left[-\beta\sum_{\alpha=1}^{g}\frac{1}{2}\lambda_{\alpha}q_{\alpha}^{2}\right],
\label{eq:tconf_harmonic_distribution_app}
\end{equation}
so that
\begin{equation}
\left\langle q_{\alpha}^{2}\right\rangle=\frac{k_BT}{\lambda_{\alpha}},
\qquad
\mathrm{Var}\left(q_{\alpha}^{2}\right)
=
2\left(\frac{k_BT}{\lambda_{\alpha}}\right)^{2}.
\label{eq:tconf_harmonic_q2_app}
\end{equation}
The mean of Eq.~\ref{eq:tconf_harmonic_modes_app} is therefore
\begin{equation}
\left\langle T_{\mathrm{conf}}^{\mathrm{inst}}\right\rangle
=
\frac{1}{k_B\sum_{\alpha}\lambda_{\alpha}}
\sum_{\alpha}\lambda_{\alpha}^{2}
\frac{k_BT}{\lambda_{\alpha}}
=T.
\label{eq:tconf_harmonic_mean_app}
\end{equation}
The variance follows from the independence of the normal modes:
\begin{align}
\mathrm{Var}\left(T_{\mathrm{conf}}^{\mathrm{inst}}\right)
 & =
\frac{1}{k_B^2\left(\sum_{\alpha}\lambda_{\alpha}\right)^2}
\mathrm{Var}\left(\sum_{\alpha}\lambda_{\alpha}^{2}q_{\alpha}^{2}\right)
\nonumber \\
 & =
\frac{1}{k_B^2\left(\sum_{\alpha}\lambda_{\alpha}\right)^2}
\sum_{\alpha}\lambda_{\alpha}^{4}
\mathrm{Var}\left(q_{\alpha}^{2}\right)
\nonumber \\
 & =
2T^2
\frac{\sum_{\alpha}\lambda_{\alpha}^{2}}
{\left(\sum_{\alpha}\lambda_{\alpha}\right)^2}.
\label{eq:tconf_harmonic_variance_app}
\end{align}
Equivalently,
\begin{equation}
\frac{\sigma\left(T_{\mathrm{conf}}\right)}{T}
=
\frac{\sqrt{2\mathrm{Tr}\,K^2}}{\mathrm{Tr}\,K}
=
\sqrt{
\frac{2}{g}
\frac{\left\langle \lambda^2\right\rangle}{\left\langle \lambda\right\rangle^2}
},
\label{eq:tconf_harmonic_sigma_app}
\end{equation}
where the averages over $\lambda$ are over the $g$ nonzero modes.
This gives the $N^{-1/2}$ scaling of the configurational-temperature fluctuations.

A simple Debye estimate gives the numerical prefactor used in the main text.
For acoustic modes in three dimensions, the density of states satisfies $D(\omega)\propto\omega^2$ for $0<\omega<\omega_D$.
Since $\lambda\propto\omega^2$,
\begin{equation}
\frac{\left\langle \lambda^2\right\rangle}{\left\langle \lambda\right\rangle^2}
=
\frac{\left\langle \omega^4\right\rangle}{\left\langle \omega^2\right\rangle^2}.
\label{eq:tconf_harmonic_debye_ratio_app}
\end{equation}
With the normalized Debye weight $D(\omega)=3\omega^2/\omega_D^3$,
\begin{equation}
\left\langle \omega^2\right\rangle
=
\frac{3}{5}\omega_D^2,
\qquad
\left\langle \omega^4\right\rangle
=
\frac{3}{7}\omega_D^4,
\label{eq:tconf_harmonic_debye_moments_app}
\end{equation}
and hence
\begin{equation}
\frac{\left\langle \lambda^2\right\rangle}{\left\langle \lambda\right\rangle^2}
=
\frac{25}{21}.
\label{eq:tconf_harmonic_debye_final_app}
\end{equation}
Substitution in Eq.~\ref{eq:tconf_harmonic_sigma_app} gives
\begin{equation}
\frac{\sigma\left(T_{\mathrm{conf}}\right)}{T}
\approx
\sqrt{
\frac{2}{3(N-1)}
\frac{25}{21}
},
\label{eq:tconf_harmonic_debye_sigma_app}
\end{equation}
which is Eq.~\ref{eq:tconf_fluctuations_debye}.

\section{Elastic constants in the canonical ensemble\label{app:Elastic-constant}}

This appendix derives the isothermal elastic constants used in Eq.~\ref{eq:elastic_micro} and then specializes the Born terms to the multi-component EAM potential of Eq.~\ref{eq:EAM}. The derivation follows the coordinate-transformation approach of Ref.~\cite{krief2021calculation}. Here, $\boldsymbol{\eta}$ denotes the Green--Lagrange strain and is unrelated to the Nos\'e--Hoover-chain coordinates $\eta_j$.

A homogeneous deformation maps the reference coordinates $\boldsymbol{R}_i$ to the deformed coordinates $\boldsymbol{r}_i$ through
\begin{equation}
\boldsymbol{r}_i=\boldsymbol{J}\boldsymbol{R}_i,
\end{equation}
where $\boldsymbol{J}$ is the deformation gradient. The Green--Lagrange strain is
\begin{equation}
\boldsymbol{\eta}=\frac{1}{2}\left(\boldsymbol{J}^{\mathrm{T}}\boldsymbol{J}-\boldsymbol{I}\right),
\label{eq:strain_def_app}
\end{equation}
and the deformed volume is $V(\boldsymbol{\eta})=V_0\det\boldsymbol{J}$, where $V_0$ is the reference volume. Because $\boldsymbol{\eta}$ is symmetric, we use the symmetrized derivative
\begin{equation}
D_{\alpha\beta}\equiv\frac{1}{2}\left(
\frac{\partial}{\partial\eta_{\alpha\beta}}+
\frac{\partial}{\partial\eta_{\beta\alpha}}
\right).
\label{eq:sym_strain_derivative_app}
\end{equation}
The isothermal stress and elastic constants are defined at zero applied strain by
\begin{align}
\sigma_{\alpha\beta}
&\equiv\frac{1}{V_0}
\left.D_{\alpha\beta}\mathcal{F}\right|_{\boldsymbol{\eta}=\boldsymbol{0}},
\label{eq:stress_def_app}\\
C_{\alpha\beta\gamma\delta}
&\equiv\frac{1}{V_0}
\left.D_{\alpha\beta}D_{\gamma\delta}\mathcal{F}\right|_{\boldsymbol{\eta}=\boldsymbol{0}}.
\label{eq:C_def_app}
\end{align}
At zero strain, the reference and deformed volumes are equal; below, this common volume is denoted by $V$. At zero applied stress, Eq.~\ref{eq:C_def_app} also equals the usual isothermal Cauchy stress--strain stiffness used in the main text. A finite prestress would require the corresponding geometric stress corrections.

\subsection{Canonical fluctuation formula}

In the canonical ensemble, the Helmholtz free energy is
\begin{equation}
\mathcal{F}\left(\boldsymbol{\eta}\right)
=-k_BT\ln\mathcal{Z}\left(\boldsymbol{\eta}\right),
\label{eq:free_energy_app}
\end{equation}
where $\beta\equiv\left(k_BT\right)^{-1}$. Integrating the momenta in the classical partition function gives
\begin{equation}
\mathcal{Z}\left(\boldsymbol{\eta}\right)
=\left(\prod_{i=1}^{N}\Lambda_i^{-3}\right)
\int_{V(\boldsymbol{\eta})}d^{3N}\boldsymbol{r}\,
\exp\left[-\beta\mathcal{V}\left(\boldsymbol{r}^{N}\right)\right],
\label{eq:canonical_partition_app}
\end{equation}
with $\Lambda_i=\left(2\pi\hbar^2\beta/m_i\right)^{1/2}$. The thermal wavelengths, species factorials, and other normalization factors are independent of strain. They therefore do not contribute to Eqs.~\ref{eq:stress_def_app} and \ref{eq:C_def_app}. We consequently define the configurational partition function
\begin{equation}
Z\left(\boldsymbol{\eta}\right)
\equiv
\int_{V(\boldsymbol{\eta})}d^{3N}\boldsymbol{r}\,
\exp\left[-\beta\mathcal{V}\left(\boldsymbol{r}^{N}\right)\right].
\label{eq:config_partition_app}
\end{equation}

For a configurational observable $\mathcal{A}=\mathcal{A}(\boldsymbol{r}^{N})$, the canonical average is
\begin{equation}
\left\langle\mathcal{A}\right\rangle
=\frac{1}{Z}
\int_{V(\boldsymbol{\eta})}d^{3N}\boldsymbol{r}\,
\mathcal{A}\exp\left(-\beta\mathcal{V}\right).
\label{eq:config_average_app}
\end{equation}
The integration domain depends on strain. To differentiate Eq.~\ref{eq:config_average_app}, we therefore transform the integral to the fixed reference coordinates:
\begin{equation}
\begin{split}
&\int_{V(\boldsymbol{\eta})}d^{3N}\boldsymbol{r}\,
\mathcal{A}\exp\left(-\beta\mathcal{V}\right)\\
&\qquad=\int_{V_0}d^{3N}\boldsymbol{R}\,
\left(\det\boldsymbol{J}\right)^N
\mathcal{A}\exp\left(-\beta\mathcal{V}\right).
\end{split}
\label{eq:coordinate_transform_app}
\end{equation}
All quantities on the right-hand side are evaluated at $\boldsymbol{r}_i=\boldsymbol{J}\boldsymbol{R}_i$.

Equation~\ref{eq:strain_def_app} and the derivative of a determinant give
\begin{equation}
\frac{1}{\det\boldsymbol{J}}
D_{\alpha\beta}\det\boldsymbol{J}
=\left[\left(2\boldsymbol{\eta}+\boldsymbol{I}\right)^{-1}\right]_{\alpha\beta}
\equiv M_{\alpha\beta}.
\label{eq:det_derivative_app}
\end{equation}
Differentiating Eq.~\ref{eq:coordinate_transform_app} then gives
\begin{equation}
\begin{split}
D_{\alpha\beta}
&\int_{V(\boldsymbol{\eta})}d^{3N}\boldsymbol{r}\,
\mathcal{A}e^{-\beta\mathcal{V}}\\
&=\int_{V(\boldsymbol{\eta})}d^{3N}\boldsymbol{r}\,
\left(
D_{\alpha\beta}\mathcal{A}
-\beta\mathcal{A}D_{\alpha\beta}\mathcal{V}
+N\mathcal{A}M_{\alpha\beta}
\right)e^{-\beta\mathcal{V}}.
\end{split}
\label{eq:integral_derivative_app}
\end{equation}
Setting $\mathcal{A}=1$ yields
\begin{equation}
\frac{1}{Z}D_{\alpha\beta}Z
=NM_{\alpha\beta}
-\beta\left\langle D_{\alpha\beta}\mathcal{V}\right\rangle.
\label{eq:partition_derivative_app}
\end{equation}
Combining Eqs.~\ref{eq:config_average_app}, \ref{eq:integral_derivative_app}, and \ref{eq:partition_derivative_app} gives the general strain-derivative identity
\begin{equation}
\begin{split}
D_{\alpha\beta}\left\langle\mathcal{A}\right\rangle
={}&\left\langle D_{\alpha\beta}\mathcal{A}\right\rangle\\
&-\beta\Big[
\left\langle\mathcal{A}D_{\alpha\beta}\mathcal{V}\right\rangle
-\left\langle\mathcal{A}\right\rangle
\left\langle D_{\alpha\beta}\mathcal{V}\right\rangle
\Big].
\end{split}
\label{eq:average_derivative_app}
\end{equation}
The Jacobian terms cancel in the derivative of a normalized configurational average.

From Eqs.~\ref{eq:free_energy_app} and \ref{eq:partition_derivative_app}, the first strain derivative of the free energy is
\begin{equation}
D_{\alpha\beta}\mathcal{F}
=\left\langle D_{\alpha\beta}\mathcal{V}\right\rangle
-Nk_BT M_{\alpha\beta}.
\label{eq:dF_app}
\end{equation}
We define the Born stress by
\begin{equation}
V\sigma_{\alpha\beta}^{B}
\equiv
\left.D_{\alpha\beta}\mathcal{V}\right|_{\boldsymbol{\eta}=\boldsymbol{0}}.
\label{eq:sigmaB_def_app}
\end{equation}
Because $M_{\alpha\beta}=\delta_{\alpha\beta}$ at zero strain, Eq.~\ref{eq:dF_app} gives
\begin{equation}
\sigma_{\alpha\beta}
=\left\langle\sigma_{\alpha\beta}^{B}\right\rangle
-\frac{Nk_BT}{V}\delta_{\alpha\beta}.
\label{eq:stress_born_relation_app}
\end{equation}

The derivative of the inverse metric is
\begin{equation}
D_{\alpha\beta}M_{\gamma\delta}
=-M_{\gamma\alpha}M_{\beta\delta}
-M_{\gamma\beta}M_{\alpha\delta}.
\label{eq:inverse_metric_derivative_app}
\end{equation}
Applying Eq.~\ref{eq:average_derivative_app} to $\mathcal{A}=D_{\gamma\delta}\mathcal{V}$ and differentiating Eq.~\ref{eq:dF_app} gives
\begin{equation}
\begin{split}
D_{\alpha\beta}D_{\gamma\delta}\mathcal{F}
={}&\left\langle
D_{\alpha\beta}D_{\gamma\delta}\mathcal{V}
\right\rangle\\
&-\beta\Big[
\left\langle
D_{\alpha\beta}\mathcal{V}
D_{\gamma\delta}\mathcal{V}
\right\rangle
-\left\langle D_{\alpha\beta}\mathcal{V}\right\rangle
\left\langle D_{\gamma\delta}\mathcal{V}\right\rangle
\Big]\\
&+Nk_BT\left(
M_{\gamma\alpha}M_{\beta\delta}
+M_{\gamma\beta}M_{\alpha\delta}
\right).
\end{split}
\label{eq:d2F_app}
\end{equation}
The Born elastic constants are
\begin{equation}
VC_{\alpha\beta\gamma\delta}^{B}
\equiv
\left.D_{\alpha\beta}D_{\gamma\delta}\mathcal{V}
\right|_{\boldsymbol{\eta}=\boldsymbol{0}}.
\label{eq:CB_def_app}
\end{equation}
Evaluating Eq.~\ref{eq:d2F_app} at zero strain and dividing by $V$ yields
\begin{align}
C_{\alpha\beta\gamma\delta}
={}&\left\langle C_{\alpha\beta\gamma\delta}^{B}\right\rangle
-\frac{V}{k_BT}\Big[
\left\langle\sigma_{\alpha\beta}^{B}\sigma_{\gamma\delta}^{B}\right\rangle
-\left\langle\sigma_{\alpha\beta}^{B}\right\rangle
\left\langle\sigma_{\gamma\delta}^{B}\right\rangle
\Big]
\nonumber\\
&+\frac{Nk_BT}{V}
\left(
\delta_{\alpha\gamma}\delta_{\beta\delta}
+\delta_{\alpha\delta}\delta_{\beta\gamma}
\right),
\label{eq:elastic_micro_app}
\end{align}
which is Eq.~\ref{eq:elastic_micro}. The final term originates from the strain dependence of the configurational integration measure. The momentum integral has already been evaluated in Eq.~\ref{eq:canonical_partition_app}; therefore, no kinetic--Born cross-fluctuation remains. This route is equivalent to retaining the kinetic contribution explicitly and using the statistical independence of coordinates and momenta in the canonical ensemble.

\subsection{Born terms for a multi-component EAM potential}

The squared separation of particles $i$ and $j$ under the deformation is
\begin{equation}
r_{ij}^{2}
=R_{ij,\mu}\left(2\eta_{\mu\nu}+\delta_{\mu\nu}\right)R_{ij,\nu}.
\label{eq:rij_metric_app}
\end{equation}
Hence,
\begin{equation}
D_{\alpha\beta}r_{ij}^{2}
=2R_{ij,\alpha}R_{ij,\beta},
\label{eq:dr2_deta_app}
\end{equation}
and, for any radial function $u=u(r)$,
\begin{equation}
D_{\alpha\beta}u\left(r_{ij}\right)
=u'\left(r_{ij}\right)
\frac{R_{ij,\alpha}R_{ij,\beta}}{r_{ij}}.
\label{eq:dr_deta_app}
\end{equation}
The first strain derivative of the local density is therefore
\begin{equation}
D_{\alpha\beta}\rho_i
=\sum_{k\neq i}\rho'_{a_k}\left(r_{ik}\right)
\frac{R_{ik,\alpha}R_{ik,\beta}}{r_{ik}}
\equiv G_{i,\alpha\beta}.
\label{eq:drho_deta_general_app}
\end{equation}
At zero strain, $\boldsymbol{R}_{ij}=\boldsymbol{r}_{ij}$ and
\begin{equation}
g_{i,\alpha\beta}
\equiv\left.G_{i,\alpha\beta}\right|_{\boldsymbol{\eta}=\boldsymbol{0}}
=\sum_{k\neq i}\rho'_{a_k}\left(r_{ik}\right)
\frac{r_{ik,\alpha}r_{ik,\beta}}{r_{ik}},
\label{eq:drho_deta_app}
\end{equation}
which is Eq.~\ref{eq:g_def}.

Differentiating the multi-component EAM energy gives
\begin{equation}
\begin{split}
D_{\alpha\beta}\mathcal{V}
={}&\sum_{i<j}\Big[
 v'_{a_i a_j}\left(r_{ij}\right)
+F'_{a_i}\left(\rho_i\right)\rho'_{a_j}\left(r_{ij}\right)\\
&\qquad\quad
+F'_{a_j}\left(\rho_j\right)\rho'_{a_i}\left(r_{ij}\right)
\Big]
\frac{R_{ij,\alpha}R_{ij,\beta}}{r_{ij}}\\
={}&-\sum_{i<j}f_{ij}
\frac{R_{ij,\alpha}R_{ij,\beta}}{r_{ij}},
\end{split}
\label{eq:dV_deta_app}
\end{equation}
where $f_{ij}$ is defined in Eq.~\ref{eq:Fij_eam}. Equation~\ref{eq:sigmaB_def_app} then gives
\begin{equation}
V\sigma_{\alpha\beta}^{B}
=-\sum_{i<j}f_{ij}
\frac{r_{ij,\alpha}r_{ij,\beta}}{r_{ij}},
\label{eq:sigma_born_app}
\end{equation}
which reproduces Eq.~\ref{eq:sigma_born_F}.

A second application of Eq.~\ref{eq:dr_deta_app} gives
\begin{equation}
\begin{split}
D_{\alpha\beta}D_{\gamma\delta}u\left(r_{ij}\right)
={}&\left[
 u''\left(r_{ij}\right)
-\frac{u'\left(r_{ij}\right)}{r_{ij}}
\right]\\
&\times
\frac{R_{ij,\alpha}R_{ij,\beta}
R_{ij,\gamma}R_{ij,\delta}}{r_{ij}^{2}}.
\end{split}
\label{eq:u_second_app}
\end{equation}
The pair contribution to the second derivative of the EAM energy is therefore
\begin{equation}
\begin{split}
&D_{\alpha\beta}D_{\gamma\delta}
\sum_{i<j}v_{a_i a_j}\left(r_{ij}\right)\\
&\quad=\sum_{i<j}\left[
 v''_{a_i a_j}\left(r_{ij}\right)
-\frac{v'_{a_i a_j}\left(r_{ij}\right)}{r_{ij}}
\right]
\frac{R_{ij,\alpha}R_{ij,\beta}
R_{ij,\gamma}R_{ij,\delta}}{r_{ij}^{2}}.
\end{split}
\label{eq:cb_pair_app}
\end{equation}
For the embedding contribution, the chain rule gives
\begin{equation}
\begin{split}
D_{\alpha\beta}D_{\gamma\delta}
F_{a_i}\left(\rho_i\right)
={}&F''_{a_i}\left(\rho_i\right)
G_{i,\alpha\beta}G_{i,\gamma\delta}\\
&+F'_{a_i}\left(\rho_i\right)
D_{\alpha\beta}D_{\gamma\delta}\rho_i.
\end{split}
\label{eq:cb_embed_chain_app}
\end{equation}
Equation~\ref{eq:u_second_app} applied to each density contribution yields
\begin{equation}
\begin{split}
D_{\alpha\beta}D_{\gamma\delta}\rho_i
={}&\sum_{j\neq i}\left[
\rho''_{a_j}\left(r_{ij}\right)
-\frac{\rho'_{a_j}\left(r_{ij}\right)}{r_{ij}}
\right]\\
&\times
\frac{R_{ij,\alpha}R_{ij,\beta}
R_{ij,\gamma}R_{ij,\delta}}{r_{ij}^{2}}.
\end{split}
\label{eq:d2rho_app}
\end{equation}
After summing Eq.~\ref{eq:cb_embed_chain_app} over particles and combining the ordered terms associated with each pair, the second derivative of the total potential energy becomes
\begin{equation}
\begin{split}
D_{\alpha\beta}D_{\gamma\delta}\mathcal{V}
={}&\sum_{i<j}\mathcal{X}_{ij}
\frac{R_{ij,\alpha}R_{ij,\beta}
R_{ij,\gamma}R_{ij,\delta}}{r_{ij}^{2}}\\
&+\sum_i F''_{a_i}\left(\rho_i\right)
G_{i,\alpha\beta}G_{i,\gamma\delta},
\end{split}
\label{eq:d2V_eam_general_app}
\end{equation}
where
\begin{equation}
\begin{split}
\mathcal{X}_{ij}
={}&v''_{a_i a_j}\left(r_{ij}\right)
-\frac{v'_{a_i a_j}\left(r_{ij}\right)}{r_{ij}}\\
&+F'_{a_i}\left(\rho_i\right)
\left[
\rho''_{a_j}\left(r_{ij}\right)
-\frac{\rho'_{a_j}\left(r_{ij}\right)}{r_{ij}}
\right]\\
&+F'_{a_j}\left(\rho_j\right)
\left[
\rho''_{a_i}\left(r_{ij}\right)
-\frac{\rho'_{a_i}\left(r_{ij}\right)}{r_{ij}}
\right].
\end{split}
\label{eq:Xij_general_app}
\end{equation}
At zero strain, $\mathcal{X}_{ij}=X_{ij}$, $G_{i,\alpha\beta}=g_{i,\alpha\beta}$, and $\boldsymbol{R}_{ij}=\boldsymbol{r}_{ij}$. Equations~\ref{eq:CB_def_app} and \ref{eq:d2V_eam_general_app} therefore give
\begin{equation}
\begin{split}
VC_{\alpha\beta\gamma\delta}^{B}
={}&\sum_{i<j}X_{ij}
\frac{r_{ij,\alpha}r_{ij,\beta}
r_{ij,\gamma}r_{ij,\delta}}{r_{ij}^{2}}\\
&+\sum_i F''_{a_i}\left(\rho_i\right)
g_{i,\alpha\beta}g_{i,\gamma\delta},
\end{split}
\label{eq:cborn_app}
\end{equation}
with
\begin{equation}
\begin{split}
X_{ij}
={}&v''_{a_i a_j}\left(r_{ij}\right)
-\frac{v'_{a_i a_j}\left(r_{ij}\right)}{r_{ij}}\\
&+F'_{a_i}\left(\rho_i\right)
\left[
\rho''_{a_j}\left(r_{ij}\right)
-\frac{\rho'_{a_j}\left(r_{ij}\right)}{r_{ij}}
\right]\\
&+F'_{a_j}\left(\rho_j\right)
\left[
\rho''_{a_i}\left(r_{ij}\right)
-\frac{\rho'_{a_i}\left(r_{ij}\right)}{r_{ij}}
\right].
\end{split}
\label{eq:Xij_app}
\end{equation}
Equations~\ref{eq:cborn_app} and \ref{eq:Xij_app} reproduce Eqs.~\ref{eq:cborn_micro} and \ref{eq:Xij}. When all particles have the same species, these expressions reduce to the single-component EAM result of Ref.~\cite{krief2021calculation}.

\section{\rev{Elastic constants in the isothermal--isobaric ensemble}\label{app:npt-elastic}}

\rev{This appendix outlines how the NPT stress-fluctuation formula, Eq.~\ref{eq:elastic_micro-1}, follows from the canonical result, Eq.~\ref{eq:elastic_micro_app}, by the ensemble transformation of Lebowitz, Percus, and Verlet~\cite{lebowitz1967ensemble}, as applied by Lips and Maass~\cite{lips2018stress}.}
\rev{The trajectory is assumed to sample the isothermal--isobaric distribution of the isotropic barostat of Sec.~\ref{Sec:NPT}, so the cell changes its volume at a fixed shape, and only the leading order in $1/N$ is retained.}
\rev{At a stress-free reference state, the resulting coefficients are the stress--strain coefficients.
Otherwise, they differ by the prestress terms of Refs.~\cite{wallace1972thermodynamics,lips2018stress}.}

\subsection{\rev{Volume fluctuations and ensemble transformation}}

\rev{Integrating out the momenta leaves a volume distribution proportional to $Z(V)\,e^{-\beta PV}$, with $Z(V)$ the configurational partition function of the cell of volume $V$ (Eq.~\ref{eq:config_partition_app}).}
\rev{This distribution is sharply peaked at the volume $\bar{V}$ where $P(\bar{V})=P$, and its variance, $\left\langle\Delta V^{2}\right\rangle_{P}=k_BT\left\langle V\right\rangle_{P}/K$, gives the bulk modulus $K=-V(\partial P/\partial V)_T$ along the fixed-shape path, Eq.~\ref{eq:K_npt}.}
\rev{For a cubic crystal, $K$ is the thermodynamic isothermal bulk modulus, whereas for a lower-symmetry crystal in a stress-free reference state it is the Voigt bound $\frac{1}{9}\sum_{\alpha\gamma}C_{\alpha\alpha\gamma\gamma}$.}
\rev{For intensive configurational observables $\mathcal{A}$ and $\mathcal{B}$, such as the Born stress, the NPT covariance is the canonical covariance at $\bar{V}$ plus the part carried by the volume fluctuations~\cite{lebowitz1967ensemble}:}
\begin{equation}
\color{blue}
\left\langle \Delta\mathcal{A}\Delta\mathcal{B}\right\rangle_{P}
=\left\langle \Delta\mathcal{A}\Delta\mathcal{B}\right\rangle_{\bar{V}}
+\left\langle \Delta V^{2}\right\rangle_{P}\mathcal{A}'\mathcal{B}'
+O\left(N^{-2}\right),
\label{eq:LPV_app}
\end{equation}
\rev{with $\mathcal{A}'\equiv\partial\left\langle\mathcal{A}\right\rangle_{V}/\partial V$ at $\bar{V}$.}
\rev{Equation~\ref{eq:LPV_app} is the identity quoted in Sec.~\ref{Sec:NPT}, and to the same order the averages of the Born constants and of $Nk_BT/V$ may be evaluated in either ensemble.}

\subsection{\rev{NPT fluctuation formula}}

\rev{Evaluating Eq.~\ref{eq:elastic_micro_app} at $\bar{V}$ and replacing the canonical Born-stress covariance with Eq.~\ref{eq:LPV_app} gives}
\begin{equation}
\color{blue}
\begin{split}
C_{\alpha\beta\gamma\delta}
={}&\left\langle C^{B}_{\alpha\beta\gamma\delta}\right\rangle_{P}
-\frac{\left\langle V\right\rangle_{P}}{k_BT}
\left\langle \Delta\sigma^{B}_{\alpha\beta}\Delta\sigma^{B}_{\gamma\delta}\right\rangle_{P}\\
&+\frac{\left\langle V\right\rangle_{P}\left\langle \Delta V^{2}\right\rangle_{P}}{k_BT}\,
\partial_{V}\!\left\langle\sigma^{B}_{\alpha\beta}\right\rangle_{V}
\partial_{V}\!\left\langle\sigma^{B}_{\gamma\delta}\right\rangle_{V}\\
&+\left\langle\frac{Nk_BT}{V}\right\rangle_{P}
\left(\delta_{\alpha\gamma}\delta_{\beta\delta}+\delta_{\alpha\delta}\delta_{\beta\gamma}\right).
\end{split}
\label{eq:npt_general_app}
\end{equation}
\rev{Equation~\ref{eq:npt_general_app} uses no crystal symmetry and requires only that the volume fluctuates at fixed cell shape.
Its third term removes the volume-driven part of the stress fluctuations.}
\rev{The code does not evaluate these volume derivatives, and for a non-cubic cell held at an imposed shape the equation yields the elastic constants at that shape, prestress included.}
\rev{The zero-stress cell of a lower-symmetry crystal must therefore be found separately, for example with an anisotropic barostat, as for $\mathrm{L}1_0$ CuZn in \ref{app:validation}, or from the NVT stress at a few trial $c/a$ ratios.}

\rev{At fixed volume, $\sigma'_{\alpha\beta}\equiv\sigma^{B}_{\alpha\beta}-(Nk_BT/V)\,\delta_{\alpha\beta}$ differs from $\sigma^{B}_{\alpha\beta}$ by a constant, so Eq.~\ref{eq:npt_general_app} holds with $\sigma'$ in place of $\sigma^{B}$.}
\rev{By Eq.~\ref{eq:stress_born_relation_app}, $\left\langle\sigma'_{\alpha\beta}\right\rangle_{V}$ is the thermodynamic stress.
Cubic symmetry keeps it hydrostatic along the dilation path, so $\partial_{V}\left\langle\sigma'_{\alpha\beta}\right\rangle_{V}=(K/V)\,\delta_{\alpha\beta}$.}
\rev{With $\left\langle\Delta V^{2}\right\rangle_{P}=k_BT\left\langle V\right\rangle_{P}/K$, the third term becomes $K\delta_{\alpha\beta}\delta_{\gamma\delta}$, and Eq.~\ref{eq:npt_general_app} reduces to Eq.~\ref{eq:elastic_micro-1}, the bulk limit of Eq.~(12) of Ref.~\cite{lips2018stress} after the momenta are integrated out [their Eqs.~(15) and (16)].}
\rev{For the ideal gas, $\sigma^{B}\equiv0$, $C^{B}\equiv0$, and $K=P$, and Eq.~\ref{eq:elastic_micro-1} gives $C_{11}=2P$, $C_{12}=0$, and $C_{44}=P$, the values of the canonical formula.}

\subsection{\rev{Sensitivity to the barostat relaxation time and the trajectory length}\label{app:npt-sensitivity}}

\rev{For $C_{11}$ and $C_{12}$, Eq.~\ref{eq:elastic_micro-1} combines two large terms that are both set by the sampled variance $\left\langle\Delta V^{2}\right\rangle$, the volume-driven part of the stress-fluctuation term and $K\delta_{\alpha\beta}\delta_{\gamma\delta}$.}
\rev{A run that overestimates $\left\langle\Delta V^{2}\right\rangle$ by a fraction $\epsilon$ obtains a stress-fluctuation term larger by $\approx\epsilon K$ and a $K$ smaller by $\approx\epsilon K$, so the error of $C_{11}$ and $C_{12}$ is about twice the error of $K$.}

\begin{figure*}[tbp]
\centering
\includegraphics[width=0.95\textwidth]{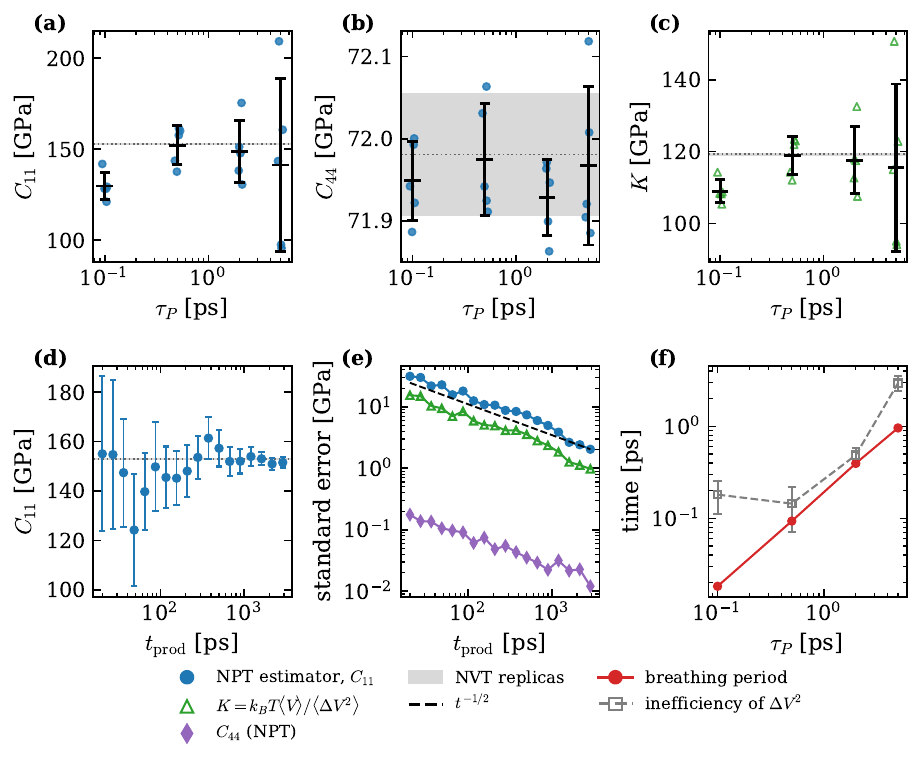}
\caption{\rev{Sensitivity of the NPT elastic-constant estimator, Eq.~\ref{eq:elastic_micro-1}, for 6 at.\% Zn $\alpha$-brass at 300~K (500 atoms).
(a)--(c) $C_{11}$ and $C_{44}$ from Eq.~\ref{eq:elastic_micro-1} (filled circles), and $K$ from the volume fluctuations, Eq.~\ref{eq:K_npt} (open triangles), versus the barostat relaxation time $\tau_P$, with five velocity seeds per $\tau_P$ (200~ps production each).
Dots are single runs, and black bars show the mean and standard deviation.
The grey band is the mean $\pm$ standard deviation of the nine NVT velocity replicas of Fig.~\ref{fig:error-bars-combined}.
(d) $C_{11}$ versus production time for prefixes of one 2.9~ns NPT trajectory ($\tau_P=0.5$~ps, a different Zn placement), with block-jackknife standard errors.
The band is an NVT run of the same configuration at its mean NPT volume.
(e) Block-jackknife standard errors of $C_{11}$, $C_{44}$, and $K$ versus production time, with a $t^{-1/2}$ guide.
(f) Period of the box-volume oscillation and statistical inefficiency of $\Delta V^{2}$ (10~ps blocks) versus $\tau_P$, mean and standard deviation over seeds.}}
\label{fig:B4-npt-sensitivity}
\end{figure*}

\rev{Figure~\ref{fig:B4-npt-sensitivity} shows how the NPT estimator, Eq.~\ref{eq:elastic_micro-1}, depends on the barostat relaxation time $\tau_P$ and on the trajectory length for 6 at.\% Zn $\alpha$-brass at 300~K (500 atoms).}
\rev{For $\tau_P$ between 0.5 and 5~ps, the seed-averaged $C_{11}$ is consistent with the NVT value, but its scatter over five seeds grows rapidly with $\tau_P$ [Fig.~\ref{fig:B4-npt-sensitivity}(a)].}
\rev{For $\tau_P=0.1$~ps, the scatter is smaller, but $C_{11}=129.8\pm7.5$~GPa and the volume-fluctuation modulus of Eq.~\ref{eq:K_npt}, $K=109.0\pm3.2$~GPa, are biased low (mean $\pm$ standard deviation over seeds, NVT: $C_{11}=152.86\pm0.11$~GPa and $K=119.25\pm0.11$~GPa) [Fig.~\ref{fig:B4-npt-sensitivity}(a,c)].}
\rev{The volume then oscillates with a period of 0.018~ps, only nine 2~fs timesteps, and the integration error of this fast mode inflates $\left\langle\Delta V^{2}\right\rangle$.}
\rev{The production value $\tau_P=0.5$~ps is therefore the smallest tested value with no bias resolved at the present precision.}
\rev{Above this value, $\tau_P$ sets the time scale of the volume fluctuations: the box oscillates with a period of about $0.19\,\tau_P$, and the statistical inefficiency of $\Delta V^{2}$, which sets the error of $K$, grows with it [Fig.~\ref{fig:B4-npt-sensitivity}(f)].}
\rev{Because $W\propto T$, this period scales as $T^{1/2}$ at fixed $\tau_P$ and falls to about six timesteps at 5~K.}
\rev{In the 5~K NPT runs of the sweep, the volume-fluctuation $K$ lies 20--40\% below the NVT bulk modulus.}
\rev{The 5~K NPT values of $C_{11}$, $C_{12}$, and $E$ (Fig.~\ref{fig:moduli_vs_temp}) are also biased low.}
\rev{The shear constant $C_{44}$ is independent of $\tau_P$ within 0.05~GPa [Fig.~\ref{fig:B4-npt-sensitivity}(b)].}
\rev{Along a single 2.9~ns NPT trajectory at $\tau_P=0.5$~ps [Fig.~\ref{fig:B4-npt-sensitivity}(d,e)], the error of $C_{11}$ decays from 10.7~GPa after 200~ps to 2.0~GPa after 2.9~ns, somewhat faster than $t^{-1/2}$.}
\rev{There, $C_{11}=151.6\pm2.0$~GPa agrees with the NVT value of the same configuration, $153.0\pm0.2$~GPa (standard errors).}
\rev{Extrapolated from the last point as $t^{-1/2}$, the 0.15~GPa precision of a 200~ps NVT run would require about 0.5~$\mu$s of NPT sampling, more than three orders of magnitude longer.}

\section{Workflow summary\label{app:workflow}}

\begin{figure*}[tbp]
\centering
\includegraphics[width=0.95\textwidth]{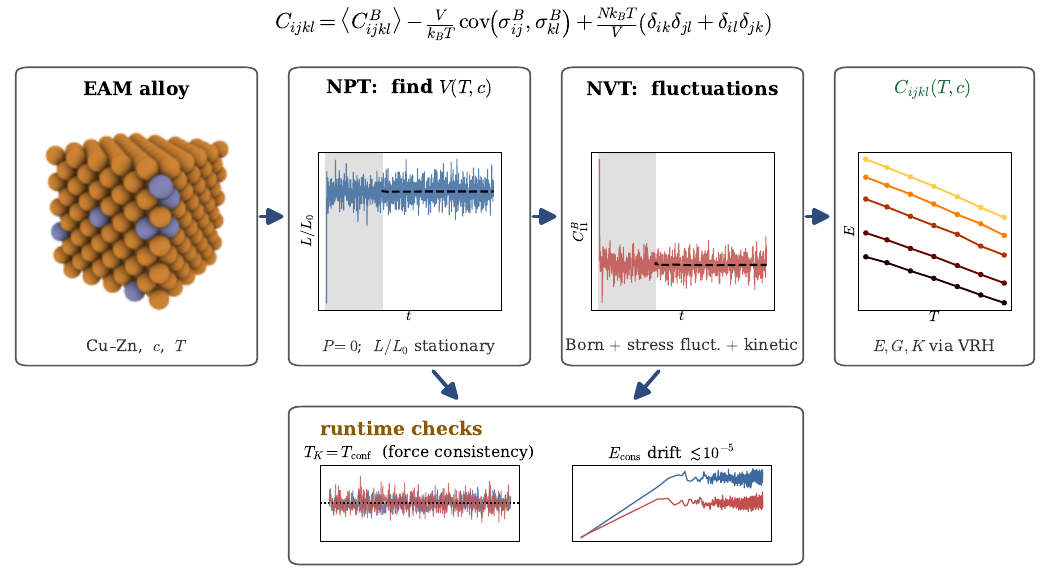}
\caption{Summary of the workflow.
An NPT equilibration at zero pressure yields the equilibrium volume $V(T,c)$; an NVT production run at this volume accumulates the Born, stress-fluctuation, and kinetic contributions to the isothermal elasticity tensor (top equation; Eq.~\ref{eq:elastic_micro}).
Runtime checks---conservation of the extended Hamiltonian and agreement of the kinetic and configurational temperatures---\rev{monitor} each stage.
Polycrystalline moduli follow from the tensor by Voigt--Reuss--Hill averaging in post-processing.
The thumbnails show data from the representative 6 at.\% Zn, 300~K run (cf. Figs.~\ref{fig:temp-hist}--\ref{fig:born-elastic-convergence} and \ref{fig:conservation}) and the NVT Young's modulus sweep of Fig.~\ref{fig:moduli_vs_temp}.}
\label{fig:workflow-summary}
\end{figure*}

Figure~\ref{fig:workflow-summary} summarizes the computational workflow and its runtime diagnostics.

\section{\rev{Benchmarks and verification}\label{app:benchmarks}}

\rev{The code is distributed with three benchmarks for verifying an installation (Table~\ref{tab:benchmarks}, code version 1.2).}
\rev{Each benchmark consists of an input script that uses only the files of the repository and a file of expected values with tolerances.
A common script, \texttt{verify.py}, reads the output, prints PASS or FAIL for every quantity, and returns a nonzero exit status if any check fails.}
\rev{All benchmarks run serially on one core.}

\rev{Benchmark S checks the analytic forces, Born stress, Born constants $C^{B}_{ab}$, and configurational-temperature Laplacian of a fixed, distorted 256-atom Cu--Zn cell against finite differences, and short NVE, NVT, and NPT runs check the conservation properties of the integrators.}
\rev{It also compares the energy, forces, virial, and Born matrix of a fixed 500-atom Ni--Al--Co cell with stored LAMMPS values, which tests potentials with three elements.}
\rev{Benchmark Z1 is the complete NPT$\to$NVT calculation of Sec.~\ref{subsec:workflow-6pct}, with the same seeds as Figs.~\ref{fig:temp-hist}--\ref{fig:conservation}.}
\rev{Benchmark L1 is the first of the nine CuZn$_3$ replicas of Table~\ref{tab:elastic-avg}.}
\rev{It also checks that the 5~K constants lie within 0.2\% of the 0~K reference values.}
\rev{The shear components, which the orthorhombic cell of benchmark S cannot strain, are checked through $C_{44}$ and $C_{44}^{B}$ in Z1 and L1.}
\rev{Running the benchmarks needs only the code itself.
The comparison with LAMMPS is reported in Sec.~\ref{subsec:validation-full-tensor}.}

\rev{The tolerances of Z1 and L1 follow from the per-run standard errors and the velocity-replica scatter of the reference runs, and their construction is documented with the benchmarks.}
\rev{All checks of the three benchmarks pass.}

\begin{table}[tbp]
\centering
\caption{\rev{Benchmarks distributed with the code.
Runtimes are wall-clock times of version 1.2 with its default build options on one core of an Intel Xeon Gold 6534 processor, with the default quintic interpolation of the tabulated potential and, after the slash, with the cubic B-spline interpolation of earlier versions. The NPT values of $C_{11}$, $C_{12}$, and $K$ are reported for information, without tolerances.}}
\label{tab:benchmarks}
\small
\setlength{\tabcolsep}{3pt}
\begin{tabular}{p{0.06\columnwidth}p{0.33\columnwidth}p{0.32\columnwidth}p{0.17\columnwidth}}
\hline
\rev{ID} & \rev{System and protocol} & \rev{Checked quantities} & \rev{Time} \\
\hline
\rev{S} & \raggedright\rev{256-atom distorted Cu--Zn cell and 500-atom distorted Ni--Al--Co cell (static), and 500 atoms, 6~at.\% Zn, 300~K, 2--4~ps NVE, NVT, and NPT} & \raggedright\rev{forces, Born stress, $C^{B}_{ab}$, Laplacian versus finite differences, Ni--Al--Co energy, forces, virial, and Born matrix versus LAMMPS, NVE $\Delta t^{2}$ scaling, conserved energy} & \rev{35~s /\newline 71~s} \\
\rev{Z1} & \raggedright\rev{6 at.\% Zn, 300~K, 500 atoms, NPT$\to$NVT, $2\times(5+10)\times10^{4}$ steps (Sec.~\ref{subsec:workflow-6pct})} & \raggedright\rev{$L/L_{0}$, $C_{ij}$ and their Born, fluctuation and kinetic parts, $T_K$, $T_{\mathrm{conf}}$, pressure, conserved energy} & \rev{19~min /\newline 38~min} \\
\rev{L1} & \raggedright\rev{$\mathrm{L}1_2$ CuZn$_3$, 5~K, 500 atoms, same protocol (Table~\ref{tab:elastic-avg})} & \raggedright\rev{as Z1, and deviation from the 0~K reference} & \rev{17~min /\newline 33~min} \\
\hline
\end{tabular}
\end{table}

\section{\rev{Statistical errors of single runs}\label{app:errors}}

\rev{The per-run standard errors of Sec.~\ref{subsec:uncertainty} were compared with the replica scatter at three state points, 6 at.\% Zn at 300~K and 6 and 30 at.\% Zn at 800~K, each with nine Zn-placement and nine velocity seeds.}
\rev{The errors of the Born terms come from block averaging, and those of the stress-fluctuation term, the total constants, and the moduli from a bootstrap over 64 blocks of 3.1~ps.}
\rev{The correlation times are short (Table~\ref{tab:B3-tau-se}), so a 200~ps NVT run contains about $5\times10^{3}$ independent samples of the fluctuation estimator.}

\begin{figure*}[tbp]
\centering
\includegraphics[width=\textwidth]{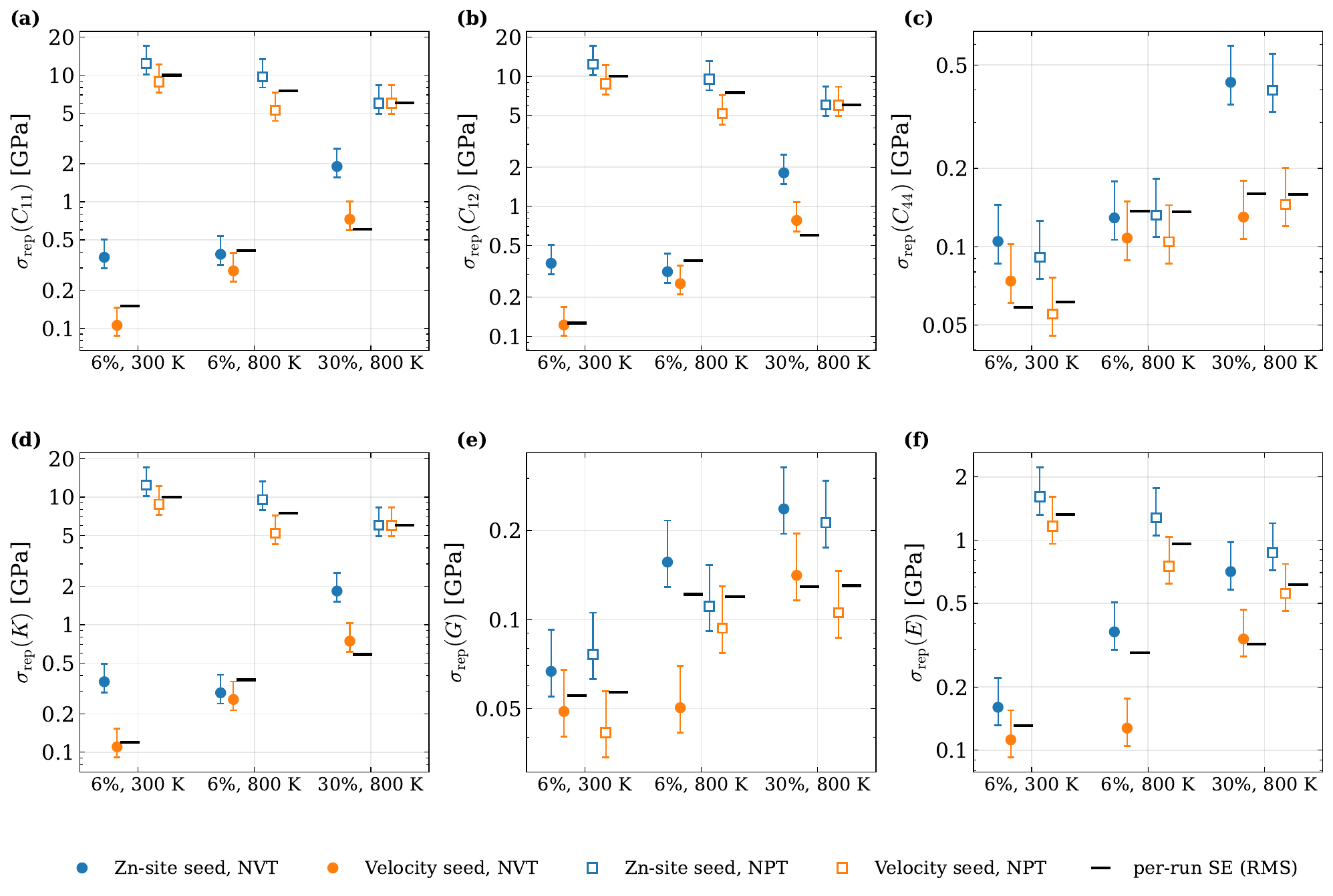}
\caption{\rev{Error model at three state points: 6 at.\% Zn at 300~K, and 6 and 30 at.\% Zn at 800~K (NPT and NVT protocols, nine replicas per set, logarithmic scale), for (a) $C_{11}$, (b) $C_{12}$, (c) $C_{44}$, (d) $K$, (e) $G$, and (f) $E$.
Symbols show the replica standard deviations $\sigma_{\mathrm{rep}}$ for the Zn-site-seed (blue) and velocity-seed (orange) sets, with filled circles for NVT and open squares for NPT, and 68\% confidence intervals for a nine-sample standard deviation.
Black bars show the root-mean-square standard error obtained from every single run by block bootstrap.
For the velocity-seed sets, it agrees with the replica scatter, and the excess of the Zn-site-seed scatter measures the variability between Zn arrangements.}}
\label{fig:error-model}
\end{figure*}

\rev{For the velocity-seed sets, the ratio of the replica standard deviation to the per-run standard error lies within the 95\% sampling interval of a nine-replica standard deviation, 0.52--1.48, in 34 of 36 cases (Fig.~\ref{fig:error-model}).}
\rev{The two exceptions lie below the interval, so the per-run errors are conservative there.}
\rev{Over the NVT sweep, the per-run standard error of $C_{11}$ ranges from 0.002~GPa (Cu, 5~K) to 0.68~GPa (36~at.\% Zn, 800~K), and that of $E$ from 0.001 to 0.35~GPa.}
\rev{At 5~K, the block errors can underestimate the trajectory error by up to a factor of two.}

\rev{Subtracting the trajectory variance in quadrature, the variability between Zn arrangements contributes about 0.3~GPa to the NVT $C_{11}$ at 6 at.\% Zn and 300~K and about 1.8~GPa at 30 at.\% Zn and 800~K.}
\rev{The other sweep points carry per-run standard errors only.}

\begin{table*}[tbp]
\centering
\caption{\rev{Autocorrelation times and statistical uncertainties at the three replica state points (500 atoms, 200~ps production, nine replicas per set).
$C^{\mathrm{fl}}_{11}$ is the stress-fluctuation contribution to $C_{11}$ (NVT).
$\tau_{\mathrm{int}}$ is from block averaging of the per-step series: the Born stress $\sigma^{B}_{xx}$ and the per-step stress-fluctuation estimator for $C_{11}$, in NVT and NPT.
$\delta$ is the root-mean-square per-run block-bootstrap standard error, and $s_{v}$ and $s_{p}$ are the replica standard deviations of the velocity-seed and Zn-placement-seed sets.
Moduli are Voigt--Reuss--Hill averages, and all uncertainties are in GPa.}}
{\color{blue}
\label{tab:B3-tau-se}
\begin{tabular}{lccc}
\hline
 & 6 at.\% Zn, 300~K & 6 at.\% Zn, 800~K & 30 at.\% Zn, 800~K \\
\hline
$C^{\mathrm{fl}}_{11}$ (NVT) [GPa] & 10.9 & 29.8 & 37.8 \\
$\tau_{\mathrm{int}}(\sigma^{B}_{xx})$, NVT [ps] & 0.13 & 0.07 & 0.04 \\
$\tau_{\mathrm{int}}(C^{\mathrm{fl}}_{11})$, NVT / NPT [ps] & 0.019 / 0.082 & 0.020 / 0.071 & 0.024 / 0.053 \\
$\delta C_{11}$, NVT / NPT & 0.15 / 10.0 & 0.41 / 7.5 & 0.61 / 6.1 \\
$s_{v}(C_{11})$ / $s_{p}(C_{11})$, NVT & 0.11 / 0.36 & 0.28 / 0.38 & 0.73 / 1.90 \\
$\delta C_{44}$, NVT & 0.06 & 0.14 & 0.16 \\
$s_{v}(C_{44})$ / $s_{p}(C_{44})$, NVT & 0.07 / 0.10 & 0.11 / 0.13 & 0.13 / 0.43 \\
$\delta E$, NVT / NPT & 0.13 / 1.3 & 0.29 / 0.96 & 0.32 / 0.62 \\
$s_{v}(E)$ / $s_{p}(E)$, NVT & 0.11 / 0.16 & 0.13 / 0.37 & 0.34 / 0.71 \\
$s_{p}(C^{B}_{11})$ / $s_{v}(C^{B}_{11})$, NVT & 0.28 / 0.01 & 0.25 / 0.02 & 1.13 / 0.02 \\
\hline
\end{tabular}}
\end{table*}

\section{\rev{Finite-size convergence}\label{app:finite-size}}

\begin{figure*}[tbp]
\centering
\includegraphics[width=0.95\textwidth]{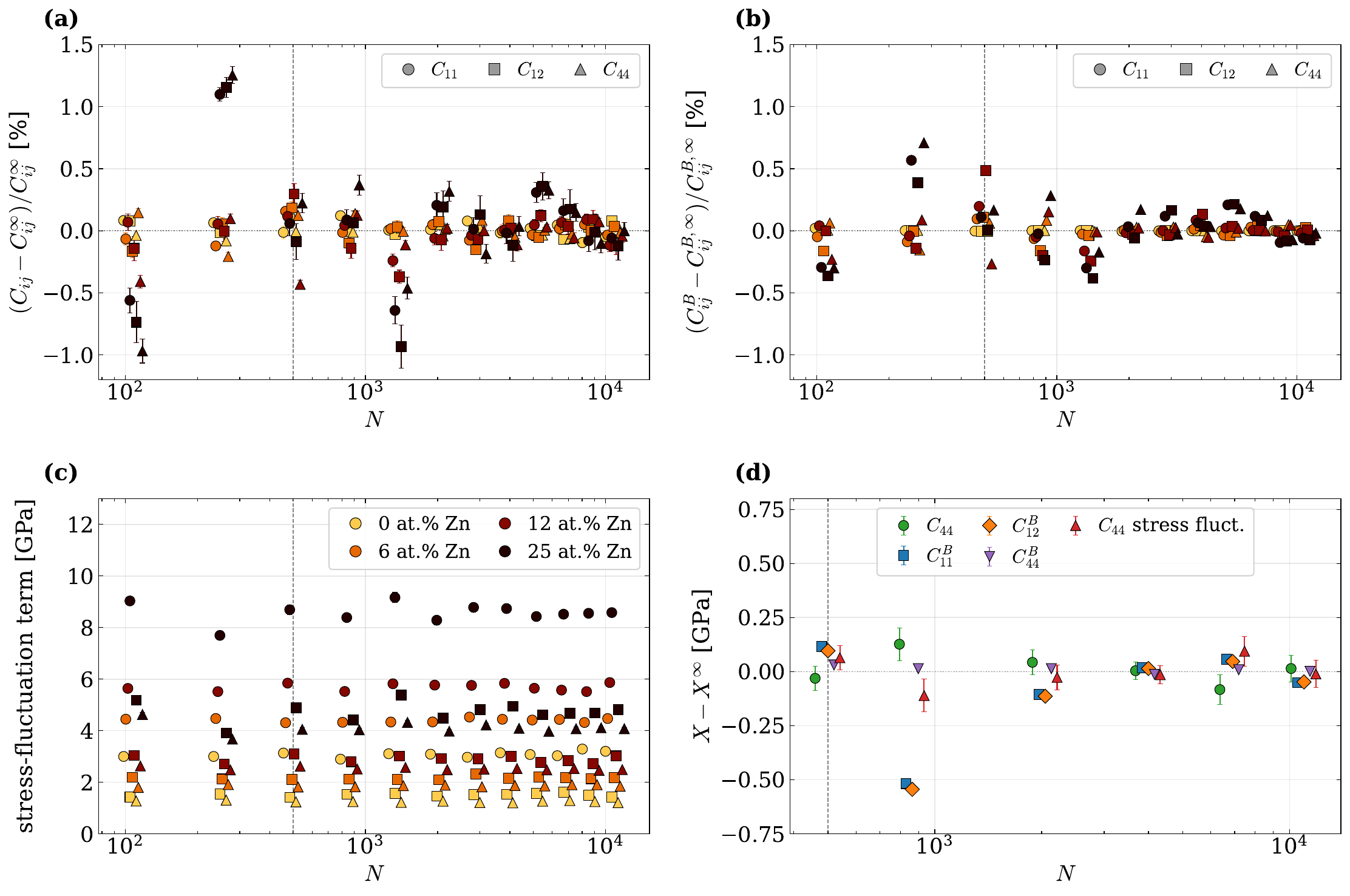}
\caption{\rev{Finite-size convergence of the elastic constants and their contributions for $\alpha$-brass.
(a)--(c) NVT runs at 100~K for 0, 6, 12, and 25 at.\% Zn (colors) in cubic cells of $N=108$ to $10{,}976$ atoms at the fixed lattice parameter $a=3.6345$~\AA{}, with one random Zn arrangement per cell.
(a) Relative deviation of the total $C_{11}$ (circles), $C_{12}$ (squares), and $C_{44}$ (triangles) from the extrapolated value $C^{\infty}$ of a fit $C(N)=C^{\infty}+b/N$ to the cells with $N\geq256$.
(b) The same for the Born terms.
(c) Stress-fluctuation term (the subtracted second term of Eq.~\ref{eq:elastic_micro}).}
\rev{(d) NPT runs for 6 at.\% Zn at 300~K, $N=500$ to $10{,}976$: deviation of $C_{44}$, of the Born terms $C^{B}_{11}$, $C^{B}_{12}$, and $C^{B}_{44}$, and of the $C_{44}$ stress-fluctuation term from their extrapolated values.
The NPT $C_{11}$ and $C_{12}$, with standard errors of 9--12~GPa at every $N$, are not shown.}
\rev{Error bars are standard errors of the trajectory average from a delete-one-block jackknife over 20 blocks of 10~ps and do not include the scatter between Zn arrangements.
Symbols are offset horizontally for clarity, and the dashed vertical line marks $N=500$.}}
\label{fig:finite-size}
\end{figure*}

\rev{This appendix examines how the elastic constants and their Born and stress-fluctuation contributions depend on the system size.}
\rev{Two size series up to $N=10{,}976$ atoms were analyzed (Fig.~\ref{fig:finite-size}): NVT at 100~K for 0, 6, 12, and 25 at.\% Zn, with one random Zn arrangement per cell, and NPT at 300~K for 6 at.\% Zn.}
\rev{The NVT series is at the fixed lattice parameter $a=3.6345$~\AA{}, that is, at constant density, with pressures of 0.7--5.6~GPa.}
\rev{Each quantity was fitted to $C(N)=C^{\infty}+b/N$ for $N\geq256$, with weights that combine the trajectory standard error and an arrangement scatter proportional to $N^{-1/2}$, set so that $\chi^{2}$ per degree of freedom is at most unity.}

\rev{For pure Cu, $C_{11}$, $C_{12}$, and $C_{44}$ at $N=500$ agree with $C^{\infty}$ within 0.1\%.}
\rev{For the alloys, the fitted $1/N$ term is consistent with zero: the offset at $N=500$ is at most $0.08\pm0.12\%$ at 6 and 12 at.\% Zn, and 0.2--0.4\% with uncertainties of 0.3--0.4\% at 25 at.\% Zn.}
\rev{Individual 500-atom values differ from $C^{\infty}$ by up to 0.43\%, mainly through the Born term and with alternating signs, as expected for arrangement variability.}
\rev{The stress-fluctuation term shows no size trend either, and its excess over pure Cu, the disorder-induced contribution of Sec.~\ref{subsec:elastic-sweeps}, persists at large $N$.}
\rev{In NPT at 300~K, $C_{44}$ and its Born and fluctuation terms at $N=500$ lie within 0.12~GPa of their extrapolated values.}
\rev{The Born terms $C^{B}_{11}$ and $C^{B}_{12}$ of the 864-atom cell lie 0.5~GPa below the others [Fig.~\ref{fig:finite-size}(d)].}
\rev{The same Zn arrangement gives the same offset at 100~K, so it is a property of that arrangement and not a size effect.}
\rev{Larger cells do not make the fluctuation estimator more precise: at 6 at.\% Zn and 100~K, the NVT standard error of $C_{11}$ is 0.07~GPa at both $N=500$ and $N=10{,}976$.}

\section{\rev{Validation against LAMMPS and explicit deformation}\label{app:validation}}

\rev{The LAMMPS stress-fluctuation reference takes the Born term from \texttt{compute born/matrix}~\cite{clavier2023computation} and the fluctuation term from the per-step virial stress.}
\rev{The explicit-deformation reference applies strains of $\pm0.25\%$ and $\pm0.5\%$ and takes central differences of the time-averaged stress in NVT runs at fixed strain.}
\rev{All LAMMPS runs started from the first configuration of the corresponding NVT run of the present code, so both codes sample the same Zn arrangement at the same volume.}
\rev{The $\mathrm{L}1_0$ cell was first equilibrated with an anisotropic LAMMPS barostat at 300~K and zero pressure ($a=2.5236$~\AA{}, $c=4.0226$~\AA{}).}
\rev{The comparison uses matched tensor components (Table~\ref{tab:B1-validation}).}

\rev{The Born terms of the two codes agree to within 0.03\% at the alloy state points and 0.06\% for $\mathrm{L}1_0$.}
\rev{The stress-fluctuation terms, up to 37~GPa, agree within 1.5 combined standard errors.}
\rev{The two strain amplitudes agree within their uncertainties, so nonlinear-elastic contributions are below the statistical resolution.}
\rev{The NPT $C_{44}$ agrees with both references.}
\rev{The NPT $C_{11}$ and $C_{12}$ show no bias that the present data can resolve (largest deviation 2.5 standard errors), but their uncertainty is 6 (800~K) to 90 (100~K) times that of the NVT estimate from a trajectory of the same length.}

\rev{The ternary test of Sec.~\ref{subsec:elastic-sweeps} (Table~\ref{tab:B6-ternary}) used 500-atom random fcc cells with 400 Ni, 50 Al, and 50 Co atoms and the potential of Ref.~\cite{purjapun2015interatomic}, in which all six pair functions and all three embedding functions contribute.}
\rev{Four runs of the present code with different velocity seeds followed the NPT-then-NVT workflow (200~ps of NVT each), and LAMMPS was run for 1~ns from each of the same configurations.}
\rev{Both data sets were evaluated with Eq.~\ref{eq:elastic_micro} and averaged over cubic-equivalent components.}
\rev{The quoted standard errors are the larger of the block-jackknife and the across-run estimates.}

\begin{figure*}[tbp]
\centering
\includegraphics[width=0.9\textwidth]{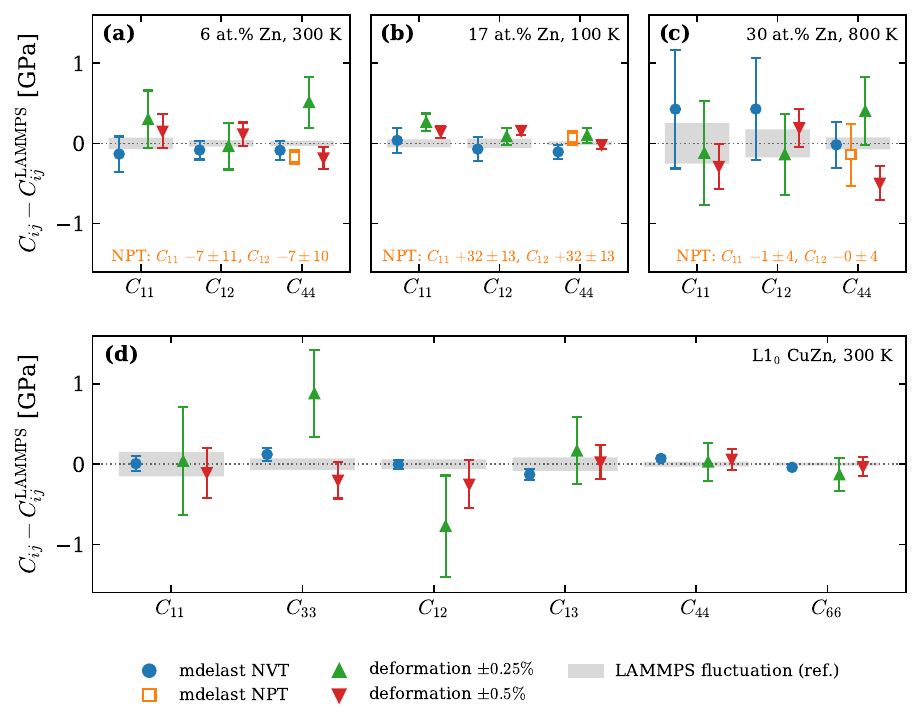}
\caption{\rev{Deviation of the isothermal elastic constants from the LAMMPS stress-fluctuation reference (grey band, its standard error) for (a)--(c) random $\alpha$-brass with 6, 17, and 30 at.\% Zn at 300, 100, and 800~K and (d) $\mathrm{L}1_0$ CuZn at 300~K.
Circles show the present code in NVT, open squares in NPT, and triangles show LAMMPS deformation with strains of $\pm0.25\%$ (up) and $\pm0.5\%$ (down).
The NPT $C_{11}$ and $C_{12}$ are given in the panels in GPa.}}
\label{fig:B1-validation}
\end{figure*}

\begin{table*}[tbp]
\centering
\caption{\rev{Isothermal elastic constants (GPa) from the present code (NVT and NPT stress fluctuation) and from two LAMMPS references (NVT stress fluctuation and explicit deformation with strains of $\pm0.5\%$ and $\pm0.25\%$).
Numbers in parentheses are standard errors in the last quoted digits (block bootstrap of the complete estimator over 20 blocks, and for several seeds the larger of the propagated and the seed-to-seed standard error).
Matched tensor components are listed: $C_{11}=C_{xxxx}$, $C_{12}=(C_{xxyy}+C_{xxzz})/2$, $C_{44}=C_{yzyz}$ for the random alloys, and the tetragonal set with $c$ along $z$ for $\mathrm{L}1_0$ CuZn.
The NVT and NPT values for the alloys come from single $10^{5}$-step runs, and the $\mathrm{L}1_0$ NVT value is the mean of twelve such runs.
The LAMMPS fluctuation values are means of three $5\times10^{5}$-step runs, and each strained run comprised $5\times10^{5}$ steps.}}
\label{tab:B1-validation}
\begin{tabular}{lcccccc}
\hline
 & \multicolumn{3}{c}{\rev{6 at.\% Zn, 300~K}} & \multicolumn{3}{c}{\rev{17 at.\% Zn, 100~K}} \\
\rev{Method} & \rev{$C_{11}$} & \rev{$C_{12}$} & \rev{$C_{44}$} & \rev{$C_{11}$} & \rev{$C_{12}$} & \rev{$C_{44}$} \\
\hline
\rev{Present code, NVT}        & \rev{153.03(22)} & \rev{102.68(12)} & \rev{71.62(12)} & \rev{154.34(15)} & \rev{103.81(15)} & \rev{70.50(8)} \\
\rev{Present code, NPT}        & \rev{146(11)}    & \rev{96(10)}     & \rev{71.54(9)}  & \rev{187(13)}    & \rev{136(13)}    & \rev{70.67(9)} \\
\rev{LAMMPS, fluctuation}      & \rev{153.16(7)}  & \rev{102.77(4)}  & \rev{71.71(3)}  & \rev{154.30(5)}  & \rev{103.88(6)}  & \rev{70.60(2)} \\
\rev{LAMMPS, deformation 0.5\%}  & \rev{153.32(21)} & \rev{102.88(14)} & \rev{71.53(14)} & \rev{154.45(7)}  & \rev{104.04(5)}  & \rev{70.59(5)} \\
\rev{LAMMPS, deformation 0.25\%} & \rev{153.46(36)} & \rev{102.73(29)} & \rev{72.22(32)} & \rev{154.56(11)} & \rev{103.97(10)} & \rev{70.70(9)} \\
\hline
 & \multicolumn{3}{c}{\rev{30 at.\% Zn, 800~K}} & & & \\
\rev{Method} & \rev{$C_{11}$} & \rev{$C_{12}$} & \rev{$C_{44}$} & & & \\
\hline
\rev{Present code, NVT}        & \rev{112.96(74)} & \rev{82.69(63)} & \rev{45.51(29)} & & & \\
\rev{Present code, NPT}        & \rev{111(4)}     & \rev{82(4)}     & \rev{45.38(39)} & & & \\
\rev{LAMMPS, fluctuation}      & \rev{112.54(25)} & \rev{82.27(18)} & \rev{45.52(8)}  & & & \\
\rev{LAMMPS, deformation 0.5\%}  & \rev{112.25(29)} & \rev{82.46(23)} & \rev{45.02(21)} & & & \\
\rev{LAMMPS, deformation 0.25\%} & \rev{112.42(64)} & \rev{82.13(50)} & \rev{45.93(43)} & & & \\
\hline
 & \multicolumn{6}{c}{\rev{$\mathrm{L}1_0$ CuZn, 300~K}} \\
\rev{Method} & \rev{$C_{11}$} & \rev{$C_{33}$} & \rev{$C_{12}$} & \rev{$C_{13}$} & \rev{$C_{44}$} & \rev{$C_{66}$} \\
\hline
\rev{Present code, NVT}        & \rev{175.37(10)} & \rev{162.59(8)}  & \rev{70.00(6)}  & \rev{85.72(7)}  & \rev{52.32(3)}  & \rev{9.20(3)} \\
\rev{LAMMPS, fluctuation}      & \rev{175.36(15)} & \rev{162.47(7)}  & \rev{70.01(6)}  & \rev{85.85(8)}  & \rev{52.25(3)}  & \rev{9.24(2)} \\
\rev{LAMMPS, deformation 0.5\%}  & \rev{175.26(31)} & \rev{162.27(23)} & \rev{69.76(30)} & \rev{85.88(22)} & \rev{52.31(13)} & \rev{9.20(12)} \\
\rev{LAMMPS, deformation 0.25\%} & \rev{175.40(68)} & \rev{163.35(54)} & \rev{69.24(63)} & \rev{86.02(42)} & \rev{52.28(24)} & \rev{9.10(21)} \\
\hline
\end{tabular}
\end{table*}

\section{\rev{Sensitivity of the configurational temperature to inconsistent forces}\label{app:tconf-sensitivity}}

\begin{figure*}[tbp]
\centering
\includegraphics[width=0.65\textwidth]{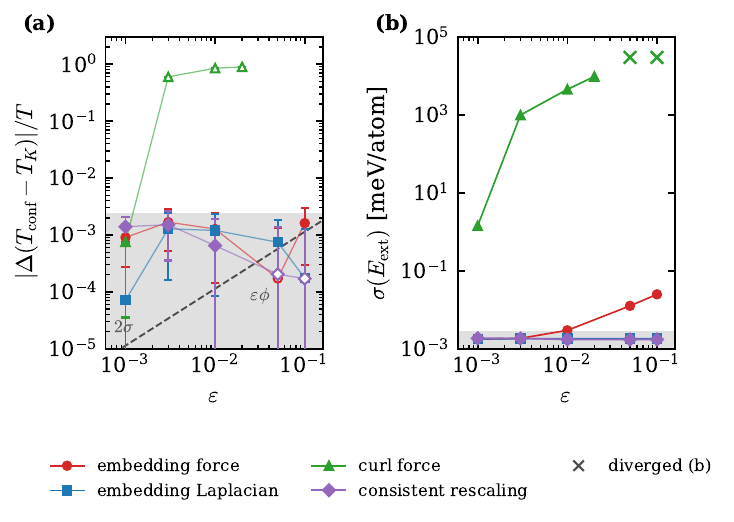}
\caption{\rev{Sensitivity of the configurational-temperature diagnostic to deliberately perturbed forces (NVT, 6 at.\% Zn, 500 atoms, 300~K, 200~ps of production, one run per point, three seeds averaged at $\varepsilon=10^{-3}$).
(a) Shift of $(T_{\mathrm{conf}}-T_K)/T$ from the mean of five unperturbed runs versus the perturbation size $\varepsilon$.
Filled markers are positive shifts, and open markers are negative ones.
Error bars are block-averaged standard errors.
The shaded band is the single-run detection threshold (twice the combined standard error), and the dashed line is the first-order prediction $\varepsilon\phi$ for the embedding-force and embedding-Laplacian perturbations.
(b) Standard deviation of the extended (Nos\'e--Hoover-chain) energy over the production phase.
The shaded band marks 1.5 times the unperturbed value, and crosses mark the curl-force runs that diverged.}}
\label{fig:B5-tconf-sensitivity}
\end{figure*}

\rev{To demonstrate what the configurational-temperature diagnostic of Sec.~\ref{subsec:tconf-results} might detect, we used a test build of the code that introduces controlled errors of relative size $\varepsilon$ into the force routine.}
\rev{Four perturbations were tested.}
\rev{(i) \emph{Embedding force}: the embedding contribution to the forces and the stress is multiplied by $1+\varepsilon$, while the energy and the Laplacian are left unchanged. Hence, the forces are inconsistent with the energy.}
\rev{(ii) \emph{Curl force}: a non-conservative, divergence-free force $\varepsilon k_0\,\hat{\boldsymbol z}\times\boldsymbol u_i$, minus its mean over atoms, is added, where $\boldsymbol u_i$ is the minimum-image displacement of atom $i$ from its initial lattice site and $k_0$ is the mean Laplacian per degree of freedom on the initial lattice.}
\rev{(iii) \emph{Embedding Laplacian}: the embedding part of $\sum_i\nabla_i^2\mathcal{V}$ (Eq.~\ref{eq:lap_embed_final}) is multiplied by $1+\varepsilon$, while the forces are correct.}
\rev{(iv) \emph{Consistent rescaling}, a control: the embedding function and its first two derivatives are all multiplied by $1+\varepsilon$, which defines a different but self-consistent potential.}
\rev{For $\varepsilon=0$ the test build reproduces the unperturbed trajectory bit for bit.}
\rev{All runs used the NVT settings of Sec.~\ref{subsec:workflow-6pct} (6 at.\% Zn, 500 atoms, 300~K, 100~ps of thermalization and 200~ps of production), with $\varepsilon$ between $10^{-3}$ and $0.1$.}

\rev{Five unperturbed runs set the reference offset $(T_{\mathrm{conf}}-T_K)/T$, which is of order $1/N$, and a shift from it is detectable in a single run if it exceeds about $2.4\times10^{-3}$ (twice the combined standard error), or 0.7~K at 300~K.}

\rev{For the two embedding perturbations, (i) and (iii), the configurational-temperature identity gives $T_{\mathrm{conf}}/T-1\approx\pm\varepsilon\phi$, where $\phi=\langle\sum_i\nabla_i^2\mathcal{V}_{\mathrm{emb}}\rangle/\langle\sum_i\nabla_i^2\mathcal{V}\rangle$ is the embedding share of the Laplacian.}
\rev{For this potential $\phi=0.0114$, because the pair term dominates the Laplacian.}
\rev{An error of 10\% in the embedding derivatives therefore shifts $T_{\mathrm{conf}}$ by about $10^{-3}T$, below the single-run detection threshold, and none of these runs differs significantly from the baseline [Fig.~\ref{fig:B5-tconf-sensitivity}(a)].}
\rev{The inconsistent embedding force (i) is nevertheless revealed by the extended energy, whose fluctuation is resolved from $\varepsilon=10^{-2}$ [Fig.~\ref{fig:B5-tconf-sensitivity}(b)].}
\rev{The wrong Laplacian (iii) leaves the dynamics, the energy, and the elastic constants unchanged, and affects only $T_{\mathrm{conf}}$.}

\rev{The curl force (ii) has zero divergence, so it changes $T_{\mathrm{conf}}$ only at second order in $\varepsilon$.}
\rev{At $\varepsilon=10^{-3}$ the shift is below the detection threshold, but the extended energy drifts by $25\pm9$~meV/atom/ns, more than three orders of magnitude above the unperturbed drift.}
\rev{At $\varepsilon\geq3\times10^{-3}$ the circulatory force destabilizes the lattice vibrations: the thermostat holds $T_K$ at 302~K, while $T_{\mathrm{conf}}$ falls to 123~K and $C_{11}$ changes by more than 100\%.}

\rev{The consistent rescaling (iv) changes the potential, and with it $C_{11}$ by $+1.9\%$ and $C_{12}$ by $+2.9\%$ at $\varepsilon=0.1$.}
\rev{Yet $T_{\mathrm{conf}}$ agrees with $T_K$ within the threshold, and the extended energy is conserved as in the unperturbed runs.}
\rev{The paired temperatures test whether the forces, the Laplacian, and the sampled distribution are mutually consistent, and they cannot test whether the potential itself is correct.}
\rev{The resolution of the test, here a few tenths of a percent, is limited by statistics, improves with longer runs and larger systems, and is weighted by the share of each term in the Laplacian.}

\end{document}